\documentclass[11pt]{article}
\ifdefined\pdfminorversion\pdfminorversion=7\relax\fi
\usepackage{graphicx} %
\usepackage{subcaption}
\usepackage{tikz}
\usetikzlibrary{positioning}
\usepackage{float}
\usepackage{color}
\usepackage{xcolor}

\usepackage[letterpaper, left= 0.9in, top=0.7in, right=.9in, bottom=0.750in,includefoot, verbose, ignoremp]{geometry}

\usepackage{epsfig,lscape}
\usepackage{amssymb,amsfonts,amsmath,amsthm}
\usepackage{rotating}
\usepackage{bm}
\usepackage{bbm}
\usepackage{mathtools}
\usepackage{multirow}
\usepackage{threeparttable}
\usepackage{booktabs}
\usepackage{makecell}
\usepackage{algorithm}
\usepackage[noend]{algorithmic}

\usepackage{apacite}
\usepackage[round]{natbib}
\setcitestyle{authoryear,round}
\usepackage{prettyref}
\usepackage{hyperref}
\hypersetup{
  colorlinks=true,
  allcolors = black,
  citecolor = blue,
  linkcolor = blue,
  urlcolor = black,
}
\usepackage{etoolbox}

\renewcommand{\baselinestretch}{1.1}

\theoremstyle{definition}

\newtheorem{theorem}{Theorem}[section]

\newtheorem{proposition}[theorem]{Proposition}
\newtheorem{corollary}[theorem]{Corollary}
\newtheorem{lemma}[theorem]{Lemma}

\theoremstyle{definition}
\newtheorem{assumption}[theorem]{Assumption}

\theoremstyle{remark}
\newtheorem{remark}[theorem]{Remark}

\def\bbR{\mathbb{R}}

\def\T{ {\mathrm{\scriptscriptstyle T}} }

\def\ba{\mathbf{a}}
\def\bc{\mathbf{c}}

\def\bu{\mathbf{u}}

\def\bx{\mathbf{x}}
\def\by{\mathbf{y}}
\def\bz{\mathbf{z}}

\def\bA{\mathbf{A}}
\def\bB{\mathbf{B}}

\def\bC{\mathbf{C}}

\def\bI{\mathbf{I}}

\def\bR{\mathbf{R}}
\def\bS{\mathbf{S}}
\def\bU{\mathbf{U}}

\def\bX{\mathbf{X}}

\def\balpha{\boldsymbol{\alpha}}

\def\btheta{\boldsymbol{\theta}}
\def\bzeta{\boldsymbol{\zeta}}
\def\bpi{\boldsymbol{\pi}}

\newcommand{\bs}{\mathbf{s}}
\newcommand{\bOmega}{\boldsymbol{\Omega}}

\def\bpsi{\mathbf{\psi}}

\def\bzero{\mathbf{0}}

\allowdisplaybreaks

\usepackage{needspace}
\graphicspath{{figures/}}

\title{Gaussian Process Regression with Ordinal Mixed Inputs}
\urldef\ADNIinvestigatorURL\url{http://adni.loni.usc.edu/wp-content/uploads/how_to_apply/ADNI_Acknowledgement_List.pdf}
\author{Sheng Jiang, Penghui Fu, Xinye Chen, Jianhua Z. Huang\\[.3ex]
    for the Alzheimer's Disease Neuroimaging Initiative\thanks{%
      {Data used in preparation of this article were obtained from the Alzheimer's Disease
      Neuroimaging Initiative (ADNI) database (\href{https://adni.loni.usc.edu/}{adni.loni.usc.edu}).
      As such, the investigators within the ADNI contributed to the design and implementation
      of ADNI and/or provided data but did not participate in analysis or writing of this report.
      A complete listing of ADNI investigators can be found at:
      \ADNIinvestigatorURL.}}}%
  \date{School of Data Science\\
    The Chinese University of Hong Kong, Shenzhen\\
    Correspondence: \href{mailto:jiangsheng@cuhk.edu.cn}{jiangsheng@cuhk.edu.cn}\\[2ex]
    December 11, 2026}%

\begin{document}

\maketitle

\abstract{Regression in science and engineering often involves both quantitative and categorical predictors.
Even at fixed quantitative covariates, an ordinal level can conceal how
the response depends on a continuous input that varies within that level.
Our errors-in-variables Gaussian process (EIV--GP) links the ordinal measurements to
individual continuous inputs and models the mean response as a function
of those inputs and the quantitative covariates.
Exact measurements from a subset of individuals calibrate the levels
to the physical scale of the underlying inputs.
EIV--GP estimates both the mixed-input response function and the response
surface on the physical input scale while imputing missing continuous
inputs from the ordinal measurements and training responses.
In simulations with identical grade means, EIV--GP estimated those means
most accurately when the response varied smoothly within and across grades.
Applications in which we withheld continuous measurements for some individuals
illustrate how EIV--GP can improve response prediction while quantifying
uncertainty about the missing inputs.}

\paragraph{Key words and phrases.}
{\raggedright Gaussian process regression; covariate imputation;\newline
errors-in-variables models; mixed-input regression; partial~calibration; posterior~consistency.\par}

\newpage

\section{Introduction}
\label{sec:introduction}

When a continuous predictor is expensive to measure, a study may record
an ordinal grade for everyone. Direct measurements may be available for
only a subset. In the Edinburgh Type 2 Diabetes Study, for example,
937 participants received ultrasound grades of liver steatosis.
Investigators also measured liver fat fraction by magnetic resonance
spectroscopy in 58 of them \citep{williamson2011steatosis}.

Suppose we want to predict a response from a grade and quantitative
covariates. The target mean, or \emph{mixed-input response function},
averages over the continuous inputs within that grade. Can paired
measurements reveal how the response varies within a grade? If so,
can we use that variation to estimate the grade mean more accurately?

Mixed-input Gaussian processes (GPs) estimate the level means by sharing
information across levels. The ordering alone leaves the distances between
levels unspecified \citep{burkner2019ordinal}, so the choice of covariance
kernel matters. Some kernels estimate correlations among levels directly
\citep{qian2008gaussian,zhou2011simple}. Others augment a common response
surface with level-specific functions of the quantitative covariates
\citep{deng2017additive,xiao2021ezgp}. Latent-variable GPs instead learn
a location for each level \citep{zhang2020latent,oune2021latent}. Bayesian
formulations account for uncertainty in those locations
\citep{yerramilli2023fully}, and ordinal constraints can preserve their
ordering \citep{deng2026general}.

A grade boundary, however, need not mark a sharp change in the response.
Consider predicting exam scores from study time and a prerequisite
grade. At a fixed study time, two students on opposite sides of the A
cutoff may have similar expected scores. Scores may differ more for students at
opposite ends of the B range.
Numerical prerequisite scores for some students calibrate the grades
to the underlying scale \citep{carroll2006measurement}. A GP on study
time and prerequisite score can then describe variation across the
cutoff and within each grade.

Our errors-in-variables GP (EIV--GP) places a GP prior on the mean
response $f(\bx,\bu)$ at covariates $\bx$ and continuous inputs $\bu$.
The grades $\bc$ provide information about $\bu$. We assume they carry
no further information about the response given $\bx$ and $\bu$.
Thus, when only $\bx$ and $\bc$ are available, the mean response is
\[
 m(\bx,\bc)=\int f(\bx,\bu)\,p(\bu\mid\bx,\bc)\,d\bu .
\]
Two new individuals with the same covariates and grades receive the
same mean prediction. If we also measure their continuous inputs,
we can evaluate $f$ at their individual values.

In training, the calibrated records locate responses on the physical
input scale. For the remaining records, the grades indicate plausible
input values. When $f$ varies among those values, the observed response
helps distinguish them.

Earlier GP methods integrate over uncertain inputs in prediction
\citep{girard2002gaussian} or approximate the effect of noisy training
inputs by local linearization \citep{mchutchon2011gaussian}.
\citet{zhou2023gaussian} jointly estimate a surface and individual inputs
from numerical measurements with additive error. Our ordinal likelihood
allows several noisy items to measure the same continuous inputs.

The joint law of $(X,C,Y)$ identifies $m$ almost everywhere under the
law of $(X,C)$. Identifying $f$ is harder. Even with known cutpoints
and a known input distribution, two distinct surfaces can yield the
same response distribution at every level. Exact input--response pairs
can distinguish the surfaces wherever the calibration sample covers
a region on which they differ.

For directly observed inputs, GP contraction theory relates surface
recovery to the kernel and surface smoothness
(\citealp{vandervaart2007rescaled}, \citeyear{vandervaart2008rates},
\citeyear{vandervaart2009adaptive}). We study partial calibration in
an iid sample. Suppose calibration decisions are independent given
the observed covariates and grades. Let the selection probabilities
depend only on $(X,C)$ and be bounded away from zero. Assume also that
the input distribution, measurement model, and response-noise scale
are known. Then local prior support suffices for posterior recovery
of $f$ at a randomly drawn input (Theorem~\ref{thm:function-consistency}).

Under these assumptions, the posterior for a missing training input
approaches the conditional law given that individual's covariates,
grades, and response. This law can remain broad even when the surface
is known. If we also estimate the noise scale, our residual test cannot
rule out values below the truth. The proof of surface recovery then
needs an additional condition (Section~\ref{rem:learned-nuisance-extension}).

In Study~I, two surfaces give the same mean $m_0(x,c)$ at each covariate
value $x$ and grade $c$. We fit a latent-variable GP (LVGP) to covariates
and grades alone. EIV--GP also uses 50 measured inputs from the 100
training records. For the smooth surface, the root mean squared error
(RMSE) for $m_0$ is $0.094$ for EIV--GP and $0.203$ for LVGP.
The second surface is constant within grades at fixed $x$ and can jump
at cutpoints. Here the ranking reverses ($0.151$ for EIV--GP versus
$0.051$ for LVGP). Smoothing across a cutpoint then borrows information
from a different grade mean.

Study~II examines two continuous inputs measured by noisy ordinal items.
Four items give better predictions than two, even though more combinations
of levels appear only in the test data. We also compare two fits on 14
matched datasets with 50 measured input pairs. Letting training responses
update the missing inputs and measurement parameters reduces both surface
and prediction error.

In North Pacific profiles, fitted mean silicate declines with oxygen
at fixed salinity and pressure. This pattern persists within oxygen bands. In the Osteoarthritis Initiative, MRI measurements for half the
training knees let us estimate how joint-space width varies with
cartilage thickness.

Finally, we compare EIV--GP and LVGP in the Alzheimer's Disease
Neuroimaging Initiative. Both use only age, education, and cognitive
ratings in training and testing. For memory scores, mean test-fold
RMSE is $0.803$ for EIV--GP and $0.849$ for LVGP. We assess imputation
separately against withheld scans.

\Needspace{9\baselineskip}

\section{Methodology}
\label{sec:EIV}

\subsection{Errors-in-variables GP regression}
\label{sec:eiv_gp}

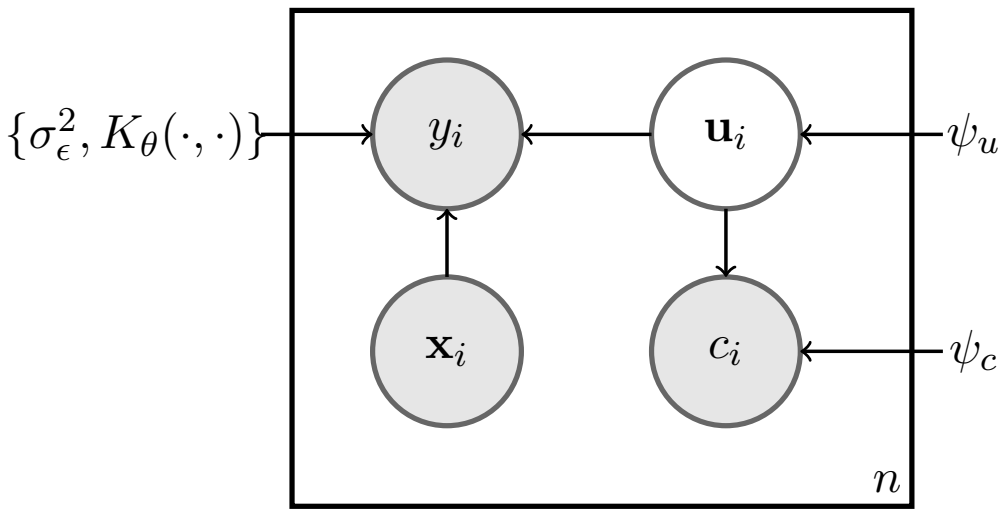
\begin{figure}[!htbp]
\captionsetup{font=small,skip=5pt}
  \centering
  \scalebox{0.82}{\begin{tikzpicture}
      \draw[black, very thick] (0,0) rectangle (5,4);
      \filldraw[color=black!60, fill=white!5, very thick](3.5,3)
      circle (0.6);
      \filldraw[color=black!60, fill=black!10, very thick](3.5,1.25)
      circle (0.6);
      \filldraw[color=black!60, fill=black!10, very thick](1.25,1.25)
      circle (0.6);
      \filldraw[color=black!60, fill=black!10, very thick](1.25,3)
      circle (0.6);
      \node at (4.8,0.2) {{\color{black} $n$}};
      \node at (3.5,3) {$\bu_i$};
      \node at (3.5,1.25) {$c_i$};
      \node at (1.25,3) {$y_i$};
      \node at (1.25,1.25) {$\bx_i$};
      \draw[black, thick,->] (3.5,2.4) -- (3.5,1.85);
      \draw[black, thick,->] (1.25,1.85) -- (1.25,2.4);
      \draw[black, thick,->] (2.9,3) -- (1.85,3);
      \draw[black, thick,->] (-0.25,3) -- (0.65,3);
      \node at (-1.25,3){$\{\sigma^2_\epsilon, K_\theta(\cdot, \cdot)\}$};
      \draw[black, thick,->] (5.25,1.25) -- (4.1,1.25);
      \draw[black, thick,->] (5.25,3) -- (4.1,3);
      \node at (5.5,1.25){$\psi_c$};
      \node at (5.5,3){$\psi_u$};
\end{tikzpicture}}
  \caption{EIV--GP when ordinal measurements depend only on the continuous input $\bu_i$.}
  \label{fig:graph-rep-EIV}
\end{figure}

For each of $n$ training units, we observe a response $Y_i\in\bbR$,
covariates $\bx_i\in\bbR^p$, and ordinal measurements
$\bc_i=(c_{i1},\ldots,c_{iq})^\top$. The underlying inputs $\bu_i\in\bbR^d$
are measured exactly in the \emph{calibration set} $\mathcal O$ and are latent
for $i\in\mathcal M=\{1,\ldots,n\}\setminus\mathcal O$. We place a GP prior with
covariance kernel $K_{\btheta}$ on the mean response surface $f$. The parameters $\bpsi=(\psi_u,\psi_c)$
govern the input distribution and the ordinal measurements, respectively
(Figure~\ref{fig:graph-rep-EIV}).
\par\smallskip
\begin{samepage}
\begin{subequations}
\label{eq:EIV-GP}
\noindent\textit{Response model.}
\begin{align}
    f\mid\btheta
    &\sim \operatorname{GP}(0,K_{\btheta}), \\
    Y_i&=f(\bx_i,\bu_i)+\epsilon_i,
    \qquad \epsilon_i\overset{\mathrm{iid}}{\sim}N(0,\sigma_\epsilon^2).
\end{align}
\noindent\textit{Input and measurement model.}
\begin{align}
    \bu_i\mid\bx_i,\psi_u
    &\overset{\mathrm{ind.}}{\sim}p_u(\cdot\mid\bx_i;\psi_u),\label{eq:population-input} \\
    \bc_i\mid\bu_i,\bx_i,\psi_c
    &\overset{\mathrm{ind.}}{\sim}p_c(\cdot\mid\bu_i,\bx_i;\psi_c).
\end{align}
\end{subequations}
\end{samepage}
The response errors are independent of the inputs and measurement errors.
Conditional on $\bx_i$, $\bu_i$, and $f$, the levels then carry no further
information about $Y_i$. Deterministic coarsening satisfies this exclusion
assumption automatically. If a grade directly affects the response, the
model needs a categorical term.

In the reported fits we standardize the responses and continuous inputs, take
$\bu_i\sim N_d(0,I_d)$, and let the measurement probabilities depend only on
$\bu_i$. Equation~\eqref{eq:population-input} also allows the input distribution
to vary with $\bx_i$. Calibration can anchor the input coordinates to physical
units. Surface estimation on that scale also requires coverage of the region
of interest (Section~\ref{sec:identification}).

Let $\mathcal D$ denote the observed training data. For fixed $\bx$ and $\bpsi$
and a level vector $\bc$ of positive probability, the conditional input density is
\begin{equation}
\label{eq:u_given_c}
    p_{\bpsi}(\bu\mid\bx,\bc)
    \propto p_c(\bc\mid\bu,\bx;\psi_c)
             p_u(\bu\mid\bx;\psi_u).
\end{equation}
For a new individual with covariates $\bx^*$ and levels $\bc^*$, averaging the
response density over this input distribution gives, at fixed
$\vartheta=(f,\bpsi,\sigma_\epsilon)$,
\begin{equation}
\label{eq:EIV-response-mixture}
    p(y^*\mid\bx^*,\bc^*,f,\bpsi,\sigma_\epsilon^2)
    =\int N\{y^*\mid f(\bx^*,\bu),\sigma_\epsilon^2\}
       p_{\bpsi}(\bu\mid\bx^*,\bc^*)\,d\bu.
\end{equation}
The mixture can be non-Gaussian even with Gaussian response noise.

\subsection{Inferential targets}
\label{sec:inferential-tasks}
\label{sec:stochastic}
\label{sec:avg-kernel}

Table~\ref{tab:assumed-learned} summarizes the targets. Write
$\Pi(d\vartheta\mid\mathcal D)$ for the training posterior after integrating
out covariance parameters and missing training inputs.

\paragraph{Conditional mean responses.}
At fixed $\vartheta$, $f(\bx,\bu)=E(Y\mid X=\bx,U=\bu,\vartheta)$ gives the
mean response at specified continuous inputs. The mean for a group with the
same observed covariates and ordinal measurements is
\begin{equation}
\label{eq:observable-mean-target}
 m_{f,\bpsi}(\bx,\bc)
 =E(Y\mid X=\bx,C=\bc,\vartheta)
 =\int f(\bx,\bu)p_{\bpsi}(\bu\mid\bx,\bc)\,d\bu.
\end{equation}
We abbreviate this mean as $m(\bx,\bc)$. At fixed salinity and pressure, $f$
describes how mean silicate varies with oxygen concentration, whereas $m$
averages over the concentrations within an oxygen level. Both describe
conditional associations.

\paragraph{Individual-input imputation.}
For a new individual whose response is unobserved, the prospective input
distribution averages \eqref{eq:u_given_c} over the training posterior,
\begin{equation}
\label{eq:new-latent-target}
 p_{\rm mix}(\bu^*\mid\bx^*,\bc^*,\mathcal D)
 =\int p_{\bpsi}(\bu^*\mid\bx^*,\bc^*)
             \Pi(d\vartheta\mid\mathcal D).
\end{equation}
For a training individual, retrospective imputation also uses the response.
At fixed $\vartheta$, the response likelihood reweights the compatible inputs,
\begin{equation}
\label{eq:record-input-update}
 p_\vartheta(\bu\mid \bx,\bc,y)
 \propto\phi_{\sigma_\epsilon}\{y-f(\bx,\bu)\}
 p_\bpsi(\bu\mid \bx,\bc).
\end{equation}
Here $\phi_{\sigma_\epsilon}$ is the $N(0,\sigma_\epsilon^2)$ density.
Responses can therefore distinguish individuals with identical levels when
$f$ varies over compatible inputs. A flat surface gives no update, and
several input values can fit the same response. The training posterior
$p(\bu_i\mid\mathcal D)$ also incorporates learning about the shared model
(Remark~\ref{sec:individual-recovery}).

\paragraph{Mixed-input prediction.}
For each draw from the training posterior, we sample a new input given
$(\bx^*,\bc^*)$ and a response conditional on that input. The resulting
joint density is
\begin{equation}
\label{eq:mixed-input-joint-prediction}
 p_{\rm mix}(\bu^*,y^*\mid\bx^*,\bc^*,\mathcal D)
 =\int p_{\bpsi}(\bu^*\mid\bx^*,\bc^*)
 N\{y^*\mid f(\bx^*,\bu^*),\sigma_\epsilon^2\}
 \Pi(d\vartheta\mid\mathcal D).
\end{equation}
Marginalizing the unobserved input gives
\begin{equation}
\label{eq:mixed-input-prediction}
 p_{\rm mix}(y^*\mid\bx^*,\bc^*,\mathcal D)
 =\int p_{\rm mix}(\bu,y^*\mid\bx^*,\bc^*,\mathcal D)\,d\bu.
\end{equation}
For a measured input, we instead evaluate the response model at the
fixed pair $(\bx^*,\bu^*)$ in each posterior draw.
We retain the same draw weights whether $\bu^*$ is measured or imputed.
Conditioning the joint mixture in \eqref{eq:mixed-input-joint-prediction}
on $\bu^*$ would reweight the draws by $p_{\bpsi}(\bu^*\mid\bx^*,\bc^*)$.

When only the levels $\bc^*$ are observed at $\bx^*$, we use them to
impute $\bu^*$. Full Bayesian conditioning would also use the levels to
update the training posterior,
\begin{equation}
\label{eq:prediction-posterior-reweighting}
\begin{split}
 \Pi(d\vartheta\mid\mathcal D,\bx^*,\bc^*)
 &\propto p_{\bpsi}(\bc^*\mid\bx^*)\Pi(d\vartheta\mid\mathcal D),\\
 p_{\bpsi}(\bc\mid\bx)
 &=\int p_c(\bc\mid\bu,\bx;\psi_c)
                 p_u(\bu\mid\bx;\psi_u)\,d\bu.
\end{split}
\end{equation}

\paragraph{Within-level variation.}
Let $\operatorname{Var}_U$ denote variance over
$U\sim p_{\bpsi}(\cdot\mid\bx,\bc)$ at fixed $\vartheta$. With finite second
moments, the predictive variance decomposes as
\begin{equation}
\label{eq:predictive-variance-layers}
 \operatorname{Var}_{\rm mix}(Y^*\mid \bx,\bc,\mathcal D)
 =E\bigl[\operatorname{Var}_U\{f(\bx,U)\}
       +\sigma_\epsilon^2\mid\mathcal D\bigr]
 +\operatorname{Var}\{m_{f,\bpsi}(\bx,\bc)\mid\mathcal D\}.
\end{equation}
Even when the level-specific mean $m$ is precisely estimated, variation of $f$
within levels and response noise can leave substantial uncertainty about an
individual response.

\begin{table}[H]
\centering
\captionsetup{skip=4pt}
\caption{Inferential targets and posterior distributions in EIV--GP.}
\label{tab:assumed-learned}
\small\renewcommand{\arraystretch}{1.05}
\begin{tabular}{@{}l@{\hspace{1.5em}}l@{}}
\toprule
\textbf{Object} & \textbf{Notation}\\
\midrule
Mean response given $X$ and $U$ & $f(\bx,\bu)$\\
Mean response given $X$ and $C$ & $m_{f,\bpsi}(\bx,\bc)$\\
Individual-input distributions & Training: $p(\bu_i\mid\mathcal D)$\\
 & Prospective: $p_{\rm mix}(\bu^*\mid\bx^*,\bc^*,\mathcal D)$\\
Predictive response distribution & $p_{\rm mix}(y^*\mid\bx^*,\bc^*,\mathcal D)$\\
\bottomrule
\end{tabular}
\end{table}

\subsection{Ordinal measurement models}
\label{sec:ordinal-measurement}

Deterministic coarsening and noisy ordinal measurements share the same
recording rule. For item $j$ with $m_j$ levels, a continuous score $s_j$ and
cutpoints $-\infty=\tau_{j,0}<\cdots<\tau_{j,m_j}=\infty$ determine the level,
\begin{equation}
\label{eq:ordinal-probit-threshold}
 c_j=r\quad\Longleftrightarrow\quad
 \tau_{j,r-1}<s_j\leq\tau_{j,r}.
\end{equation}
The joint measurement likelihood is the probability, conditional on $\bu$,
that all $q$ scores fall in their recorded intervals. Write
$s_j=\eta_j(\bu)+\delta_j z_j$ with $\eta_j(\bu)=\alpha_j+\bA_{j\cdot}\bu$,
where $\alpha_j$ is an intercept and $\bA_{j\cdot}$ the row of input loadings.
For $\delta_j>0$ and a score error $z_j$ independent of $\bu$ with distribution
function $F$, the cumulative link model \citep{mccullagh1980ordinal} gives
\begin{equation}
\label{eq:ordinal-cumulative-link}
 \Pr(c_j\leq r\mid\bu)
 =F\!\left\{\frac{\tau_{j,r}-\eta_j(\bu)}{\delta_j}\right\},
 \qquad r=1,\ldots,m_j-1.
\end{equation}
The standard normal and logistic choices for $F$ give probit and logit links.
Successive differences give item probabilities, which multiply across items
under conditional independence.

\paragraph{Deterministic coarsening.}
With $\delta_j=0$, the score equals $\eta_j(\bu)$ and the threshold rule
becomes
\begin{equation}
\label{eq:deterministic-threshold}
 c_j=r\quad\Longleftrightarrow\quad
 \tau_{j,r-1}<\eta_j(\bu)\leq\tau_{j,r}.
\end{equation}
Away from cutpoints this is the limit as $\delta_j\downarrow0$. Study~I and
the ocean application use $q=d=1$ and $\eta_1(u)=u$. The recorded level then
determines an interval, and calibration reveals the individual's location
within it.

\paragraph{Multivariate ordered probit.}
For noisy measurements of a shared $d$-dimensional input, specify the
joint score distribution by
\[
 \bs=\balpha+\bA\bu+\bzeta,\qquad
 \bzeta\sim N_q(\bzero,\bOmega),\qquad \bzeta\perp\bu.
\]
Appendix~\ref{app:measurement-model-details} gives the Gaussian rectangle
probability for correlated score errors.
Setting $\operatorname{diag}(\bOmega)=\boldsymbol1$ fixes the residual score
scales and permits residual correlations \citep{albert1993bayesian,talhouk2012efficient}.
Deterministic coarsening is a separate, zero-noise boundary case.

In our probit fits, $\balpha=\bzero$ fixes score locations relative to the
cutpoints, and $\bOmega=I_q$ makes items conditionally independent given
$\bu$. We estimate free loadings and cutpoints jointly. Items can remain
marginally dependent through the shared inputs. Under $\bu\sim N_d(\bzero,I_d)$,
$\operatorname{Var}(\bs)=\bA\bA^\top+\bOmega$ and
$\operatorname{Cov}(\bs,\bu)=\bA$. Measured inputs help distinguish dependence
through loadings from residual associations. We assess the latter by comparing
observed and replicated item associations conditional on held-out measured
inputs \citep{gelman1996posterior}.

The loading directions refer to the same input axes as the response kernel. Study~II imposes a lower-triangular leading $d\times d$ block
with positive diagonal. This constrains the joint model because rotating the
axes generally changes the kernel's coordinate-weighted distances. In ADNI,
calibration on two measured brain quantities defines the axes, so all
$9\times2$ loadings are free. Without calibration, a triangular block orients
the working coordinates.

\subsection{Connections to existing mixed-input GPs}
\label{sec:GP-review}
\label{sec:induced-mixed-input-gp}

For fixed $\bpsi$ and $\btheta$, the group mean in
\eqref{eq:observable-mean-target} is a linear average of the GP surface.
The prior covariance of two group means is the average of $K_{\btheta}$
over two independent inputs, each drawn from \eqref{eq:u_given_c} for
its own covariates and levels. This gives a kernel on input distributions
\citep{simongabriel2018kernel} and connects the model to distributional
encoding of levels \citep{daveiga2025distributional}.

If each conditional input
distribution is a point mass shared within a level vector, the general model
gives GP regression at the corresponding embedding locations
\citep{zhang2020latent}. This degenerate case lies outside the fitted probit
parameterization. If all continuous inputs are measured exactly, the
conditional response model is ordinary GP regression at those inputs.

\section{Bayesian Inference and Computation}
\label{sec:inference}
\label{sec:prediction-main}

Moving a missing input changes its GP covariances with the other training
points \citep[Section~2.2]{rasmussen2006gaussian}. We first integrate out
the GP values and total variance. We then sample the missing inputs,
measurement parameters, and kernel parameters jointly by Markov chain
Monte Carlo (MCMC).

\subsection{The collapsed posterior}
\label{sec:computational-challenges}
\label{sec:posterior-structure}
\label{sec:prior-specification}

Write $z_i=(\bx_i,\bu_i)$ and
$\mathcal D=(\by,\bX,\bc_{1:n},\bu_{\mathcal O}^{\rm obs})$.
We hold the calibration inputs fixed and sample the missing inputs
$\bU_{\mathcal M}$. We parameterize the covariance kernel and noise variance as
\begin{equation}
\label{eq:kernel-inference-main}
 K(z,z')=VrR_\xi(z,z'),\qquad \sigma_\epsilon^2=V(1-r),
 \qquad z=(\bx,\bu).
\end{equation}
Here $V$ is the total pointwise variance and $r$ its signal fraction.
The squared-exponential correlation $R_\xi$ has squared-distance
coefficients $\boldsymbol\theta_x$ for the observed covariates. For the
continuous inputs, $J$ selects a vector of coefficients from a finite
dictionary with prior weights $w_J$, so $\xi=(\boldsymbol\theta_x,J)$.
The reference dictionary uses five equally weighted values per continuous-input
coordinate.

The reference fit uses $V\sim\operatorname{IG}(a_V,b_V)$ with
$(a_V,b_V)=(3,2)$ and density proportional to $V^{-4}\exp(-2/V)$.
We take $r\sim\operatorname{Beta}(13,3)$ and
$\log\theta_{x,k}\sim N\{\log(0.5),1.5^2\}$.
These priors and the prior on $J$ are independent.
A Dirichlet$(2,\ldots,2)$ prior on marginal level probabilities induces
the cutpoint prior \citep{padgett2024regularizing}. Free loadings have
$N(0,2.5^2)$ priors truncated to the positive half-line for required
positive diagonals. Appendix~\ref{app:prior-specifications} gives the
dictionary values and the transformation from level probabilities to cutpoints.

Conditional on the completed inputs $\bU$, integrating the GP values gives
$\by\sim N_n(\bzero,V\bB_J)$, with
$\bB_J=(1-r)I_n+r\bR_\xi(\bU)$, where $\bR_\xi(\bU)$ is the correlation
matrix at the $z_i$. Set $Q_J=\by^\T\bB_J^{-1}\by$. Integrating $V$ gives
\begin{equation}
\label{eq:collapsed-likelihood-main}
 L_J\propto |\bB_J|^{-1/2}(b_V+Q_J/2)^{-(a_V+n/2)}.
\end{equation}
With a fixed or ignorable calibration design, the collapsed posterior is
\begin{equation}
\label{eq:posterior-target-main}
 \pi(\bU_{\mathcal M},\bpsi,r,\boldsymbol\theta_x,J\mid\mathcal D)
 \propto L_J\,p(r)p(\boldsymbol\theta_x)w_Jp(\bpsi)
     \prod_{i\in\mathcal M}\phi_d(\bu_i)\,P_c(\bU,\bpsi),
\end{equation}
where $P_c(\bU,\bpsi)=\prod_{i=1}^n p_c(\bc_i\mid\bu_i;\bpsi)$ is the
ordinal likelihood for all training units.
The response likelihood $L_J$ couples the missing inputs. In the fitted model
$\bpsi$ collects the free measurement parameters. The calibration inputs
enter both $L_J$ and $P_c$, but their input densities are constant because
we fix the population density at the standard normal $\phi_d$.
Estimating $\psi_u$ in \eqref{eq:population-input} would require the product
$\prod_{i=1}^n p_u(\bu_i\mid\bx_i;\psi_u)$ over all training units
in place of $\prod_{i\in\mathcal M}\phi_d(\bu_i)$ in \eqref{eq:posterior-target-main}.

For scalar deterministic coarsening, the
$i$th factor of $P_c$ requires
$\tau_{c_i-1}<u_i\le\tau_{c_i}$. For the reference probit model with
loading rows $\ba_j^\top$, zero intercepts, and independent standard normal score errors, integrating
the scores gives
\begin{equation}
\label{eq:probit-factor-main}
 P_c=\prod_{i=1}^n\prod_{j=1}^q P_{ij},\qquad
 P_{ij}=\Phi(\tau_{j,c_{ij}}-\ba_j^\top\bu_i)
        -\Phi(\tau_{j,c_{ij}-1}-\ba_j^\top\bu_i).
\end{equation}

\subsection{Sampling the collapsed posterior}
\label{sec:direct-joint-mcmc}
\label{sec:direct-mixing}

Algorithm~\ref{alg:main-multivariate-sweep} alternates updates of missing
inputs and measurement parameters with joint moves that account for their
dependence. For either reference measurement model, write $P_{ij}$ for the
likelihood of unit $i$'s level on item $j$, and $p(\psi_j)$ for the item's
independent prior. For a block $\mathcal B\subseteq\mathcal M$, the factors
in \eqref{eq:posterior-target-main} that vary in each update give
\begin{align}
 \pi(\bU_{\mathcal B}\mid\mathrm{rest})
 &\propto L_J\prod_{i\in\mathcal B}\Bigl[\phi_d(\bu_i)\prod_{h=1}^q P_{ih}\Bigr],
 \label{eq:input-conditional-main}\\
 \pi(\psi_j\mid\mathrm{rest})
 &\propto p(\psi_j)\prod_{i=1}^n P_{ij},
 \label{eq:measurement-conditional-main}\\
 \pi(\bU_{\mathcal B},\psi_j\mid\mathrm{rest})
 &\propto L_J p(\psi_j)\prod_{i=1}^n P_{ij}
      \prod_{i\in\mathcal B}\Bigl[\phi_d(\bu_i)\prod_{h\ne j}P_{ih}\Bigr].
 \label{eq:joint-conditional-main}
\end{align}
At fixed inputs, the continuous covariance parameters have conditional
density proportional to $L_Jp(r)p(\boldsymbol\theta_x)$. For a dictionary
with $M$ entries, the Gibbs probabilities are
\begin{equation}
\label{eq:dictionary-conditional-app}
 P(J=h\mid\mathrm{rest})=\frac{w_hL_h}{\sum_{g=1}^M w_gL_g}.
\end{equation}
For a product dictionary we apply this update one coordinate at a time.
After sampling, each retained state supplies a draw of the common scale,
\begin{equation}
\label{eq:sigma2-gibbs-app}
 V\mid\mathrm{state},\by\sim\operatorname{IG}(a_V+n/2,b_V+Q_J/2).
\end{equation}

For continuous blocks we use elliptical slice sampling
\citep{murray2010elliptical}, a slice update with a Gaussian reference
\citep[see also][]{neal2003slice,nishihara2014parallel}. Prior quantile
transforms give Gaussian coordinates for loadings, level probabilities,
$r$, and $\boldsymbol\theta_x$. For probit measurements, the joint slice
move pairs an item's parameters with one block of missing inputs.

Under deterministic coarsening, we express each missing input by its
quantile in the truncated normal for its recorded level. The change of
variables leaves one factor $\pi_{c_i}=\Phi(\tau_{c_i})-\Phi(\tau_{c_i-1})$
per missing input. These interval probabilities are constant when only
the inputs move. Moving the cutpoints at fixed quantiles transports all
missing inputs and requires the factor $\prod_{i\in\mathcal M}\pi_{c_i}$
and compatibility with every calibration input
(Appendix~\ref{app:elliptical-slice-updates}, equation~\eqref{eq:study1-transport-target-app}).
At fixed inputs the cutpoints admit truncated-Beta Gibbs updates.

\begin{algorithm}[!htbp]
\caption{Collapsed posterior sampling for EIV--GP}
\label{alg:main-multivariate-sweep}
\renewcommand{\baselinestretch}{1}\normalsize
\setlength{\algorithmicindent}{1.5em}
\setboolean{ALC@noend}{false}
\begin{algorithmic}[1]
\STATE Initialize admissible values $(\bU_{\mathcal M},\bpsi,r,\boldsymbol\theta_x,J)$.
\FOR{each sweep $t$}
\STATE Randomly partition $\mathcal M$ into blocks of at most eight, independently of the state.
\STATE Update each input block using \eqref{eq:input-conditional-main}, then each free item using \eqref{eq:measurement-conditional-main}.
\IF{$t$ is a multiple of 10, $\mathcal M\ne\varnothing$, and measurement parameters are free}
\STATE Update a joint block using \eqref{eq:joint-conditional-main}. For thresholds, transport all missing inputs using the interval probabilities in Appendix~\ref{app:elliptical-slice-updates}. For probit, cycle through items, pairing the scheduled item with the first random block.
\ENDIF
\STATE Update $(r,\boldsymbol\theta_x)$ by elliptical slice sampling and $J$ by \eqref{eq:dictionary-conditional-app}.
\STATE Retain the collapsed state after warmup.
\ENDFOR
\STATE For each retained state, draw $V$ from \eqref{eq:sigma2-gibbs-app} for posterior summaries.
\end{algorithmic}
\end{algorithm}

For smooth probit targets, Hamiltonian Monte Carlo (HMC) can update
continuous blocks conditional on the dictionary index
\citep{duane1987hybrid,neal2011hmc}. In ADNI we use HMC when imaging is
available for 0\% or 20\% of training participants and elliptical slice
sampling at 50\%. The R package
\texttt{eivGP} implements both samplers.\footnote{The package and the simulation
and application scripts are available at \url{https://github.com/sj156/eivGP}.}

\subsection{Posterior outputs and numerical assessment}
\label{sec:computational-remarks}

Each retained state gives a draw of the missing training inputs and a
conditional GP for $f$. Appendix~\ref{app:surface-recovery-formulas} derives
its mean and covariance and describes the integration used for prediction.

We ran four chains per fit in the core simulations and primary applications.
Each chain began with 5,000 warmup sweeps. We then retained 15,000 sweeps
in simulations and 45,000 in applications. Two Study~I fits required longer
runs of 35,000 and 55,000 retained sweeps per chain.

We assessed mixing with dispersed and reciprocal starts, traces,
rank-normalized $\widehat R$, and bulk and tail effective sample sizes
(ESS). Monte Carlo standard errors quantify the precision of posterior
summaries \citep{vehtari2021rank}. Appendix~\ref{app:mixing-visual-assessment}
reports these diagnostics. It also examines how numerical integration
affects means, interval endpoints, and paired score differences.

\paragraph{Block size and sampler efficiency.}
In four-chain deterministic-threshold pilots ($n=500$, 50 exact inputs),
blocks of 8, 16, 32, and 64 subjects gave no consistent increase in
slice-sampling ESS per second with block size. A 30-minute comparison
(one chain per method, five minutes of warmup) held the other updates
fixed. Input-block HMC with 32 subjects completed 1.6 times as many
sweeps as elliptical slice sampling with eight. For the 450 missing inputs, the ratio of median bulk ESS per
second was 14.4. The corresponding ratios were 1.6 for monitored surface
means and 2.8 for monitored prediction means.
For missing inputs, median and minimum tail ESS per second fell, and
cutpoints and some kernel parameters still mixed slowly. We retain
elliptical slice sampling as the reference sampler.

Dense covariance factorization dominated the cost at $O(n^3)$ time and
$O(n^2)$ memory per likelihood evaluation. At $n=500$, a limited cache
and C++ likelihood wrapper yielded a $1.03$-fold overall speedup.
Measurement-only moves at fixed inputs avoid refactorization.

\section{Identification and posterior consistency}
\label{sec:theory}

We first ask when calibration identifies $f$ on the physical input scale.
We then use calibrated residuals to establish posterior consistency at a
known noise scale (Section~\ref{sec:surface-recovery}).
Finally, Section~\ref{rem:learned-nuisance-extension} treats prediction
and imputation, including the case of unknown measurement parameters
and noise scale.

We use $\vartheta$ from Section~\ref{sec:eiv_gp}.
Write $Q_{\bpsi}(d\bu\mid\bx,\bc)$ for the conditional input distribution
given the covariates and levels, and $Q_\vartheta(d\bu\mid\bx,\bc,y)$ for
its update given the response. Let $P_\vartheta^{\rm c}$ denote the joint
distribution of $(\bx,\bu,\bc,Y)$, $\phi_\sigma$ the $N(0,\sigma^2)$
density, and $\sigma_0$ the true response-noise standard deviation.

\subsection{Identification with and without calibration}
\label{sec:identification}

\paragraph{Likelihood invariance.}
For a unit without an exact input, the observed likelihood contribution at fixed $\vartheta$ is
\[
 L_\vartheta(\bc,y\mid\bx)
 =\int p_c(\bc\mid\bu,\bx;\psi_c)
       \phi_{\sigma_\epsilon}\{y-f(\bx,\bu)\}\,g(d\bu\mid\bx),
\]
where $g(d\bu\mid\bx)=p_u(\bu\mid\bx;\psi_u)\,d\bu$ in the density-based
model. Let $T(\bu)=\boldsymbol a+B\bu$
with $B$ invertible. Compose the surface and the conditional measurement probabilities
with $T^{-1}$, and replace the input distribution by the distribution of
$T(\bu)$. This change of coordinates leaves the integral unchanged. If $\Lambda_u$
is the matrix defining squared distances between continuous inputs in the
GP kernel, then $\Lambda_u^\dagger=B^{-\top}\Lambda_u B^{-1}$ preserves
these distances in the new coordinates. In a model class that admits
these simultaneous changes, the observed likelihood therefore leaves
the latent coordinate system undetermined.

\paragraph{Inference without calibration.}
The observed joint distribution determines $p(y\mid\bx,\bc)$ and, when
finite, its mean $m(\bx,\bc)$ almost everywhere under the marginal
distribution of the observed covariates and levels. Changing the latent
coordinates leaves both quantities unchanged. Thus the prediction target
in \eqref{eq:mixed-input-prediction} has a population interpretation even
when the physical coordinates of the surface are unidentified.

In the uncalibrated probit applications, the standard normal input
distribution sets a working location and scale, and restrictions on the
leading loadings orient the coordinates. With the diagonal GP metric,
these choices constrain the fitted model. Its latent-input posteriors
describe uncertainty on that working scale. The Gaussian form of $g$ and
its independence from $\bx$ are substantive assumptions. Learning a
flexible $g$, for example with a mixture prior \citep{zhou2023gaussian},
requires additional identification and prior control.

Even a known input distribution and known thresholds can leave $f$ unidentified.
For example, let $U\sim N(0,1)$ and use cutpoints
$\Phi^{-1}(r/m)$, $1\le r<m$, to form $m\ge2$ equally probable levels.
Within each level, $m\Phi(U)$ is uniform over an interval of length one.
The two surfaces $f_\pm(u)=\pm\sin\{2\pi m\Phi(u)\}$ therefore have the same
distribution of surface values within every level. Adding common independent
noise gives the same observed response distribution for both surfaces.

\begin{remark}[What exact calibration identifies]
\label{prop:calibration-identification}
Exact inputs tie the working coordinates to physical measurements.
An affine transformation that preserves the calibration data
must fix each observed input value. If the remaining coordinate
ambiguity is affine, $d+1$ affinely independent exact inputs force that
transformation to be the identity.

Now let $R$ indicate whether the input is measured exactly.
Write $P_0$ for the true joint law of one sampling unit, $G_0$ for its
$(\bx,\bu)$ marginal, and $f_0$ for the true conditional mean given
$(\bx,\bu)$. Suppose $R\perp Y\mid(\bx,\bu)$ and
$P_0(R=1\mid\bx,\bu)>0$ for $G_0$-almost every input in a measurable
region $A$. Then the calibration sample and the population have the
same conditional law of $Y$ given $(\bx,\bu)$ almost everywhere on $A$.
Its mean identifies $f_0$ there.
\end{remark}

A finite set of exact inputs can resolve an affine ambiguity while
leaving whole regions of the surface unobserved. The selection rule matters in
two ways. If it is parameter-free and uses only the observed covariates
and levels $(\bx_i,\bc_i)_{i=1}^n$, the probability of the calibration
mask factors out of the likelihood \citep{rubin1976inference}. For
posterior recovery we also assume independent selection across units
with a fixed positive lower bound on the calibration probability. Each
region of positive input probability then supplies a growing number of
exact input--response pairs.

\Needspace{7\baselineskip}
\subsection{Posterior consistency of the response surface}
\label{sec:posterior-learning}
\label{sec:theory-assumptions}
\label{sec:surface-recovery}

With a continuous Gaussian proxy of increasing precision,
\citet[Theorem~1]{zhou2023gaussian} obtain $L^1$ contraction rates for
the regression function and input density under smoothness and prior
conditions. Here the ordinal levels have fixed resolution. The posterior
uses all observations, while calibrated input--response pairs distinguish
surfaces that differ on a set of positive input probability.

To isolate the information from calibration, we assume that the input
distribution, measurement parameters and response-noise scale are known.
Denote them by $G(d\bx,d\bu)=G_X(d\bx)g(d\bu\mid\bx)$,
$\psi_{c,0}$ and $\sigma_0>0$, respectively.
Write $\bpsi_0$ for the true input and measurement parameters and
$P_f^{\rm c}$ for the complete-data distribution when the surface is $f$.
For probability measures $P,Q$ with densities $p,q$ relative to a common
dominating measure $\mu$, use the normalized Hellinger distance defined by
$H^2(P,Q)=1-\int\sqrt{pq}\,d\mu$. With $z=(\bx,\bu)$, the Gaussian
response model gives the induced distance between surfaces,
\begin{equation}
\label{eq:function-metric}
 d_H^2(f,f_0)
 :=H^2(P_f^{\rm c},P_{f_0}^{\rm c})
 =\int\!\left[1-\exp\!\left\{-\frac{(f(z)-f_0(z))^2}{8\sigma_0^2}\right\}\right]G(dz).
\end{equation}
Write $\|\cdot\|_p$ for the $L^p(G)$ norm.

\begin{assumption}[Sampling, calibration coverage, and prior support]
\leavevmode
\label{ass:function-experiment}
\begin{enumerate}
\item \textit{Sampling.} The complete data vectors are iid. For fixed dimensions and
preprocessing, $(\bx_i,\bu_i)\sim G$,
$\bc_i\mid\bx_i,\bu_i\sim p_c(\cdot\mid\bu_i,\bx_i;\psi_{c,0})$, and
$Y_i=f_0(\bx_i,\bu_i)+\epsilon_i$, where $f_0\in L^2(G)$ and
$\epsilon_i\sim N(0,\sigma_0^2)$ independently of the inputs and measurements.
\item \textit{Calibration coverage.} Independently across units,
$P(R_i=1\mid\bx_i,\bu_i,\bc_i,Y_i)=e(\bx_i,\bc_i)$, where the known
function $e$ is fixed in $n$ and $e\geq e_*>0$ on the support of
$(\bx,\bc)$. We observe $O_i=(R_i,\bx_i,\bc_i,Y_i,\bu_i^{\rm obs})$,
with $\bu_i^{\rm obs}=\bu_i$ when $R_i=1$ and missing otherwise.
\item \textit{Local prior support.} The marginal function prior $\Pi^f$
is proper on $L^2(G)$ and satisfies
\begin{equation}
\label{eq:function-local-support}
 \Pi^f(B_\rho)>0,\qquad B_\rho=\{f:\|f-f_0\|_2<\rho\},\qquad \rho>0.
\end{equation}
\end{enumerate}
\end{assumption}

Let $\Pi_n^f$ be the posterior given the $n$ observed vectors $O_{1:n}$,
with missing inputs integrated out. Write $P_f^e$ for the distribution of
one observed vector at surface $f$, and $P_0^\infty=(P_{f_0}^e)^{\otimes\infty}$
for the sampling law at the true surface.

\begin{theorem}[Surface recovery over the input population]
\label{thm:function-consistency}
Under Assumption~\ref{ass:function-experiment}, with $G$, $\bpsi_0$ and
$\sigma_0$ fixed at their true values, for every $\varepsilon>0$,
\begin{equation}
\label{eq:function-concentration}
 \Pi_n^f\{f:d_H(f,f_0)>\varepsilon\}\longrightarrow 0\qquad P_0^\infty\text{-almost surely}.
\end{equation}
\end{theorem}

For any tolerance $a>0$, the fraction of inputs with $|f-f_0|>a$ is at
most $d_H^2(f,f_0)/[1-\exp\{-a^2/(8\sigma_0^2)\}]$. Thus for almost
every training sequence a posterior draw predicts the true mean within
$a$ at an independent input from $G$ with probability tending to one.

\paragraph{Prior mass and calibrated tests.}
Because $G$ is a probability measure, a sup-norm ball on its support
lies inside the $L^2(G)$ ball of the same radius about the same surface.
For the fitted kernel, the following result verifies local prior mass
directly in $L^2(G)$, including for unbounded input support.

\begin{lemma}[Support of the surface prior]
\label{lem:surface-gp-small-ball}
At each covariance setting in \eqref{eq:kernel-inference-main} with
positive variance and positive distance coefficients, the
squared-exponential GP assigns positive probability to every $L^2(G)$
ball about every $f_0\in L^2(G)$. Mixing over the covariance parameters
conditional on $V(1-r)=\sigma_0^2$ gives a marginal surface prior
satisfying \eqref{eq:function-local-support}.
\end{lemma}

Appendix~\ref{app:function-consistency} gives an explicit small-ball bound.
The next two propositions connect this prior mass and the calibration
sample to the likelihood of the observed data.

\begin{proposition}[KL support for the observed-data distribution]
\label{prop:surface-prior-mass}
For KL divergence $K$, the sampling model and calibration rule give
\[
 K(P_{f_0}^e,P_f^e)\leq K(P_{f_0}^{\rm c},P_f^{\rm c})
    =\frac{\|f-f_0\|_2^2}{2\sigma_0^2}.
\]
Consequently \eqref{eq:function-local-support} gives positive prior
mass to every KL neighborhood of $P_{f_0}^e$, even if some inputs
have zero probability of calibration.
\end{proposition}

\begin{proof}
Conditional on the inputs, the Gaussian KL divergence is
$(f-f_0)^2/(2\sigma_0^2)$. Integrating over $G$ gives the equality.
Applying the same calibration and observation rule under both surfaces
can only decrease KL divergence.
\end{proof}

\begin{proposition}[Testing with calibrated responses]
\label{prop:surface-calibration-test}
Under the sampling and coverage conditions of
Assumption~\ref{ass:function-experiment}, set $S_0(O)=0$ when $R=0$.
For a calibrated observation, let
\[
 S_0(O)=\frac{1}{e(\bx,\bc)}
     \exp\!\left\{-\frac{(Y-f_0(\bx,\bu))^2}{6\sigma_0^2}\right\}.
\]
For every $f$, $E_{f_0}S_0-E_fS_0=(\sqrt{3}/2)\,d_H^2(f,f_0)$.
For each $0<\varepsilon<1$, a test based on the sample mean of $S_0$
has both type I error and worst-case type II error over
$\{f:d_H(f,f_0)>\varepsilon\}$ bounded by $\exp(-c_\varepsilon n)$
for some $c_\varepsilon>0$.
\end{proposition}

\begin{proof}[Proof of the testing bound and Theorem~\ref{thm:function-consistency}]
Inverse weighting cancels the calibration probability. With $v_0=\sqrt{3}/2$,
Gaussian integration conditional on $(\bx,\bu)=z$ gives
$E_f[S_0\mid (\bx,\bu)=z]=v_0\exp\{-(f(z)-f_0(z))^2/(8\sigma_0^2)\}$.
The mean score therefore falls from $v_0$ by $v_0 d_H^2(f,f_0)$.
Reject when the sample mean falls below $v_0(1-\varepsilon^2/2)$.
Since $0\le S_0\le e_*^{-1}$, Hoeffding's inequality bounds each error
by $\exp\{-n e_*^2 v_0^2\varepsilon^4/2\}$
\citep[Theorem~2]{hoeffding1963probability}.
Proposition~\ref{prop:surface-prior-mass} supplies observed-data KL support,
and the test is uniform over $d_H(f,f_0)>\varepsilon$. The iid form of
Schwartz's theorem \citep{schwartz1965bayes} gives
\eqref{eq:function-concentration} \citep[Corollary~4.1]{kleijn2012bvm}.
\end{proof}

A large surface error on a rare set of inputs contributes little to $d_H$.
If $f_0\in L^4(G)$ and the posterior fourth moments
$\int\|f\|_4^4\,\Pi_n^f(df)$ are almost surely bounded in $n$, the
posterior expected integrated squared error also tends to zero almost
surely. For the reference GP at the known noise scale, this holds for
prior-almost every $f_0$. Corollary~\ref{cor:surface-l2} gives the
fourth-moment argument.

\subsection{Prediction and imputation with missing inputs}
\label{rem:learned-nuisance-extension}

\paragraph{Prediction from the observed covariates and levels.}
With the measurement parameters known, all surfaces induce the same
marginal $P_0^W$ for $W=(\bx,\bc)$. The integrated squared Hellinger
distance between conditional response densities therefore equals the
joint distance squared for $(W,Y)$. Marginalization over $U$ and
convexity in the posterior mixture give, $P_0^\infty$-almost surely,
\[
 \int H^2\!\left(p_{\rm mix}(\cdot\mid w,\mathcal D_n),p_0(\cdot\mid w)\right)
       P_0^W(dw)
 \le \int d_H^2(f,f_0)\,\Pi_n^f(df)\longrightarrow 0,
\]
by Theorem~\ref{thm:function-consistency} and $d_H\le1$.
With the fourth-moment bounds in Section~\ref{sec:surface-recovery},
averaging over $U$ given $W$ also recovers
$m_0(w)=E_0[f_0(\bx,\bu)\mid W=w]$ in mean square.

\begin{remark}[Uncertainty about an individual input]
\label{sec:individual-recovery}
Even with the surface known, a fixed individual's missing input must be
inferred from $(\bx_i,\bc_i)$ and one noisy response. Under Theorem~\ref{thm:function-consistency}
with $P_0(R=0)>0$, the imputation posterior converges in Hellinger distance
to the true conditional law $Q_0(\cdot\mid\bx_i,\bc_i,Y_i)$, in sampling
probability given $R_i=0$. If the surface is constant over the compatible
inputs, each gives the same likelihood for $Y_i$ and the limiting law is
simply $Q_0(\cdot\mid\bx_i,\bc_i)$. Appendix~\ref{app:individual-limit}
derives the limit by conditioning the leave-one-out prediction on the
individual's grades and response.
\end{remark}

\begin{remark}[Response prediction and input imputation]
Fix $x,c$, the surface, and the noise scale. Two input laws then give
the same response distribution exactly when they agree on the law of
$f(x,U)$. Indeed, the Gaussian characteristic function multiplying
that of $f(x,U)$ is everywhere positive. When the response densities agree,
Bayes' rule preserves the input density ratio after conditioning on $Y$,
wherever the ratio exists. If $f(x,\cdot)$ has a measurable inverse on
its image over the input support, the law of $f(x,U)$ determines the input law.

For example, take $Y=U_1+\epsilon$ and let a second input generate a binary
grade $C_2=\mathbf1\{aU_2+Z>0\}$, where $U_2,Z$ are independent standard
normals independent of $(U_1,\epsilon)$. For every $a>0$, the two grades
are equally probable and give the same response distribution. Yet the
imputation density given $C_2=1$ is $2\phi(u_2)\Phi(au_2)$ and depends on
$a$. This is why we evaluate imputations against withheld continuous inputs.
\end{remark}

\paragraph{When the measurement parameters and noise scale are unknown.}
For a new individual without a response, the calibrated records link $U$
to $W=(X,C)$, and inverse calibration weights account for selection on $W$.
Maintain the iid sampling and calibration rule of
Assumption~\ref{ass:function-experiment}, with $e(x,c)\ge e_*>0$ for
$G_X$-almost every $x$ and every level vector $c$ permitted by the model.
Assume correct specification with fixed $G$ and strictly ordered finite
cutpoints. The prior must be proper and assign positive mass to joint
neighborhoods of $f_0$ in $L^4(G)$, the true measurement parameters,
and $\sigma_0$. In linear ordinal probit, assume a
fixed positive definite score covariance and inputs with finite fourth moments.
Near the true parameters each cell probability must be continuous in those
parameters and at least $b\exp\{-B(1+\|u\|^2)\}$ for some $b,B>0$.
For deterministic thresholds on known scores, assume bounded score densities
near the cutpoints. The prior on any unknown cutpoints is independent of
$(f,\sigma)$ and has a continuous positive density near the truth.

Moving a deterministic cutpoint can make some calibrated records
impossible under the proposed model. If the affected inputs have positive
$G$-probability, the observed-data KL divergence is infinite. We therefore bound the posterior denominator directly
(Lemmas~\ref{lem:denominator-transfer} and~\ref{lem:denominator}).
For $k$ unknown cutpoints, a box of radius $n^{-2}$ about their true values
has prior mass of order $n^{-2k}$. With probability $1-O(n^{-1})$, no
sampled score lies within $n^{-2}$ of a true cutpoint. Every vector in the
box then reproduces all sampled levels, so restricting the complete-data
integral to the box costs only this polynomial factor.
Write $D_n$ and $D_n^{\rm c}$ for the observed-data and complete-data
likelihood ratios integrated over the prior. For any deterministic $b_n>0$,
\[
 D_n\ge E_0(D_n^{\rm c}\mid O_{1:n}),\qquad
 P_0(D_n<b_n/2)\le 2P_0(D_n^{\rm c}<b_n).
\]
Thus a lower bound for $D_n^{\rm c}$ transfers to $D_n$ even though the
scores of uncalibrated individuals are unobserved.

\paragraph{Prospective imputation.}
We measure error by the squared Hellinger distance between the prospective
imputation law and $Q_0(\cdot\mid W)$. We average over the true law of $W$. Under either measurement model, the average tends to zero in
sampling probability (Theorem~\ref{thm:surface-recovery}, part~3).
This result needs no additional lower bound on the noise scale. Different measurement
parameters may induce the same conditional law.

\paragraph{Training imputation at a specified truth.}
An observed response reweights the input law through the surface and the
noise scale. The calibrated residual score in
Proposition~\ref{prop:surface-calibration-test} detects surface errors at
$\sigma_0$ and rules out scales exceeding $\sigma_0$ by any fixed amount.
A smaller scale can offset the effect of a surface error on the expected
score. Suppose that for every $0<\delta<\sigma_0$, the posterior mass on
$\sigma<\sigma_0-\delta$ tends to zero in sampling probability.
Then the posterior recovers $f_0$ in $d_H$ in sampling probability.
If $P_0(R=0)>0$, the training imputation limit also follows
(Lemma~\ref{lem:noise-barrier}). This lower-noise condition remains
unverified at a specified truth.

\paragraph{Surface recovery under the joint prior.}
For almost every $(f_0,\psi_0,\sigma_0)$ under the joint prior used in the
fits, the posterior expected squared $L^2(G)$ error of $f$ tends to zero
almost surely (Lemma~\ref{lem:doob-recovery}). A specified truth can lie
in the support of the prior and still fall outside this set.

\begin{samepage} %
\Needspace{10\baselineskip} %
\section{Numerical Studies}
\label{sec:numerical-studies}

Study~I examines within-grade variation for a single continuous input.
Study~II considers several noisy ordinal items with sparse combinations
of levels. In both studies we assess surface estimation, input imputation,
and response prediction
(Theorem~\ref{thm:function-consistency} and Remark~\ref{sec:individual-recovery}).
\end{samepage} %

\subsection{Design and comparisons}
\label{sec:simulation-protocol}
\label{sec:sim-univariate-deterministic}

\begin{figure}[!t]
\centering
\captionsetup{skip=4pt}
\includegraphics[width=\linewidth]{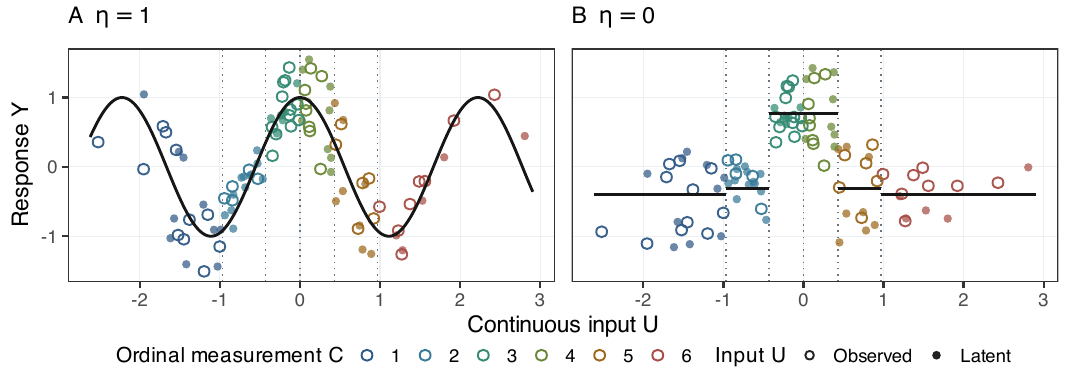}
\caption{Study~I responses by input value. Black lines show the true mean at $X=0$ for (A) $\eta=1$ and (B) $\eta=0$. Dotted lines mark cutpoints.}
\label{fig:simulation-design-data}
\end{figure}

In each core setting, all methods use the same 50 datasets.
Each dataset has 100 training and 100 test observations.
We use a Latin hypercube for training $X$, standardize $X$ and $Y$, and
estimate the nuisance parameters.
In Study~I, $X\in[-2,2]$ and the sextiles of $U\sim N(0,1)$ define six levels $C=T(U)$.
We add Gaussian noise with standard deviation $0.1$ to the surface
\begin{equation}
\label{eq:study1-heterogeneity-dgm-main}
f_{0,\eta}(x,u)=0.5\sin(\pi x/2)+\bar h(x,c)
 +\eta\{h(x,u)-\bar h(x,c)\},\qquad c=T(u),\quad \eta\in\{0,1\},
\end{equation}
where $h(x,u)=\cos(0.9\pi u)+0.35(x/2)\sin(0.9\pi u)$ and
$\bar h(x,c)=E\{h(x,U)\mid C=c\}$. At each $(x,c)$, both surfaces give the same mean
$m_0(x,c)=0.5\sin(\pi x/2)+\bar h(x,c)$. At $\eta=1$ the surface varies smoothly within
and across levels. At $\eta=0$ it is constant within levels at fixed $x$ and can jump at cutpoints
(Figure~\ref{fig:simulation-design-data}). In each regime we reveal nested sets of 0, 20, or 50
training inputs, holding responses and test information fixed.

\begin{figure}[!t]
\centering
\captionsetup{skip=4pt}
\includegraphics[width=\linewidth]{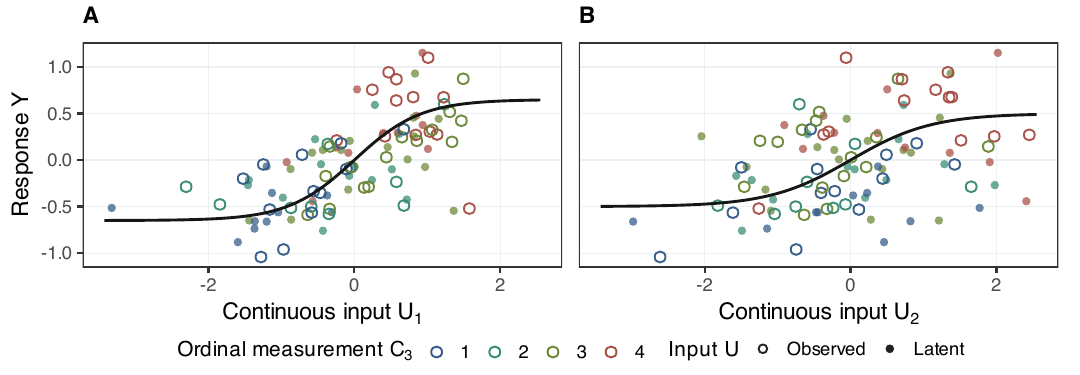}
\caption{Study~II responses by (A) $U_1$ and (B) $U_2$. Black curves show the true mean with other inputs fixed at zero.}
\label{fig:study2-design-data}
\end{figure}

\label{sec:sim-multivariate-probit}
Study~II has two observed covariates and two independent standard normal
inputs. The surface includes main effects and interactions
(Figure~\ref{fig:study2-design-data}). The response noise has standard deviation
$0.12$. Each of four items records the quartile of a noisy linear combination
of the inputs. Many of the 256 combinations are absent from training.
On average, these unseen combinations account for 49.1 of 100 test observations.
In the regular design the measurement errors are Gaussian. We reveal 50 training
input pairs, stratifying on the first two measurements.
Appendices~\ref{app:study1-details} and~\ref{app:study2-details} give the
sampling rules and the calculation of $m_0$.

Figures~\ref{fig:simulation-design-data} and~\ref{fig:study2-design-data}
show all 100 training responses in the first replication. Open circles mark
the 50 measured inputs and dots the 50 withheld values. Color indicates
$C$ in Study~I and $C_3$ in Study~II.

\paragraph{Benchmark information.}
UC--GP, LVGP, and EzGP use all 100 training responses and regress $Y$ on $(X,C)$.
UC--GP estimates unrestricted correlations among levels
\citep{qian2008gaussian,zhou2011simple}. LVGP embeds the levels in a continuous
space \citep{zhang2020latent}, whereas EzGP adds factor-specific effects
\citep{xiao2021ezgp}.

Each complete-case version (--CC)
retains $C$ and adds $U$ as a quantitative predictor. It fits the response model
only to records with measured $U$. When $U^*$ is missing, all three average
predictions at $(X^*,C^*,U^*)$ over common draws of $U^*$ given $C^*$.
The measurement model for these draws uses all training levels and the measured
inputs, without the responses. EIV--GP models $Y$ given $(X,U)$ and uses all
100 responses, including those that inform missing training inputs.

\paragraph{Targets and numerical assessment.}
When calibration identifies the coordinates of $U$, we compare the fitted
surface with $f_0$ and imputed inputs with their withheld values.
For prediction from $(X^*,C^*)$, the targets are $m_0(X^*,C^*)$ and $Y^*$.
We report RMSE, except for the Study~I surface, where we average squared
errors over a grid. For distributions we report the continuous ranked
probability score (CRPS), interval coverage, and width.
We retain all completed fits. Parentheses give Monte Carlo standard errors (MCSEs)
across datasets, computed from paired differences for contrasts.
Appendix~\ref{app:mixing-visual-assessment} assesses MCMC and numerical integration
error within fits separately.

\subsection{Study I: a single coarsened input}

\begin{figure}[!htbp]
\centering
\includegraphics[width=\linewidth]{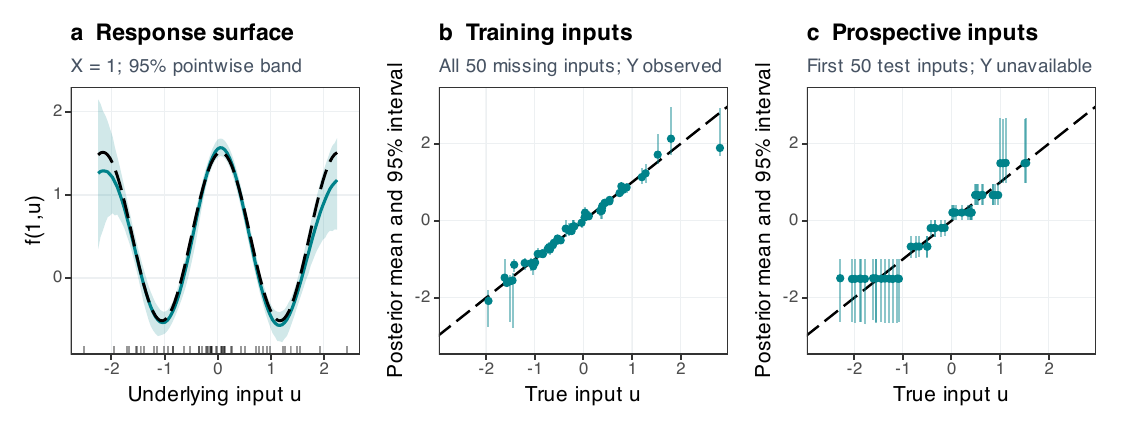}
\caption{Study~I, replication~1 ($\eta=1$, 50 measured inputs). (a) Pointwise 95\% band for $f(1,u)$. (b) Training and (c) prospective input estimates with 95\% intervals.}
\label{fig:simulation-recovery}
\end{figure}

For $\eta=1$ and 50 exact inputs, the estimated surface captures the
dependence on $U$ in the slice at $X=1$ (Figure~\ref{fig:simulation-recovery}).
Across datasets, its grid-averaged squared error is $0.056$ and its nominal 95\% pointwise
intervals attain 96.1\% coverage (Table~\ref{tab:study1-recovery-targets}).

The grade confines $U$ to an interval. Training imputations also use the
response, whereas prospective imputations use only $X$ and the grade
(Figure~\ref{fig:simulation-recovery}(b)--(c)). Even with $f$ known, several
values can fit one response (Remark~\ref{sec:individual-recovery}).
For the 50 missing training inputs, RMSE is $0.162$ and coverage is
96.9\% (Table~\ref{tab:study1-recovery-targets}).

EIV--GP has the lowest RMSE for $m$ and the lowest predictive RMSE and
CRPS (Table~\ref{tab:study1-main-targets}). Relative to LVGP--CC, the best
complete-case benchmark, RMSE falls by 31.0\% for $m$ but only 2.3\% for $Y^*$.
The unmeasured input and response noise still contribute to individual
variation (see~\eqref{eq:predictive-variance-layers}). EIV--GP's 95\%
intervals cover 94.5\% of test responses. On average, they are narrower
than those of LVGP--CC and EzGP--CC.
Slow mixing limits the precision of small score differences and individual interval endpoints.

\begin{table}[H]
\centering\small
\captionsetup{skip=4pt}
\caption{Study~I errors for $m(x,c)$ and $Y^*$ with 50 measured inputs.}
\label{tab:study1-main-targets}
\setlength{\tabcolsep}{3.5pt}
\renewcommand{\arraystretch}{0.96}
\begin{tabular}{@{}llrrr@{}}
\toprule
Regime & Method & RMSE for $m$ & Predictive RMSE & CRPS\\
\midrule
Within-level variation & EIV--GP & \textbf{0.094} (0.004) & \textbf{0.493} (0.006) & \textbf{0.255} (0.003)\\
 & UC--GP & 0.225 (0.008) & 0.536 (0.008) & 0.300 (0.004)\\
 & LVGP & 0.203 (0.008) & 0.529 (0.007) & 0.295 (0.004)\\
 & EzGP & 0.291 (0.013) & 0.572 (0.010) & 0.311 (0.005)\\
 & UC--GP--CC & 0.144 (0.011) & 0.508 (0.008) & 0.266 (0.004)\\
 & LVGP--CC & 0.136 (0.009) & 0.504 (0.007) & 0.263 (0.004)\\
 & EzGP--CC & 0.157 (0.007) & 0.509 (0.007) & 0.269 (0.004)\\
\addlinespace[2pt]
No within-level variation & EIV--GP & 0.151 (0.003) & 0.183 (0.003) & 0.106 (0.001)\\
 & UC--GP & 0.120 (0.015) & 0.162 (0.013) & 0.090 (0.007)\\
 & LVGP & \textbf{0.051} (0.001) & \textbf{0.113} (0.001) & \textbf{0.064} (0.001)\\
 & EzGP & 0.054 (0.002) & 0.114 (0.001) & 0.066 (0.001)\\
 & UC--GP--CC & 0.159 (0.007) & 0.190 (0.006) & 0.102 (0.003)\\
 & LVGP--CC & 0.085 (0.004) & 0.134 (0.003) & 0.075 (0.002)\\
 & EzGP--CC & 0.107 (0.004) & 0.148 (0.003) & 0.082 (0.001)\\
\bottomrule
\end{tabular}
\par\smallskip
\begin{minipage}{0.92\linewidth}
\footnotesize\raggedright
Only EIV--GP and the --CC methods use the 50 exact inputs. Bold marks the
lowest mean loss in each regime across 50 datasets. Parentheses give replication MCSEs.
\end{minipage}
\end{table}

At $\eta=0$, by contrast, the response law is constant in $u$ within a
grade at fixed $x$. The response therefore adds no information about $u$
(see~\eqref{eq:record-input-update}). A smooth GP can nevertheless infer
spurious variation within a grade. LVGP has the smallest error on all three measures. Its predictive
RMSE is $0.0699$ below EIV--GP's (paired MCSE $0.0028$). With 50 exact inputs, EIV--GP's nominal 95\% intervals cover 99.7\% of responses,
87.5\% of true level means, and 83.2\% of withheld inputs.

\paragraph{Effect of calibration.}\label{sec:study1-calibration}
At $\eta=1$, revealing 50 training inputs reduces EIV--GP's RMSE for $m$ by 44\%
relative to zero calibration. Predictive RMSE falls from $0.514$ to $0.502$ to $0.493$
with 0, 20, and 50 measured inputs. Increasing the number measured from 20 to 50 reduces surface error by 43\%
(Table~\ref{tab:study1-recovery-targets}). At $\eta=0$, revealing 50 inputs
raises predictive RMSE by $0.0135$ (paired MCSE $0.0019$) relative to zero calibration.

\begin{table}[H]
\centering\small
\captionsetup{skip=4pt}
\caption{Study~I errors and interval coverage for $m$, $f$, and $U$ at $\eta=1$.}
\label{tab:study1-recovery-targets}
\setlength{\tabcolsep}{3.5pt}
\renewcommand{\arraystretch}{0.96}
\begin{tabular}{@{}llrrr@{}}
\toprule
Quantity & Exact training inputs & Error & Coverage (\%) & Width\\
\midrule
$m(x,c)$ & 20 & 0.126 (0.006) & 96.4 (0.7) & 0.493 (0.007)\\
$m(x,c)$ & 50 & 0.094 (0.004) & 96.6 (0.6) & 0.368 (0.006)\\
\addlinespace[2pt]
$f(x,u)$ & 20 & 0.098 (0.008) & 95.7 (0.5) & 0.961 (0.016)\\
$f(x,u)$ & 50 & 0.056 (0.004) & 96.1 (0.4) & 0.689 (0.013)\\
\addlinespace[2pt]
$U$ & 20 & 0.175 (0.010) & 97.4 (0.3) & 0.534 (0.009)\\
$U$ & 50 & 0.162 (0.013) & 96.9 (0.4) & 0.424 (0.006)\\
\bottomrule
\end{tabular}
\par\smallskip
\begin{minipage}{0.92\linewidth}
\footnotesize\raggedright
Error is RMSE for $m$ and $U$, and grid-averaged squared error for $f$.
Entries are means (replication MCSEs). Coverage and width refer to 95\%
intervals. Imputation scores use the training inputs still missing at each calibration size.
\end{minipage}
\end{table}

\Needspace{8\baselineskip}
\subsection{Study II: multiple noisy ordinal measurements}

We first increase the number of measured training pairs from 20 to 50.
At independent test inputs, RMSE for $f$ falls by $0.0200$ (paired MCSE
$0.0026$). For $m$ it falls by $0.0162$ ($0.0019$). With 50 pairs, the
95\% intervals for both means attain 96--97\% coverage
(Table~\ref{tab:simulation-aggregate-recovery}).

Individual inputs remain uncertain even with four items and a training
response. The 95\% intervals for $U_1$ and $U_2$ average 1.65 and 1.93
standard deviations in width, respectively. Coverage is 94--95\%.

We checked mixing at five test locations. In 44 of 50 fits, all
monitored posterior summaries had $\widehat R\leq1.01$ and bulk and tail
ESS of at least 400. Only one fit also passed the checks for model
parameters and individual missing training inputs. The measured inputs
remained fixed. Even when the summaries passed, some input intervals
varied substantially across chains. Appendix~\ref{app:mixing-visual-assessment}
compares endpoints across chains and between the two halves of each run.

\begin{table}[!htbp]
\centering\small
\captionsetup{skip=4pt}
\caption{Study~II estimates of $f$, $m$, and missing inputs with 50 measured pairs.}
\label{tab:simulation-aggregate-recovery}
\setlength{\tabcolsep}{3.5pt}
\renewcommand{\arraystretch}{0.96}
\begin{tabular}{@{}llrrr@{}}
\toprule
Measured input pairs & Quantity & RMSE & Coverage (\%) & Width\\
\midrule
50 & $f$ & 0.114 (0.003) & 96.7 (0.5) & 0.426 (0.006)\\
50 & $m$ & 0.092 (0.002) & 96.0 (0.7) & 0.355 (0.004)\\
50 & $U_1$ & 0.452 (0.008) & 94.6 (0.5) & 1.652 (0.015)\\
50 & $U_2$ & 0.513 (0.008) & 94.4 (0.5) & 1.934 (0.018)\\
\bottomrule
\end{tabular}
\par\smallskip
\begin{minipage}{0.92\linewidth}
\footnotesize\raggedright
Means (replication MCSEs) over 50 datasets with four noisy ordinal measurements.
Coverage and width refer to marginal 95\% intervals.
\end{minipage}
\end{table}

With 50 measured pairs, EzGP has the lowest CRPS among the level-based
benchmarks. EIV--GP lowers this score by 21.6\% (Table~\ref{tab:study2_comparison}).
Despite their smaller width, EIV--GP's intervals cover 95.4\% of test
responses, compared with 90.8\% for EzGP. Relative to LVGP--CC, which uses the same
measured pairs, CRPS falls by $0.0222$ (paired MCSE $0.0022$).

\begin{table}[!htbp]
\centering\small
\captionsetup{skip=4pt}
\caption{Study~II response prediction with 50 measured training pairs.}
\label{tab:study2_comparison}
\setlength{\tabcolsep}{3.5pt}
\renewcommand{\arraystretch}{0.96}
\begin{tabular}{@{}llrrrr@{}}
\toprule
Setting & Method & RMSE & CRPS & Coverage (\%) & Width\\
\midrule
Gaussian $q=4$ & EIV--GP & \textbf{0.288} (0.004) & \textbf{0.159} (0.002) & 95.4 (0.4) & 1.142 (0.009)\\
 & UC--GP & 0.459 (0.013) & 0.259 (0.007) & 86.7 (1.0) & 1.368 (0.048)\\
 & LVGP & 0.358 (0.007) & 0.203 (0.004) & 82.9 (1.2) & 0.988 (0.018)\\
 & EzGP & 0.361 (0.005) & 0.202 (0.003) & 90.8 (0.6) & 1.248 (0.014)\\
\bottomrule
\end{tabular}
\par\smallskip
\begin{minipage}{0.92\linewidth}
\footnotesize\raggedright
Only EIV--GP uses the measured inputs. We report means across 50 datasets
with replication MCSEs in parentheses. Coverage and width summarize 95\% predictive intervals.
Bold marks the lowest mean loss in each column.
\end{minipage}
\end{table}

Next we hold the training responses and measured pairs fixed.
Adding two items increases the frequency of unseen combinations, yet
CRPS falls by $0.0296$ (paired MCSE $0.0015$). With four items,
EIV--GP improves on LVGP by $0.0545$ ($0.0056$) in CRPS for unseen
combinations and by $0.0347$ ($0.0039$) for combinations seen in training.

To assess how training responses inform missing inputs, we compare the
joint posterior with a cut posterior under Gaussian measurement errors.
Both fits use the same priors and kernel. The cut fit draws missing inputs
and measurement parameters from the ordinal and exact measurements alone.
At each draw it then fits the GP to all training responses.

With 50 measured pairs, the cut fit yielded scores on 14 of the 50 datasets.
On these 14, the joint fit reduced surface RMSE from $0.151$ to $0.119$ and
predictive RMSE from $0.310$ to $0.295$. The joint fit's predictive RMSE in
Table~\ref{tab:study2_comparison} is $0.288$ across all 50 datasets.
With 20 measured pairs, the 28 matched datasets gave RMSE reductions of
$0.0599$ for $f$ and $0.0253$ for $Y^*$ (paired MCSEs $0.0054$ and
$0.0029$, Appendix Table~\ref{tab:followup-feedback}).

Finally, we replaced the Gaussian measurement errors with logistic errors
of equal variance. We assessed only response prediction under this departure.
For the fitted Gaussian model, CRPS was $0.156$, close to $0.159$ under
Gaussian errors. EzGP gave $0.202$ under logistic errors.

\section{Data Applications}
\label{sec:real-data}

We formed oxygen bands from measured concentrations. In the two clinical
cohorts, we used the grades and ratings recorded in practice. Both clinical
analyses used a multivariate ordinal probit model with $U\perp X$ and
$Y\perp C\mid X,U,f$.

In each of five folds, nested calibration sets supplied exact inputs for
0\%, about 20\%, or about 50\% of the training sample. At 20\% and 50\%, we
used the same masked training records to assess imputation. Their responses
informed the imputations. We withheld all test responses.

Panel~A of each prediction table compares methods using only covariates
and ordinal levels \citep{zhou2011simple,zhang2020latent,xiao2021ezgp}.
Panel~B then isolates the effect of revealing continuous inputs for a test
subset. We score the full test fold twice, holding the calibrated EIV--GP
fit fixed. Finally, panel~C compares methods on the measured subset alone.
EIV--GP uses all training responses, whereas the --CC methods use only
calibrated records.

The counts $(n,n_c)$ give the number of training responses used and the
number with measured inputs. Entries give five-fold means (SDs) for RMSE
and coverage of equal-tailed 95\% predictive intervals. Bold marks the
lowest mean RMSE in each comparison.

Figures~\ref{fig:ocean-main-inference}, \ref{fig:oai-main-inference}, and
\ref{fig:adni-main-inference} use the same layout. Panel~A shows imputed
inputs with 95\% posterior intervals. Panels~B and C show $f(x,u)$ and
$m(x,c)$, respectively. Shading denotes pointwise 95\% credible bands.

\Needspace{8\baselineskip}%
  \paragraph{Methods for the clinical applications.}
  We obtained the radiographic assessments and MRI measurements of the knee from the
  Osteoarthritis Initiative (OAI) database, collection 2343 in the NIMH Data
  Archive.

  {Data used in the preparation of this article were obtained from the Alzheimer's Disease
  Neuroimaging Initiative (ADNI) database (\href{https://adni.loni.usc.edu/}{adni.loni.usc.edu}).
  The ADNI was launched in 2003 as a public-private partnership, led by Principal
  Investigator Michael W. Weiner, MD. The primary goal of ADNI has been to test whether
  serial magnetic resonance imaging (MRI), positron emission tomography (PET), other
  biological markers, and clinical and neuropsychological assessment can be combined to
  measure the progression of mild cognitive impairment (MCI) and early Alzheimer's disease (AD).}

  \Needspace{5\baselineskip}%
  We downloaded the cognitive composite, Everyday Cognition (ECog), and
  FDG-PET files from ADNI on September~28, 2026 (UTC). The MRI measurements
  and PET quality-control data came from \texttt{ADNIMERGE2} version~0.1.1
  (November~12, 2025 data snapshot), which we downloaded on July~6, 2026 (UTC).\par

\subsection{Oxygen levels and silicate in the North Pacific}
\label{sec:ocean-si}

\begin{figure}[H]
\centering
\includegraphics[width=\linewidth]{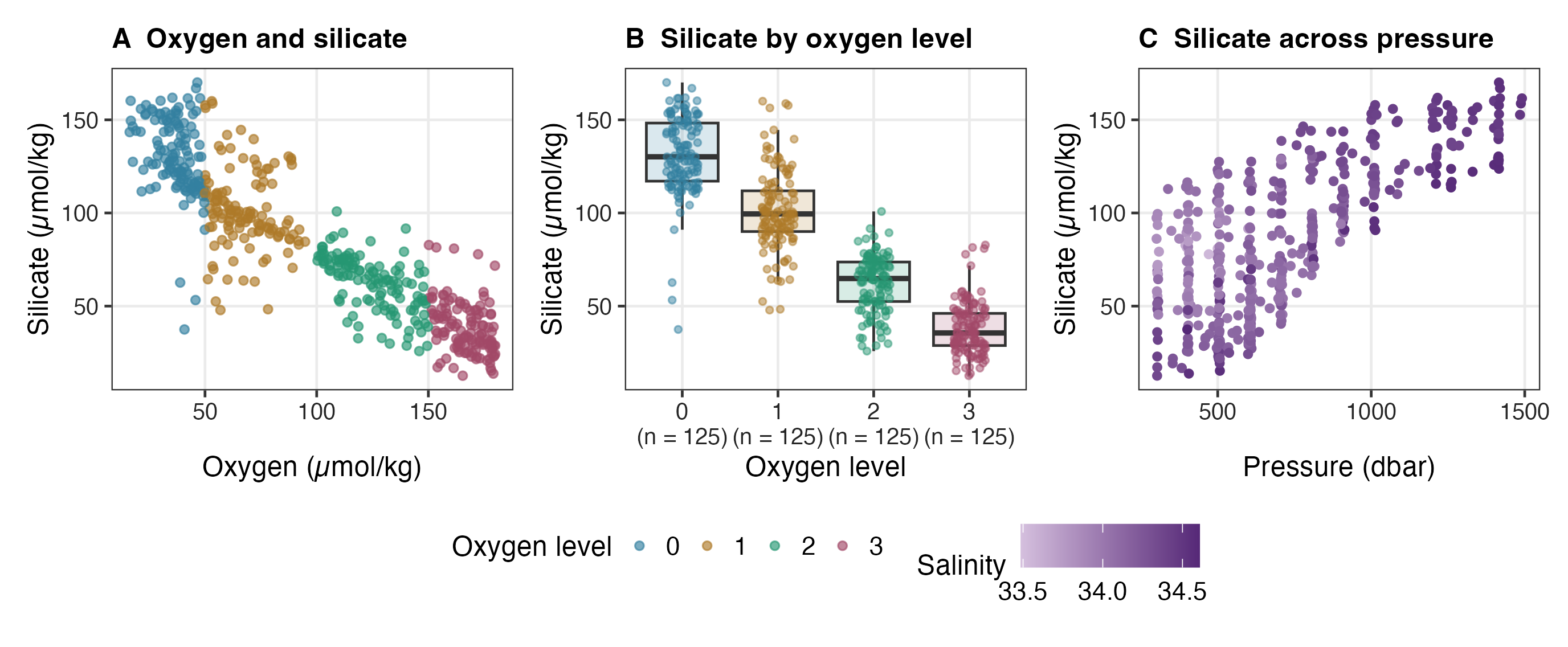}
\caption{North Pacific silicate by (A) oxygen concentration, (B) oxygen band, and (C) pressure. Color in C denotes salinity.}
\label{fig:ocean-raw-data}
\end{figure}

We selected 500 North Pacific profiles at 300--1500 dbar from
GLODAPv2.2023 \citep{lauvset2024annual}. Each of four oxygen bands
contained 125 profiles. Silicate varied within every band
(Figure~\ref{fig:ocean-raw-data}). Oxygen reflects ventilation and
respiration, while silicate reflects biological cycling and water-mass transport
\citep{keeling2010ocean,treguer2021reviews}.
We selected oxygen concentrations between 0 and 180 $\mu\mathrm{mol}\,\mathrm{kg}^{-1}$
and formed the levels using cutpoints of 50, 100, and 150 in these units. In modeling
silicate from salinity, log pressure, and oxygen, we treated the cutpoints as unknown.
Calibration balanced salinity and
log pressure within levels. Because some cruises span folds, validation concerns
new profiles within this cohort.

\begin{figure}[H]
\centering
\includegraphics[width=\linewidth]{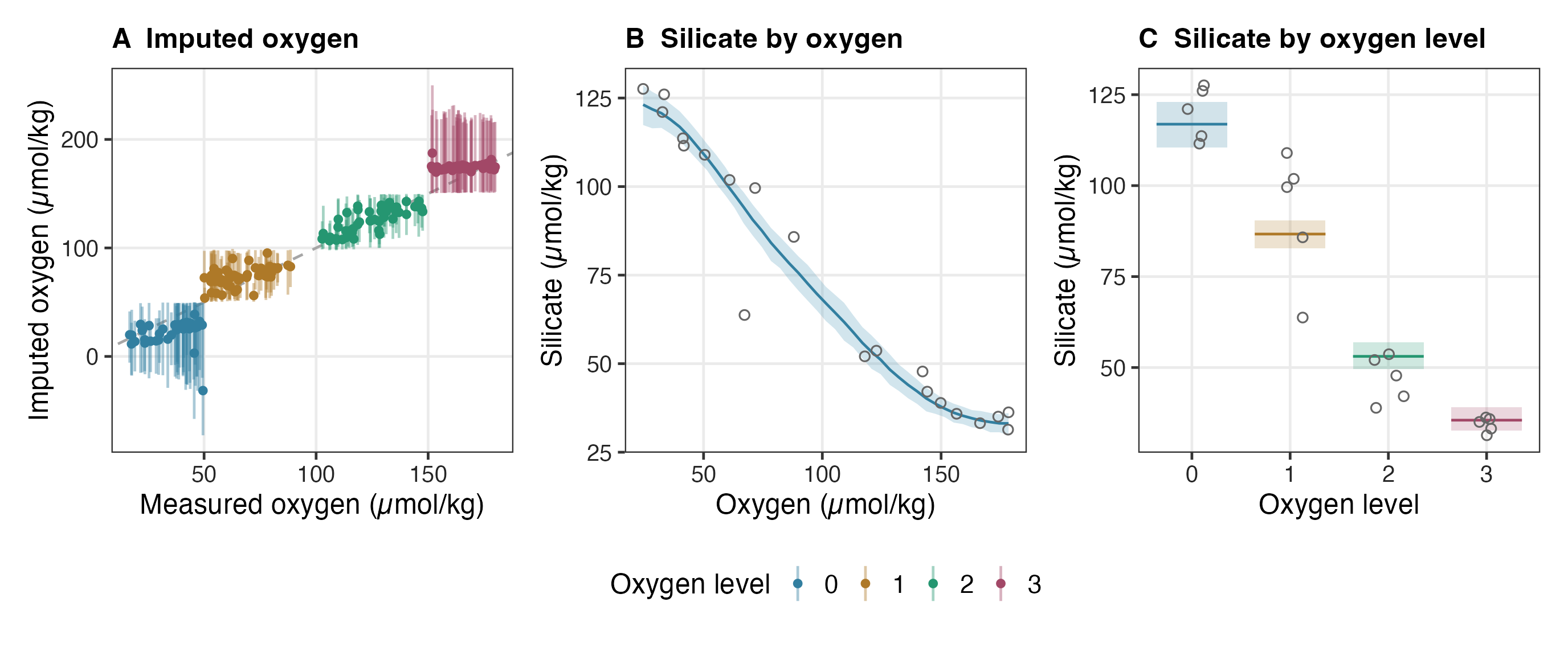}
\caption{Ocean fold~1 (50\% calibration). (A) Imputed oxygen. Mean silicate by (B) oxygen concentration and (C) band at salinity 34.15 and 600 dbar. Circles show five profiles per band.}
\label{fig:ocean-main-inference}
\end{figure}

At salinity 34.15 and 600 dbar, fitted mean silicate decreased with oxygen over the
plotted range, including within oxygen levels (Figure~\ref{fig:ocean-main-inference}B--C).
Increasing training calibration from 20\% to 50\% reduced oxygen
imputation RMSE from 13.82 to 12.81 $\mu\mathrm{mol}\,\mathrm{kg}^{-1}$.
Even at 50\%, nominal 95\% intervals covered only 82.4\% of masked values
in the 50--100 band (Figure~\ref{fig:ocean-main-inference}A and
Appendix~Table~\ref{tab:ocean-imputation}).

With salinity, log pressure, and oxygen level alone, LVGP had the lowest
mean RMSE (Table~\ref{tab:ocean-main-comparison}A). For EIV--GP, revealing
oxygen reduced full-fold RMSE in every fold (panel~B). At 20\% training
calibration we revealed 20 of 100 test concentrations. Mean RMSE fell from
9.20 to 8.57 $\mu\mathrm{mol}\,\mathrm{kg}^{-1}$. At 50\% calibration we
revealed 50 concentrations, and mean RMSE fell from 9.47 to 8.11.

EIV--GP also had the lowest mean RMSE on both measured subsets (panel~C).
At 50\% calibration its 95\% intervals covered 89.6\% of responses.

\begin{table}[H]\centering\small
\caption{Silicate prediction from oxygen bands and measured concentrations.}\label{tab:ocean-main-comparison}
\setlength{\tabcolsep}{2pt}\renewcommand{\arraystretch}{0.94}
\begin{tabular*}{\linewidth}{@{\extracolsep{\fill}}lcccccc@{}}
\toprule
\multicolumn{7}{@{}l}{\textit{A. No exact training oxygen measurements (100 test profiles)}}\\
Method & \multicolumn{2}{c}{Training $(n,n_c)$} & \multicolumn{2}{c}{RMSE} & \multicolumn{2}{c}{Coverage (\%)}\\
\cmidrule(lr){2-3}\cmidrule(lr){4-5}\cmidrule(lr){6-7}
EIV--GP & \multicolumn{2}{c}{$(400,0)$} & \multicolumn{2}{c}{9.40 (1.35)} & \multicolumn{2}{c}{94.6 (2.1)}\\
UC--GP & \multicolumn{2}{c}{$(400,0)$} & \multicolumn{2}{c}{12.29 (2.88)} & \multicolumn{2}{c}{95.4 (2.5)}\\
LVGP & \multicolumn{2}{c}{$(400,0)$} & \multicolumn{2}{c}{\textbf{9.11} (0.91)} & \multicolumn{2}{c}{93.6 (1.7)}\\
EzGP & \multicolumn{2}{c}{$(400,0)$} & \multicolumn{2}{c}{9.42 (1.26)} & \multicolumn{2}{c}{91.2 (2.6)}\\
\midrule
\multicolumn{7}{@{}l}{\textit{B. Fixed EIV--GP fits (100 test profiles)}}\\
 & \multicolumn{3}{c}{20\% of training profiles} & \multicolumn{3}{c}{50\% of training profiles}\\
\cmidrule(lr){2-4}\cmidrule(lr){5-7}
Test inputs & Training $(n,n_c)$ & RMSE & Coverage (\%) & Training $(n,n_c)$ & RMSE & Coverage (\%)\\
All $U$ masked & $(400,80)$ & 9.20 (1.25) & 96.8 (1.9) & $(400,200)$ & 9.47 (1.37) & 96.6 (1.7)\\
Some $U$ observed & $(400,80)$ & \textbf{8.57} (0.77) & 96.8 (1.9) & $(400,200)$ & \textbf{8.11} (1.02) & 93.6 (3.1)\\
\midrule
\multicolumn{7}{@{}l}{\textit{C. Method comparison on test profiles with measured oxygen}}\\
 & \multicolumn{3}{c}{20\% of training profiles (20 test)} & \multicolumn{3}{c}{50\% of training profiles (50 test)}\\
\cmidrule(lr){2-4}\cmidrule(lr){5-7}
Method & Training $(n,n_c)$ & RMSE & Coverage (\%) & Training $(n,n_c)$ & RMSE & Coverage (\%)\\
EIV--GP & $(400,80)$ & \textbf{6.45} (0.93) & 95.0 (5.0) & $(400,200)$ & \textbf{7.19} (0.98) & 89.6 (4.6)\\
UC--GP--CC & $(80,80)$ & 12.99 (3.99) & 92.0 (5.7) & $(200,200)$ & 11.42 (4.73) & 92.0 (3.5)\\
LVGP--CC & $(80,80)$ & 9.06 (1.25) & 91.0 (4.2) & $(200,200)$ & 7.80 (1.17) & 91.2 (5.0)\\
EzGP--CC & $(80,80)$ & 9.14 (2.92) & 92.0 (6.7) & $(200,200)$ & 8.24 (1.69) & 91.2 (4.6)\\
\bottomrule\end{tabular*}
\par\smallskip\begin{minipage}{\linewidth}\footnotesize
RMSE is in $\mu\mathrm{mol}\,\mathrm{kg}^{-1}$. Panel~C scores the 20 or 50
profiles with oxygen revealed in panel~B.
\end{minipage}\end{table}

\subsection{Joint-space width from radiographic grades in OAI}
\label{sec:oai-jsw}

\begin{figure}[H]
\centering
\includegraphics[width=\linewidth]{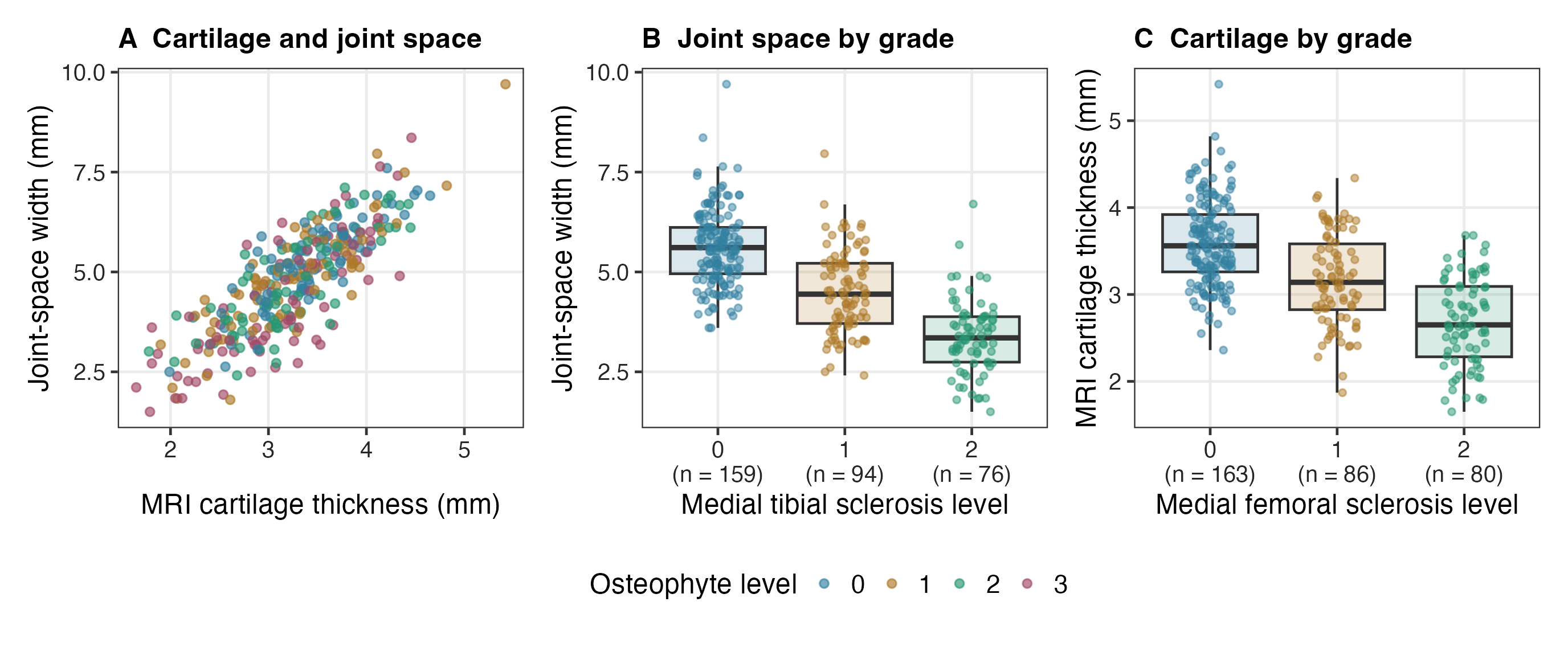}
\caption{OAI knees. (A) Joint-space width versus cartilage thickness by osteophyte grade. (B) Width by tibial sclerosis. (C) Thickness by femoral sclerosis.}
\label{fig:oai-raw-data}
\end{figure}

We studied one knee from each of 329 women in OAI \citep{oaiDataCollection}.
Wider medial joint spaces accompanied thicker medial femorotibial cartilage
at baseline. Both varied within sclerosis grades (Figure~\ref{fig:oai-raw-data}).
Eight radiographic items graded osteophytes (bone spurs) and sclerosis
(increased bone density). Measuring cartilage thickness required a separate
MRI scan and segmentation \citep{roth2017jsw}.

\begin{figure}[H]
\centering
\includegraphics[width=\linewidth]{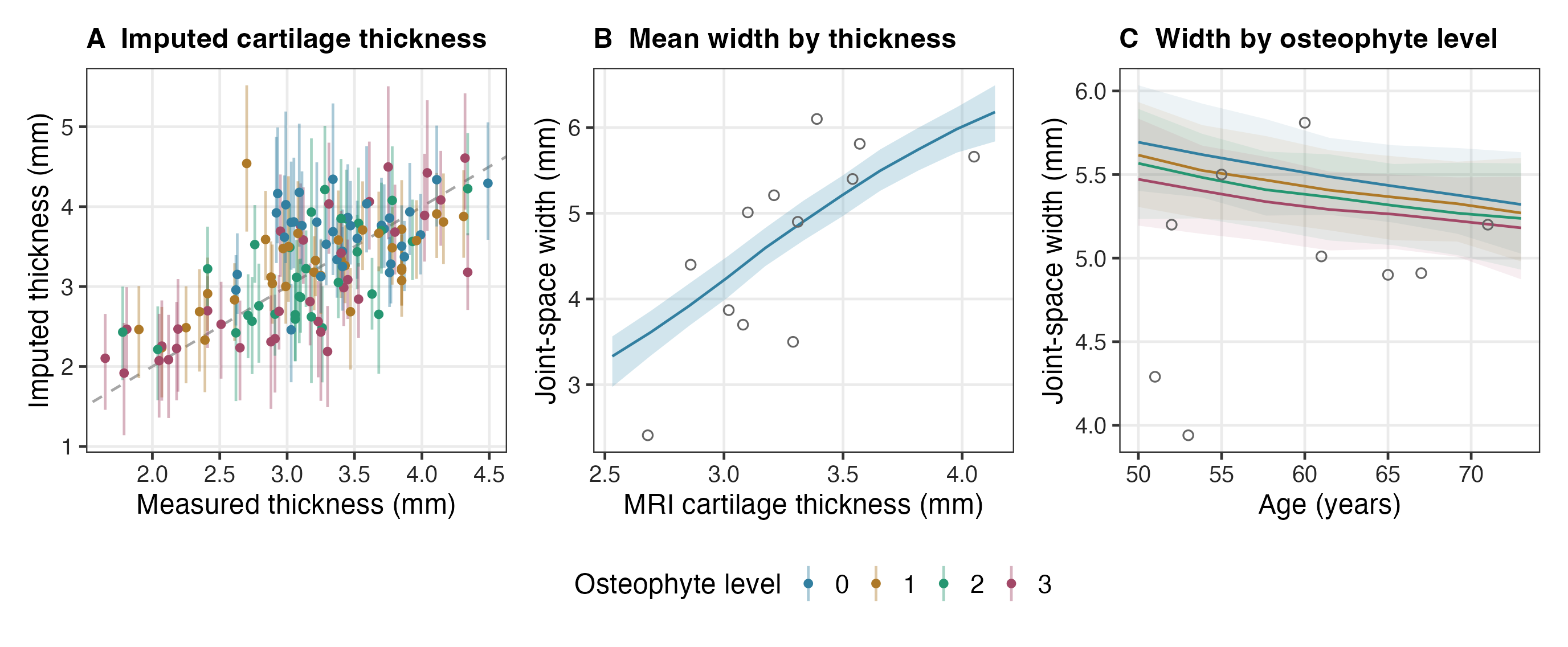}
\caption{OAI fold~5 (50\% calibration). (A) Imputed cartilage thickness. Mean joint-space width by (B) thickness and (C) age and osteophyte grade. Circles show responses at original covariate values.}
\label{fig:oai-main-inference}
\end{figure}

We fixed age, body mass index, and height at their training-fold medians.
With MRI available for half the training knees, fitted mean joint-space
width increased with cartilage thickness in all five folds
(Figure~\ref{fig:oai-main-inference}B and Appendix~Figure~\ref{fig:oai-all-surfaces}).
In panel~C, mean width declined with age but differed little across
medial femoral osteophyte grades.

With MRI available for 20\% of training knees, thickness imputation
RMSE was 0.522 mm. Raising the fraction to 50\% reduced RMSE to 0.494 mm.
However, coverage of nominal 95\% intervals rose from 66.3\% to only
76.1\% (Figure~\ref{fig:oai-main-inference}A). Given measured thickness,
the model reproduced individual grade frequencies more closely than
associations between items (Appendix~Table~\ref{tab:clinical-ordinal-checks}).

Using age, body mass index, height, and grades alone, EIV--GP had
10.4\% lower mean RMSE than LVGP
(Table~\ref{tab:oai-prediction}A). Revealing MRI for a grade-stratified
test subset had different effects at the two calibration levels (panel~B).
At 20\%, mean full-fold RMSE rose from 0.932 to 0.948 mm. At 50\%, it
fell from 0.949 to 0.870 mm.

On the measured knees, we compared EIV--GP with the best complete-case
method at each calibration level (panel~C). At 20\%, mean RMSE was 0.862 mm
for EIV--GP and 0.868 mm for EzGP--CC. At 50\%, the corresponding values
were 0.763 mm for EIV--GP and 0.799 mm for LVGP--CC.

\begin{table}[H]\centering\small
\caption{Joint-space width prediction with and without MRI measurements.}\label{tab:oai-prediction}
\setlength{\tabcolsep}{2pt}\renewcommand{\arraystretch}{0.94}
\begin{tabular*}{\linewidth}{@{\extracolsep{\fill}}lcccccc@{}}
\toprule
\multicolumn{7}{@{}l}{\textit{A. No training cartilage thickness (65 or 66 test knees)}}\\
Method & \multicolumn{2}{c}{Training $(n,n_c)$} & \multicolumn{2}{c}{RMSE} & \multicolumn{2}{c}{Coverage (\%)}\\
\cmidrule(lr){2-3}\cmidrule(lr){4-5}\cmidrule(lr){6-7}
EIV--GP & \multicolumn{2}{c}{$(263/264,0)$} & \multicolumn{2}{c}{\textbf{0.922} (0.108)} & \multicolumn{2}{c}{95.1 (4.2)}\\
UC--GP & \multicolumn{2}{c}{$(263/264,0)$} & \multicolumn{2}{c}{1.206 (0.162)} & \multicolumn{2}{c}{91.2 (2.2)}\\
LVGP & \multicolumn{2}{c}{$(263/264,0)$} & \multicolumn{2}{c}{1.029 (0.159)} & \multicolumn{2}{c}{88.5 (7.2)}\\
EzGP & \multicolumn{2}{c}{$(263/264,0)$} & \multicolumn{2}{c}{1.466 (0.242)} & \multicolumn{2}{c}{90.9 (6.0)}\\
\midrule
\multicolumn{7}{@{}l}{\textit{B. Fixed EIV--GP fits (65 or 66 test knees)}}\\
 & \multicolumn{3}{c}{20\% of training knees} & \multicolumn{3}{c}{50\% of training knees}\\
\cmidrule(lr){2-4}\cmidrule(lr){5-7}
Test inputs & Training $(n,n_c)$ & RMSE & Coverage (\%) & Training $(n,n_c)$ & RMSE & Coverage (\%)\\
All $U$ masked & $(263/264,53)$ & \textbf{0.932} (0.104) & 95.1 (3.0) & $(263/264,132)$ & 0.949 (0.096) & 95.4 (2.4)\\
Some $U$ observed & $(263/264,53)$ & 0.948 (0.128) & 93.6 (4.1) & $(263/264,132)$ & \textbf{0.870} (0.105) & 94.2 (3.9)\\
\midrule
\multicolumn{7}{@{}l}{\textit{C. Method comparison on test knees with measured cartilage thickness}}\\
 & \multicolumn{3}{c}{20\% of training knees (13 test)} & \multicolumn{3}{c}{50\% of training knees (33 test)}\\
\cmidrule(lr){2-4}\cmidrule(lr){5-7}
Method & Training $(n,n_c)$ & RMSE & Coverage (\%) & Training $(n,n_c)$ & RMSE & Coverage (\%)\\
EIV--GP & $(263/264,53)$ & \textbf{0.862} (0.200) & 90.8 (10.0) & $(263/264,132)$ & \textbf{0.763} (0.115) & 93.9 (4.8)\\
UC--GP--CC & $(53,53)$ & 1.498 (0.328) & 52.3 (16.7) & $(132,132)$ & 1.479 (0.273) & 74.5 (9.7)\\
LVGP--CC & $(53,53)$ & 1.117 (0.240) & 26.2 (22.8) & $(132,132)$ & 0.799 (0.135) & 81.8 (11.1)\\
EzGP--CC & $(53,53)$ & 0.868 (0.123) & 98.5 (3.4) & $(132,132)$ & 0.805 (0.098) & 96.4 (5.0)\\
\bottomrule\end{tabular*}
\par\smallskip\begin{minipage}{\linewidth}\footnotesize
RMSE is in millimeters. We sampled the test subsets by grades $(C_1,C_2)$ alone. At 20\% calibration in
fold~5, we retained chains 2 and 3 because chains 1 and 4 stayed in an orientation
with low posterior probability. A four-chain rerun with sign reversals reproduced the five-fold RMSE of
0.862 mm in panel~C (Appendix~\ref{app:oai-mcmc}).
\end{minipage}\end{table}

\subsection{Memory scores from study-partner ratings in ADNI}
\label{sec:adni-memory}

For 233 women in ADNI \citep{adniDataPortal}, we predicted ADNI-Mem
composite scores from age, education, and nine ECog ratings
\citep{crane2012memory,farias2013everyday}. Partners rated eight memory
tasks and one divided-attention task from 1 (better or unchanged) to 4
(consistently much worse).

Without imaging in training or testing, EIV--GP's mean test-fold RMSE was 5.4\% lower than LVGP's (Table~\ref{tab:adni-prediction}A).
For the 154 women whose rating combination was absent from their training
fold, pooled RMSE was 0.829 for EIV--GP and 0.886 for LVGP.

\begin{figure}[H]
\centering
\includegraphics[width=\linewidth]{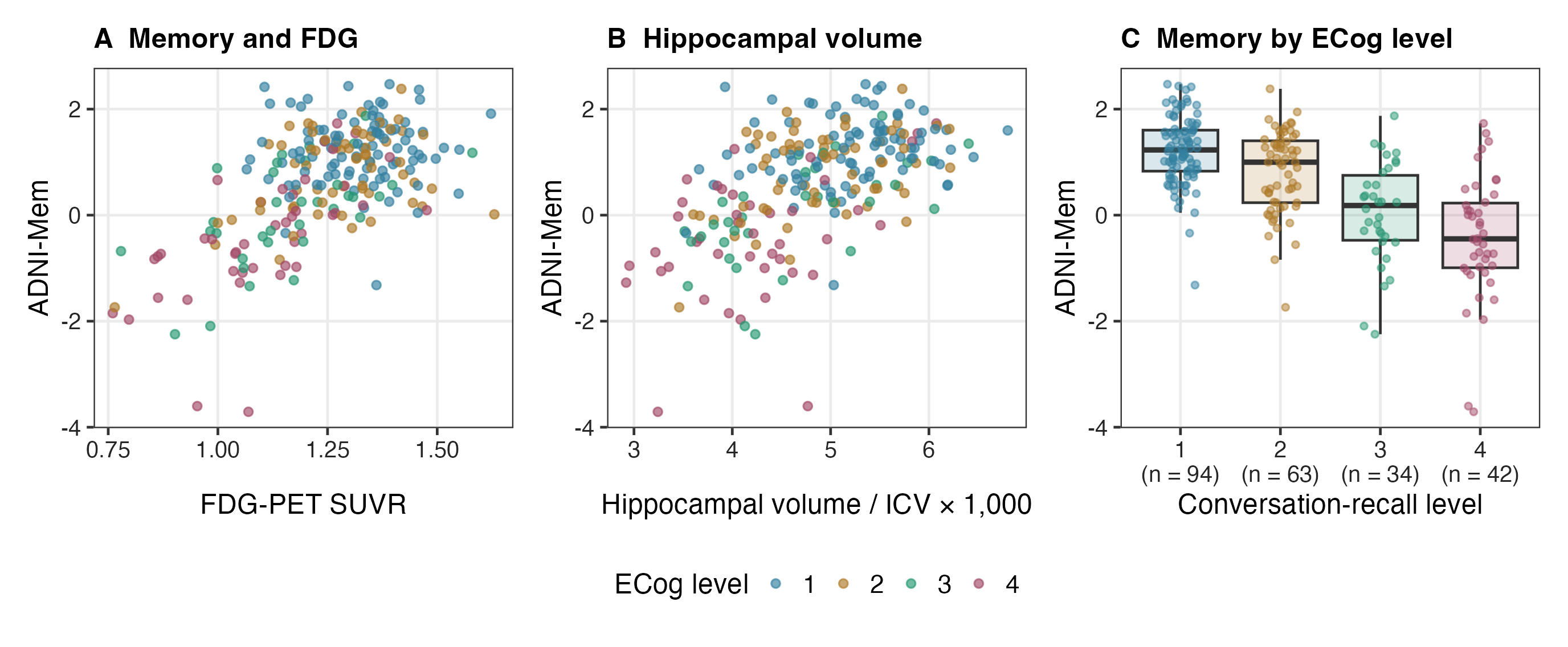}
\caption{ADNI-Mem by (A) FDG uptake, (B) adjusted hippocampal volume, and (C) difficulty recalling conversations. Color denotes the ECog rating.}
\label{fig:adni-raw-data}
\end{figure}

Calibration supplied cerebral fluorodeoxyglucose uptake (PET standardized uptake value
ratio, FDG-PET SUVR) and MRI hippocampal volume adjusted for intracranial volume.
Lower memory scores accompanied lower uptake, smaller adjusted volumes, and greater
reported difficulty recalling conversations ($C_1$, Figure~\ref{fig:adni-raw-data}).

\begin{figure}[H]
\centering
\includegraphics[width=\linewidth]{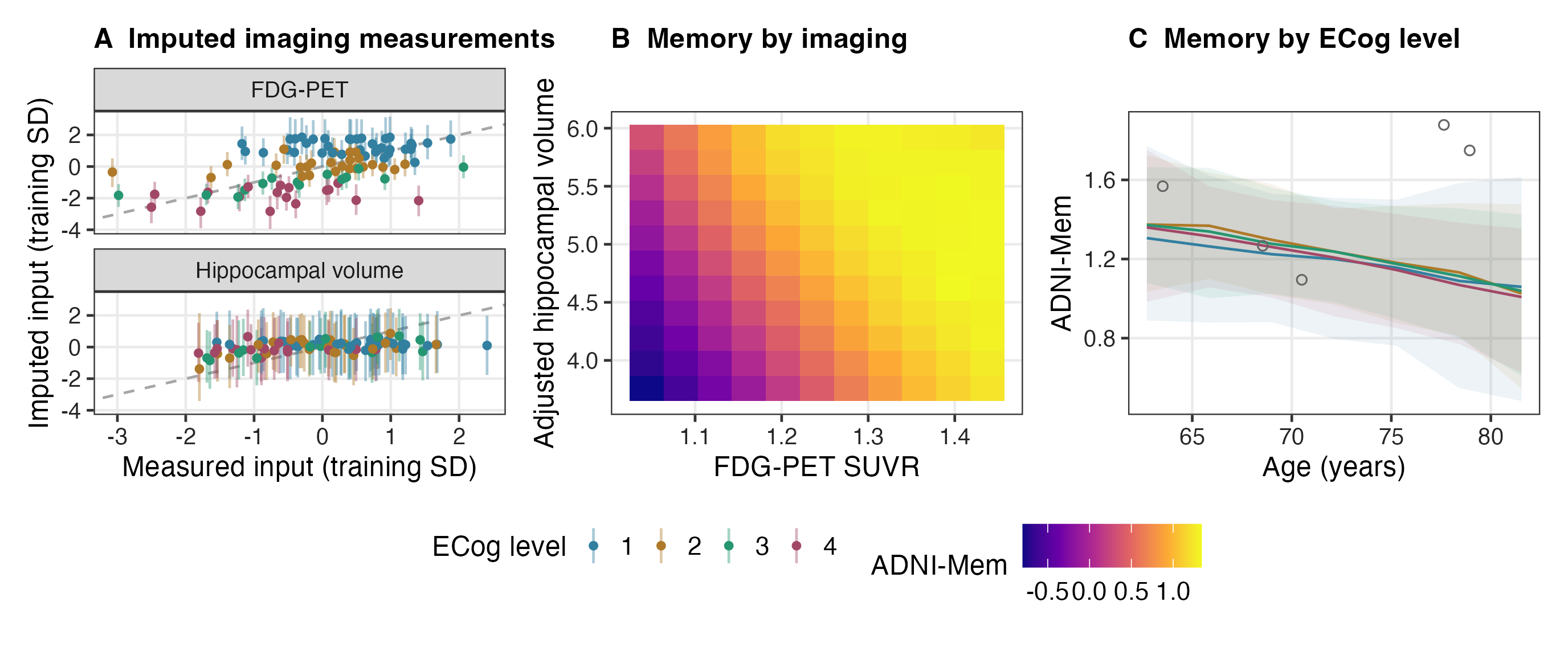}
\caption{ADNI fold~4 (50\% calibration). (A) Imputed imaging inputs. Mean memory by (B) imaging measurements and (C) age and ECog rating. Circles mark five matched participants with $C_1=1$.}
\label{fig:adni-main-inference}
\end{figure}

At the reference age and education, fitted mean memory was lowest when
both imaging measurements were low (Figure~\ref{fig:adni-main-inference}B).
In panel~C we fix education at 18 years and vary the rating for
recalling conversations, holding the other ratings constant. Mean memory
declines with age but varies little across the four rating levels.

For adjusted hippocampal volume, imputation RMSE fell from 1.006 training
SDs at 20\% calibration to 0.877 at 50\%.
At the higher calibration level, nominal 95\% intervals covered 95.7\%
of masked volumes but only
61.3\% of masked FDG measurements (panel~A).
Appendix~Table~\ref{tab:adni-input-recovery} gives results for participants
whose memory scores were withheld.

To check the measurement model, we replicated the ratings conditional on the imaging measurements.
In every fold, fewer than 1\% of replicates had a cross-item discrepancy
as large as observed.

Revealing both imaging measurements for a test subset slightly increased
EIV--GP's mean full-fold RMSE (Table~\ref{tab:adni-prediction}B).
It rose from 0.793 to 0.799 at 20\% calibration and from 0.796 to 0.806
at 50\%. On the measured subsets alone, however, EIV--GP had the lowest
mean RMSE at both levels (panel~C).

\begin{table}[H]\centering\small
\caption{Memory prediction with and without imaging.}\label{tab:adni-prediction}
\setlength{\tabcolsep}{2pt}\renewcommand{\arraystretch}{0.94}
\begin{tabular*}{\linewidth}{@{\extracolsep{\fill}}lcccccc@{}}
\toprule
\multicolumn{7}{@{}l}{\textit{A. No training imaging (46 or 47 test participants)}}\\
Method & \multicolumn{2}{c}{Training $(n,n_c)$} & \multicolumn{2}{c}{RMSE} & \multicolumn{2}{c}{Coverage (\%)}\\
\cmidrule(lr){2-3}\cmidrule(lr){4-5}\cmidrule(lr){6-7}
EIV--GP & \multicolumn{2}{c}{$(186/187,0)$} & \multicolumn{2}{c}{\textbf{0.803} (0.073)} & \multicolumn{2}{c}{95.7 (1.5)}\\
UC--GP & \multicolumn{2}{c}{$(186/187,0)$} & \multicolumn{2}{c}{1.044 (0.267)} & \multicolumn{2}{c}{84.5 (9.2)}\\
LVGP & \multicolumn{2}{c}{$(186/187,0)$} & \multicolumn{2}{c}{0.849 (0.054)} & \multicolumn{2}{c}{89.3 (3.4)}\\
EzGP & \multicolumn{2}{c}{$(186/187,0)$} & \multicolumn{2}{c}{1.543 (0.228)} & \multicolumn{2}{c}{92.2 (5.9)}\\
\midrule
\multicolumn{7}{@{}l}{\textit{B. Fixed EIV--GP fits (46 or 47 test participants)}}\\
 & \multicolumn{3}{c}{20\% of training participants} & \multicolumn{3}{c}{50\% of training participants}\\
\cmidrule(lr){2-4}\cmidrule(lr){5-7}
Test inputs & Training $(n,n_c)$ & RMSE & Coverage (\%) & Training $(n,n_c)$ & RMSE & Coverage (\%)\\
All $U$ masked & $(186/187,37)$ & \textbf{0.793} (0.067) & 96.2 (1.8) & $(186/187,93/94)$ & \textbf{0.796} (0.054) & 96.1 (1.8)\\
Some $U$ observed & $(186/187,37)$ & 0.799 (0.036) & 95.3 (1.8) & $(186/187,93/94)$ & 0.806 (0.064) & 94.8 (2.0)\\
\midrule
\multicolumn{7}{@{}l}{\textit{C. Method comparison on test participants with both imaging measurements}}\\
 & \multicolumn{3}{c}{20\% of training participants (9 test)} & \multicolumn{3}{c}{50\% of training participants (23/24 test)}\\
\cmidrule(lr){2-4}\cmidrule(lr){5-7}
Method & Training $(n,n_c)$ & RMSE & Coverage (\%) & Training $(n,n_c)$ & RMSE & Coverage (\%)\\
EIV--GP & $(186/187,37)$ & \textbf{0.873} (0.043) & 93.3 (6.1) & $(186/187,93/94)$ & \textbf{0.709} (0.129) & 94.9 (3.7)\\
UC--GP--CC & $(37,37)$ & 1.521 (0.400) & 48.9 (24.3) & $(93/94,93/94)$ & 1.049 (0.187) & 86.3 (10.4)\\
LVGP--CC & $(37,37)$ & 1.075 (0.081) & 55.6 (11.1) & $(93/94,93/94)$ & 0.955 (0.173) & 73.0 (7.2)\\
EzGP--CC & $(37,37)$ & 1.014 (0.379) & 95.6 (6.1) & $(93/94,93/94)$ & 0.728 (0.148) & 97.5 (2.3)\\
\bottomrule\end{tabular*}
\par\smallskip\begin{minipage}{\linewidth}\footnotesize
RMSE is in ADNI-Mem units. Panel~C includes only participants with both
imaging measurements revealed at prediction.
\end{minipage}\end{table}

\section{Concluding Remarks}
\label{sec:discussion}

EIV--GP estimates grade means by averaging a common response surface
over the inputs within each grade. In Study~I the grade means stayed
fixed, yet the ranking of EIV--GP and LVGP reversed. When the surface
was smooth, observations on either side of a cutpoint informed both
grade means. When the surface jumped, smoothing across the cutpoint could bias both estimates.

Calibration has two distinct roles. Exact measurements put the inputs
on a physical scale. Learning the surface also requires measurements
in the region of interest. More profiles with oxygen bands alone can
sharpen estimates of band means. To learn how mean silicate varies
within a band, we need measured concentrations spanning that band at
comparable salinities and pressures.

Even with a known surface, several inputs can yield the same mean
response. This ambiguity limits the precision of individual imputations.
It does not explain the low coverage of imputation intervals in OAI
and ADNI. Given the imaging measurements, our model reproduced individual
rating frequencies more closely than associations among ratings
(Appendix~Table~\ref{tab:clinical-ordinal-checks}). Treating correlated
errors as independent can give undue weight to agreement among items.
We could assess this possibility by allowing correlated errors and
checking coverage on withheld scans.

\label{sec:measurement-misspecification}
An oxygen band is determined by concentration. A partner's report
of difficulty recalling conversations, however, may predict memory
even at fixed FDG uptake and hippocampal volume. Our response model
excludes this possibility. A direct check would compare held-out
predictions with and without ratings as additional predictors among
participants with scans.

\Needspace{6\baselineskip}
When should an investigator spend a limited budget on more precise
measurements rather than new observations? Consider AI-guided battery
development. A laboratory knows the purity grade of each cathode batch
but must assay it to determine the impurity level. Future work on cost-aware active
learning could use EIV--GP to decide whether to test a new cell or assay
material from a previous test. The criterion would be the expected reduction
in prediction error for battery life per dollar. For Bayesian optimization
\citep{garnett2023bayesian}, the goal might instead be to select a grade
and processing temperature. Averaging predicted battery life over impurity
levels within each grade would give a criterion for comparing these choices.

\Needspace{6\baselineskip}

\section*{Acknowledgments}
  {Data collection and sharing for the Alzheimer's Disease Neuroimaging Initiative (ADNI) is funded by the National
  Institute on Aging (National Institutes of Health Grant U19 AG024904). The grantee organization is the Northern
  California Institute for Research and Education. In the past, ADNI has also received funding from the National
  Institute of Biomedical Imaging and Bioengineering, the Canadian Institutes of Health Research, and private
  sector contributions through the Foundation for the National Institutes of Health (FNIH) including generous
  contributions from the following: AbbVie, Alzheimer's Association; Alzheimer's Drug Discovery Foundation;
  Araclon Biotech; BioClinica, Inc.; Biogen; Bristol-Myers Squibb Company; CereSpir, Inc.; Cogstate; Eisai Inc.;
  Elan Pharmaceuticals, Inc.; Eli Lilly and Company; EuroImmun; F. Hoffmann-La Roche Ltd and its affiliated
  company Genentech, Inc.; Fujirebio; GE Healthcare; IXICO Ltd.; Janssen Alzheimer Immunotherapy Research \&
  Development, LLC.; Johnson \& Johnson Pharmaceutical Research \&Development LLC.; Lumosity; Lundbeck;
  Merck \& Co., Inc.; Meso Scale Diagnostics, LLC.; NeuroRx Research; Neurotrack Technologies; Novartis
  Pharmaceuticals Corporation; Pfizer Inc.; Piramal Imaging; Servier; Takeda Pharmaceutical Company; and
  Transition Therapeutics.}

  OAI investigators conducted the knee study with support from the National
  Institutes of Health under contracts N01-AR-2-2258, N01-AR-2-2259,
  N01-AR-2-2260, N01-AR-2-2261, and \mbox{N01-AR-2-2262}. Pfizer, Inc.,
  GlaxoSmithKline, Novartis Pharmaceuticals Corporation, and Merck Research
  Laboratories were the private funding partners. The interpretation of the OAI
  results expresses the authors' views alone.\par

\newpage
\appendix
\normalsize
\setlength{\emergencystretch}{1em}
\section{The zero-noise limit and correlated score errors}
\label{app:method-details}
\label{app:measurement-model-details}

\paragraph{Limit at a cutpoint.}
As the measurement noise tends to zero, the probit and logit item
probabilities converge to the indicators in \eqref{eq:deterministic-threshold}
away from the cutpoints. If $\eta_j(\bu)=\tau_{j,r}$, symmetry gives
levels $r$ and $r+1$ limiting probabilities of one half each. The
deterministic rule assigns level $r$. Suppose the input distribution
assigns probability zero to every such tie. Dominated convergence then gives
convergence of the joint level probabilities and, for each level vector
of positive limiting probability, of its conditional input distribution.
Under the scalar model fitted in Study~I and the ocean application,
$U\mid C=r$ at fixed cutpoints is standard normal truncated to
$(\tau_{r-1},\tau_r]$.

\paragraph{Joint probability with correlated errors.}
For the Gaussian score model of Section~\ref{sec:ordinal-measurement}, define
the residual-score rectangle
\[
    R(\bc;\bu)=\prod_{j=1}^q
    \bigl(\tau_{j,c_j-1}-\eta_j(\bu),\,
          \tau_{j,c_j}-\eta_j(\bu)\bigr].
\]
The joint probability of recording $\bc$ is
\[
    p_c(\bc\mid\bu)
    =\int_{R(\bc;\bu)}\phi_q(\bzeta;\bzero,\bOmega)\,d\bzeta,
\]
where $\phi_q$ denotes the Gaussian density. With unit diagonal in
$\bOmega$, changing the residual correlations preserves the marginal item
probabilities but can change the joint probability and hence the
conditional input density in \eqref{eq:u_given_c}.

\section{Proofs and sufficient conditions}
\label{app:proofs}

In the proofs, $X,U,C$ denote $\bx,\bu,\bc$ from
Sections~\ref{sec:EIV}--\ref{sec:theory}. Write $W=(X,C)$, $Z=(X,U)$
with values $w=(x,c)$ and $z=(x,u)$, and set $\sigma=\sigma_\epsilon$.
With $g(du\mid x)$ fixed, $\psi$ collects the free measurement parameters.
Then $q_\psi(c\mid x,u)=p_c(c\mid u,x;\psi_c)$ and
$Q_\psi(du\mid w)=Q_{\bpsi}(d\bu\mid\bx,\bc)$.

\subsection{Posterior surface consistency}
\label{app:function-consistency}

Throughout this subsection $G,\psi_0,\sigma_0,e$ are fixed at their true values.

\begin{proof}[Proof of Lemma~\ref{lem:surface-gp-small-ball}]
Fix covariance parameters $\eta$ with amplitude $A=Vr>0$ and positive
distance coefficients. Write $P_\eta$ for the law of the centered GP $F$
in $L^2(G)$. Its covariance operator has trace $E_\eta\|F\|_2^2=A$
and trivial null space. For $h\in L^2(G)$ the covariance quadratic form is the
integral of $|\widehat{hG}|^2$ against the strictly positive Gaussian
spectral density. The Fourier transform of the finite measure $hG$ is
continuous and determines $hG$. Thus the eigenfunctions with positive
eigenvalues $\lambda_j$ span $L^2(G)$, and the coordinates $F_j$ are
independent $N(0,\lambda_j)$ variables.

Let $b_j$ be the coordinates of $f_0$. Choose $m$ so that
$E_\eta\sum_{j>m}(F_j-b_j)^2=\sum_{j>m}(\lambda_j+b_j^2)\le\rho^2/4$.
By Markov's inequality the squared tail error is below $\rho^2/2$
with probability at least $1/2$. Independently, the first $m$ coordinates
contribute less than $\rho^2/2$ whenever $|F_j-b_j|<a_m=\rho/\sqrt{2m}$
for all $j\le m$. Hence
\begin{equation}
\label{eq:surface-gp-small-ball}
 P_\eta(B_\rho)\ge\tfrac12\prod_{j=1}^m
 \left[\Phi\!\left(\frac{b_j+a_m}{\sqrt{\lambda_j}}\right)
       -\Phi\!\left(\frac{b_j-a_m}{\sqrt{\lambda_j}}\right)\right]>0 ,
\end{equation}
where $\Phi$ is the standard normal cdf. Consistency uses positivity at
each fixed radius. Contraction rates require quantitative control at
shrinking radii \citep{vandervaart2008rates}.

For the reference hyperprior $V\sim\operatorname{IG}(3,2)$ and
$r\sim\operatorname{Beta}(13,3)$ independently, put $S=V(1-r)$.
The inverse transformation from $(A,S)$ to $(V,r)$ has absolute
Jacobian $(A+S)^{-1}$, giving
\[
 \pi(A\mid S=\sigma_0^2)\propto
 A^{12}(A+\sigma_0^2)^{-19}\exp\{-2/(A+\sigma_0^2)\},\qquad A>0 .
\]
This is a proper density of order $A^{-7}$ at infinity.
All supported inverse lengths are positive, so mixing
\eqref{eq:surface-gp-small-ball} over $\eta$ gives \eqref{eq:function-local-support}.
\end{proof}

\begin{corollary}[Mean-square recovery]
\label{cor:surface-l2}
Under the assumptions of Theorem~\ref{thm:function-consistency}, suppose
$f_0\in L^4(G)$ and the posterior fourth moments satisfy
$\sup_n\int\|f\|_4^4\,\Pi_n^f(df)<\infty$ almost surely. Then
\begin{equation}
\label{eq:surface-l2-risk}
 \int\|f-f_0\|_2^2\,\Pi_n^f(df)\longrightarrow0
 \qquad P_0^\infty\text{-almost surely}.
\end{equation}
For the reference GP prior conditional on $V(1-r)=\sigma_0^2$, the limit
holds for prior-almost every $f_0$.
\end{corollary}
\begin{proof}
Let $s=8\sigma_0^2$, $t=(f-f_0)^2$ and $b=1-e^{-t/s}$. Then
$sb\le t\le(s+t)b$. For any law $M$ on surfaces and inputs, write
$Mg=\int g\,dM$. Since $b^2\le b$, Cauchy--Schwarz gives
$s\,Mb\le Mt\le s\,Mb+\sqrt{M(t^2)\,Mb}$. For $M=\delta_f\otimes G$
this compares the two surface distances directly. With $d=d_H(f,f_0)$,
\begin{equation}
\label{eq:surface-metric-comparison}
 s d^2\le\|f-f_0\|_2^2\le s d^2+\|f-f_0\|_4^2\,d .
\end{equation}
Now take $M=\Pi_n^f\otimes G$. By Theorem~\ref{thm:function-consistency}
and $d_H\le1$, $Mb\to0$ almost surely. The fourth-moment condition
bounds $M(t^2)$ since $|f-f_0|^4\le8(|f|^4+|f_0|^4)$.
Thus $Mt\to0$, proving \eqref{eq:surface-l2-risk}. Jensen's inequality
carries the result to the posterior mean surface and to the conditional
means $m_f(w)=E_0[f(\bx,\bu)\mid W=w]$ in $L^2(P_0^W)$.

Under the reference prior conditional on $V(1-r)=\sigma_0^2$,
$E\|F\|_4^4=3E A^2<\infty$ by the conditional density above and
$F(z)\mid\eta\sim N(0,A)$. Under the joint law of $F$ and the data,
$E[\|F\|_4^4\mid O_{1:n}]$ is a nonnegative martingale with finite
expectation, hence almost surely bounded. Disintegration yields the
stated moment condition under sampling at prior-almost every $f_0$.
\end{proof}

\paragraph{Local support without mean-square recovery.}
Take full calibration, $G$ uniform on $(0,1)$, $\sigma_0=1$ and $f_0=0$.
Give half the prior to constants $g_j=1/j$ with weights proportional to
$e^{-j^2}$, and half to $h_j(z)=j^3 v(j^6z)$ with weights proportional to
$e^{-j}$, $j\ge1$. Here $v$ is smooth, supported in $(0,1)$, and has
unit $L^2$ norm. The constants give
$\Pi^f(\|f\|_\infty<\rho)\ge e^{-C/\rho^2}$ for small $\rho$ by taking
$j=\lfloor1/\rho\rfloor+1$, while every $h_j$ has $\|h_j\|_2=1$.
At $n=k^4$ the sample misses the support of $h_k$ with probability at
least $1-k^{-2}$, giving $h_k$ likelihood ratio one. Write $S_n=\sum_i Y_i$.
The likelihood ratio integrated over the constants is proportional to
\[
 \sum_{j\ge1}e^{-j^2+S_n/j-n/(2j^2)}
 \le e^{S_n^2/n-\sqrt{n/2}}\sum_{j\ge1}e^{-j^2/2},
\]
using $S_n/j\le S_n^2/n+n/(4j^2)$ and $j^2/2+n/(4j^2)\ge\sqrt{n/2}$.
As $S_n/\sqrt n\sim N(0,1)$, this is $o_{P_0}(e^{-k})$. The single
missed surface contributes prior mass proportional to $e^{-k}$ to the
denominator, so the posterior mass of the unit-norm surfaces tends to
one in probability along $n=k^4$.

\paragraph{Posterior bound for the estimated hierarchy.}
For a proper posterior with likelihood ratio $L_n(\vartheta)$ and
denominator $D_n=\int L_n(\vartheta)\Pi(d\vartheta)$, the following bound
holds for measurable sets $A,\Theta_n$, a test $\varphi_n$, and $b>0$.
\begin{equation}
\label{eq:posterior-testing-bound}
 E_0\Pi_n(A)\leq P_0(D_n<e^{-bn})+E_0\varphi_n
 +e^{bn}\left\{\int_{A\cap\Theta_n}E_\vartheta(1-\varphi_n)
                     \Pi(d\vartheta)+\Pi(\Theta_n^c)\right\}.
\end{equation}
To obtain this testing bound \citep{ghosal2017fundamentals}, first bound
the posterior mass by one on the small-denominator event. On its complement,
split the posterior mass of $A$ using $\varphi_n+(1-\varphi_n)$ and bound
$D_n^{-1}$ by $e^{bn}$ in the second term. For a common dominating measure,
$L_n(\vartheta)$ is the density ratio on the set where the true density is
positive. Consequently
$E_0[(1-\varphi_n)L_n(\vartheta)]\le E_\vartheta(1-\varphi_n)$,
including when the candidate assigns mass outside that set. Integrating
this inequality over $A\cap\Theta_n$ and bounding the type II error by one
on $\Theta_n^c$ gives \eqref{eq:posterior-testing-bound}.

\subsection{Learning under the estimated hierarchy}
\label{app:joint-hierarchy}

With the input distribution fixed, we relate observed-data Hellinger
distance to prediction, imputation, and surface recovery when the
measurement parameters and response noise are estimated.

\subsubsection{Sampling and prior conditions}

Use the iid complete-data experiment with fixed dimensions, numbers of levels per item,
preprocessing, measurement precision and responses per subject.
The common correctly specified input probability measure is $G(dx,du)=G_X(dx)g(du\mid x)$,
with $g(du\mid x)=\phi_d(u)\,du$ in the fits, and complete kernel
$s_\vartheta(c,y\mid x,u)=q_\psi(c\mid x,u)\phi_\sigma\{y-f(x,u)\}$.
Independently across units, draw $R\mid X,U,C,Y\sim
\operatorname{Bernoulli}\{e(W)\}$, where $e$ is known and parameter-free.
Either $e\equiv0$, or $e\geq e_*>0$ for $G_X$-almost every $x$ and every
permitted combination of levels; $e,e_*$ are fixed in $n$.

For each unit we observe $O=(R,X,C,Y,U^{\rm obs})$, with $U^{\rm obs}=U$
for $R=1$ and a missing symbol otherwise. The two likelihood components
are $e(w)s_\vartheta$ and $(1-e(w))\int s_\vartheta g(du\mid x)$.
Constant $e=\rho$ gives random calibration. Varying $e$ allows the
probability to depend on the observed covariates and levels.

\begin{assumption}[Correct specification and local prior support]
\label{ass:theory-support}
The complete data vectors have joint distribution \((P_{\vartheta_0}^{\rm c})^{\otimes n}\)
for a fixed \(\vartheta_0=(f_0,\psi_0,\sigma_0)\) in the stated model,
with the common input distribution \(G\), \(\sigma_0>0\), and
\(f_0\in L^4(G)\). The prior \(\Pi\) is proper. There exists
\(a_0>0\) such that, for every \(0<a<a_0\),
\[
 \Pi\{\|f-f_0\|_{L^4(G)}<a,\ |\sigma-\sigma_0|<a,
             \ \|\psi-\psi_0\|<a\}>0.
\]
Here \(\psi\) consists of the finite-dimensional free measurement
parameters, the final norm is Euclidean, and known components are omitted.
In addition, the relevant measurement condition below holds.
\begin{enumerate}
\item In the ordinal-probit model, the true finite cutpoints are strictly
ordered. The score covariance is known, fixed, and positive definite.
The true loadings and other free measurement parameters lie in the
support of their priors within the imposed parameter space.
The population distribution of latent inputs has finite fourth moments.
There are a compact parameter neighborhood
\(N_0\) of \(\psi_0\) and constants \(b,B>0\) such that, for
every \(\psi\in N_0\), every vector of levels \(c\), and
\(G\)-almost every \((x,u)\),
\[
 q_\psi(c\mid x,u)\geq b\exp\{-B(1+\|u\|^2)\}
\]
and \(q_\psi(c\mid x,u)\) is continuous in \(\psi\) on \(N_0\)
for \(G\)-almost every \((x,u)\).
This condition applies to the fitted \(x\)-independent probit model.
\item In deterministic thresholding, the score maps are known.
The finite true cutpoints are distinct within each item.
Each score has a bounded density near its true cutpoints. The finite cutpoint vector \(\tau\) is
independent of \((f,\sigma)\) a priori and has a continuous, strictly
positive density near \(\tau_0\). Known cutpoints are also allowed.
\end{enumerate}
\end{assumption}

Appendix~\ref{app:theory-assumptions} verifies local support for the fitted
scale and measurement priors, including the discontinuous control surface.

\paragraph{Hellinger distances for the three inferential targets.}
For \(W=(X,C)\), define the conditional response and input distances by
averaging over the true marginal \(P_0^W\),
\[
\begin{aligned}
 d_Y^2(\vartheta,\vartheta_0)
 &=\int H^2\{p_\vartheta(\cdot\mid w),p_0(\cdot\mid w)\}\,P_0^W(dw),\\
 d_U^2(\psi,\psi_0)
 &=\int H^2\{Q_\psi(\cdot\mid w),Q_0(\cdot\mid w)\}\,P_0^W(dw).
\end{aligned}
\]
Use measurable versions of the candidate conditionals, assigning a fixed
probability law on each outcome space when the candidate marginal density
at \(w\) is zero. Lemma~\ref{lem:conditional-hellinger} gives the bound
for every such choice.
For the surface we use \(d_H(f,f_0)\) from \eqref{eq:function-metric},
evaluated at the common reference noise scale \(\sigma_0\) even when the
candidate law has noise scale \(\sigma\). All three distances use
\(H^2(P,Q)=\tfrac12\int(\sqrt p-\sqrt q)^2\).

\begin{theorem}[Posterior consistency under the estimated hierarchy]
\label{thm:surface-recovery}
In the iid observed experiment of Appendix~\ref{app:joint-hierarchy}, let
\(D_e(\vartheta)=H(P_\vartheta^e,P_{\vartheta_0}^e)\).
\begin{enumerate}
\item For every \(\vartheta\), \(d_Y(\vartheta,\vartheta_0)\leq2D_e(\vartheta)\).
If \(e\geq e_*>0\), then
\begin{equation}
\label{eq:calibration-transfer}
 H(P_\vartheta^{\rm c},P_{\vartheta_0}^{\rm c})\leq
 \frac{D_e(\vartheta)}{\sqrt{e_*}},\qquad
 \max\{d_U(\psi,\psi_0),d_H(f,f_0)\}\leq
 \frac{2D_e(\vartheta)}{\sqrt{e_*}}.
\end{equation}
\item Suppose Assumption~\ref{ass:theory-support} holds and \(\Pi_n\) uses
the \(n\) observed units. For every fixed finite collection of measurable
observed-data events \(A_1,\ldots,A_k\) and every \(\epsilon>0\),
\begin{equation}
\label{eq:fixed-resolution-consistency}
 \Pi_n\left\{\max_{j\le k}
 |P_\vartheta^e(A_j)-P_{\vartheta_0}^e(A_j)|>\epsilon\right\}\to0
\end{equation}
in true sampling probability. With \(e\ge e_*>0\), this conclusion also
holds for every fixed finite collection of complete-data events and their
probabilities under \(P_\vartheta^{\rm c}\).
\item Under the conditions of part~2 and \(e\ge e_*>0\), either the
finite-dimensional linear ordinal-probit model with fixed score covariance
or the known-score threshold model satisfies
\begin{equation}
\label{eq:measurement-law-consistency}
 \Pi_n\{H(P_\psi^{X,U,C},P_{\psi_0}^{X,U,C})>\epsilon\}\to0,\qquad
 \Pi_n\{d_U(\psi,\psi_0)>\epsilon\}\to0
\end{equation}
for every \(\epsilon>0\), in true sampling probability. Here
\(P_\psi^{X,U,C}(dx,du,c)=G(dx,du)q_\psi(c\mid x,u)\).
\item Under Assumptions~\ref{ass:theory-support} and~\ref{ass:theory-tests},
\(\Pi_n\{D_e(\vartheta)>\epsilon\}\to0\) in true sampling probability for
every \(\epsilon>0\). The same conclusion holds for \(d_Y\), and, if
\(e\ge e_*>0\), for \(d_U\) and \(d_H\).
\item For the fitted prior in Appendix~\ref{app:prior-specifications}, a
fixed correctly specified \(G\), and \(e\ge e_*>0\), there exists a
measurable set \(\Theta_\Pi\) with \(\Pi(\Theta_\Pi)=1\) such that for
every \(\vartheta_0\in\Theta_\Pi\) and \(\epsilon>0\),
\begin{equation}
\label{eq:prior-ae-recovery}
 \Pi_n\{D_e(\vartheta)>\epsilon\}\to0,\qquad
 \int\|f-f_0\|_2^2\,\Pi_n(d\vartheta)\to0
 \quad P_{\vartheta_0}^{e,\infty}\text{-almost surely}.
\end{equation}
Here \(\Pi\) integrates over the fitted hyperpriors and
\(P_{\vartheta_0}^{e,\infty}\) is the infinite iid sampling law.
\end{enumerate}
\end{theorem}

With calibration coverage, part~3 recovers the conditional input
distribution given $W$ even when several measurement parameters induce it.
Part~4 uses an additional sieve condition for surface recovery at a specified truth.

\subsubsection{Verification of the local-support conditions}
\label{app:theory-assumptions}

For probit probabilities, integrate the score density over a bounded
rectangle inside the score region for each combination of levels. On a compact parameter
neighborhood, its volume is bounded below and the density exceeds
$b e^{-B(1+\|u\|^2)}$. Bounded subintervals handle the outermost levels.
Consequently $|\log(q_{\psi_0}/q_\psi)|\leq B'(1+\|u\|^2)$ has the
required square-integrable envelope. The imposed loading restrictions
must contain the truth.

A centered Gaussian random element in a separable Banach space has
support equal to the norm closure of its RKHS. Equivalently, this
support is the closure of the image of the continuous dual under the
covariance operator
\citep[Lemma~5.1]{vandervaart2008rkhs}. We apply this result in $L^4(G)$,
including when $G$ has unbounded support.

\begin{lemma}[Local response support for the squared-exponential kernel]
\label{lem:gaussian-l4-support}
Let \(G\) be a Borel probability measure on \(\mathbb R^{p+d}\), and let
\(K\) be a squared-exponential kernel with positive amplitude and strictly
positive inverse-length coefficients in every coordinate. Functions in the reproducing kernel Hilbert space of \(K\), restricted
to the support of \(G\), are dense in \(L^4(G)\).
Consequently every \(f_0\in L^4(G)\) belongs to the support of the
corresponding GP as an \(L^4(G)\)-valued random element.
\end{lemma}
\begin{proof}
For $h\in L^{4/3}(G)$ write $\mu=hG$, a finite signed measure. With
$\Lambda$ the Gaussian spectral measure of $K$, Fubini's theorem gives
\[
 \iint K(z,z')\,\mu(dz)\mu(dz')
 =\int |\widehat\mu(\omega)|^2\,\Lambda(d\omega).
\]
This is strictly positive for $h\ne0$ because $\Lambda$ has a positive
density and $\widehat\mu$ is continuous and determines $\mu$. Any
functional annihilating all kernel sections would have zero energy, so
their span is dense by duality.

For amplitude $A$, a measurable version of $F$ satisfies
$E\|F\|_4^4=3A^2$. Each functional $\int Fh\,dG$ is a mean-square limit
of finite linear combinations of process evaluations, by mean-square
continuity and $\int |h|\,dG<\infty$. It is centered Gaussian with
variance equal to the displayed energy. Thus $F$ is Gaussian in $L^4(G)$.
If its support were a proper closed linear subspace, Hahn--Banach would
give a nonzero functional with zero variance, contradicting the energy
identity. The Gaussian support theorem gives the claim.
\end{proof}

\paragraph{Small-ball verification for the fitted hierarchy.}
Let $\lambda=(V,r,\boldsymbol\theta_x,J)$. Every admissible conditional
GP has amplitude $Vr>0$ and positive inverse lengths, so the support theorem
and Lemma~\ref{lem:gaussian-l4-support} give
$P(\|F_\lambda-f_0\|_4<a)>0$ for every fixed $a>0$.
The hyperprior $H$ assigns positive mass to
$E_a=\{\lambda:|\sqrt{V(1-r)}-\sigma_0|<a\}$; a neighborhood of
$r=1/2,V=2\sigma_0^2$ suffices. Hence
\[
 \Pi\{\|f-f_0\|_4<a,|\sigma-\sigma_0|<a\}
 =\int_{E_a}P(\|F_\lambda-f_0\|_4<a)H(d\lambda)>0.
\]
Conditioning on $\lambda$ accounts for prior dependence between $f$ and $\sigma$.

In Study~I, interior Dirichlet spacings map smoothly to finite ordered
cutpoints with nonzero Jacobian; their density is positive near the true
sextiles and independent of $(f,\sigma)$. The Gaussian score density is
bounded near these cutpoints. In Study~II, the true loading block obeys
the imposed zeros and positive diagonals. Normal/half-normal priors give
positive loading-neighborhood mass, and the smooth conditional
Dirichlet-spacing map gives positive joint cutpoint-neighborhood mass.
The probit envelope above and Gaussian input moments complete the check.
The bounded primary surfaces, including the discontinuous control, belong
to $L^4(G)$ on the population coordinates. The logistic-score study uses
non-Gaussian measurement noise.

\subsubsection{Prior mass and the denominator bound}
\label{app:schwartz-prior}

Define the observed and complete integrated likelihood ratios
\[
 D_n=\int\prod_{i=1}^n
       \frac{p_\vartheta^e(O_i)}{p_0^e(O_i)}\,\Pi(d\vartheta),
 \qquad
 D_n^{\rm c}=\int\prod_{i=1}^n
       \frac{s_\vartheta(C_i,Y_i\mid Z_i)}
            {s_0(C_i,Y_i\mid Z_i)}\,\Pi(d\vartheta).
\]
Ratios are evaluated on the support of the true probability measure. A model may assign
additional mass outside that support.

\begin{lemma}[Transfer from complete to observed data]
\label{lem:denominator-transfer}
If \(P_0(D_n^{\rm c}\geq b_n)\to1\) for deterministic \(b_n>0\),
then \(P_0(D_n\geq b_n/2)\to1\).
\end{lemma}
\begin{proof}
Under the true law, the conditional expectation of a complete-data
likelihood ratio given $O_{1:n}$ integrates the candidate density only
where the true complete-data density is positive. The observed likelihood
also integrates candidate mass on the rest of the same observation fiber.
The mask probabilities are common and depend only on the observed $W$.
Integrating over the prior therefore gives
$D_n\ge E_0(D_n^{\rm c}\mid O_{1:n})$ almost surely, with equality
under complete-data absolute continuity with respect to the truth. For
$A_n=\{D_n^{\rm c}\geq b_n\}$,
\[
 D_n\geq b_nP_0(A_n\mid O_{1:n}),\qquad
 P_0\{P_0(A_n\mid O_{1:n})<1/2\}\leq2P_0(A_n^c)\to0.
\]
The marginal probability of calibration may depend on $\psi$ through
the distribution of $W$ even though the mask probabilities given $W$ agree.
\end{proof}

\begin{lemma}[Subexponential integrated likelihood]
\label{lem:denominator}
Under Assumption~\ref{ass:theory-support}, for every \(b>0\),
\[
 P_0(D_n<e^{-bn})\to0.
\]
\end{lemma}
\begin{proof}
For probit measurements the complete response KL divergence is
\[
 \log(\sigma/\sigma_0)
 +\frac{\sigma_0^2+\|f-f_0\|_2^2}{2\sigma^2}-\frac12.
\]
It tends to zero in the prior neighborhoods, as does the measurement
contribution $E_0\log(q_{\psi_0}/q_\psi)$ by continuity and its logarithmic
envelope. Choose a positive-mass neighborhood $B_\eta$ with complete KL
below $\eta$, and let $\Pi_\eta$ be its normalized restriction. The iid
variables
\[
 Z_i^\eta=\int\log\frac{s_0(C_i,Y_i\mid Z_i)}
                            {s_\vartheta(C_i,Y_i\mid Z_i)}
                              \Pi_\eta(d\vartheta)
\]
have $E_0 Z_i^\eta<\eta$. On $B_\eta$ the candidate noise scales are
bounded above and away from zero, so the squared response log ratio is
bounded by a constant times $1+|Y-f_0(Z)|^4+|f(Z)-f_0(Z)|^4$.
The $L^4(G)$ neighborhood and the measurement envelope bound its
prior-averaged second moment and that of the measurement log ratio.
Jensen's inequality and the law of large numbers yield
$D_n^{\rm c}\geq\Pi(B_\eta)\exp(-\sum_iZ_i^\eta)
\geq\Pi(B_\eta)e^{-2\eta n}$ with probability tending to one.
Lemma~\ref{lem:denominator-transfer}, with $\eta$ sufficiently small,
proves the claim.

For unknown deterministic cutpoints, a shift that changes a level on a
set of positive $G$-probability makes the complete-data KL divergence
infinite. Under calibration coverage the same holds for the observed data,
since the shifted cutpoint excludes those calibrated records. With $k$
unknown cutpoints, restrict $\|\tau-\tau_0\|_\infty<h_n=n^{-2}$.
This has prior mass at least $ch_n^k$ and respects ordering for large $n$.
Let $E_n$ exclude all sampled scores within $h_n$ of a true cutpoint.
Bounded score densities give $P_0(E_n^c)=O(nh_n)=o(1)$; on $E_n$, all
cutpoints in the neighborhood reproduce every sampled label.
Independence of threshold and response priors therefore gives
\[
 D_n^{\rm c}\geq c n^{-2k}\Pi(B_\eta^{\rm r})
       \exp\{-\textstyle\sum_iZ_i^{\rm r,\eta}\}
       \quad\text{on }E_n,
\]
where $B_\eta^{\rm r}$ and $Z_i^{\rm r,\eta}$ use only the response
component above. Since $n^{-1}\log n^{-2k}\to0$, the same law of large numbers and
transfer lemma apply. For known thresholds the prior factor is one.
The auxiliary event $E_n$ enters the denominator bound only.
\end{proof}

\subsubsection{Learning finite probabilities and the conditional input distribution}
\label{app:fitted-prior-consistency}

\begin{lemma}[Consistency of finitely many probabilities]
\label{lem:finite-resolution-tests}
Under Assumption~\ref{ass:theory-support} and the stated iid observed
experiment, \eqref{eq:fixed-resolution-consistency} holds. If
\(e\geq e_*>0\), it also holds for any finite collection of
probabilities of complete-data events.
\end{lemma}
\begin{proof}
Use $h_j(O)=1_{A_j}(O)$ for observed sets and
$h_j(O)=R1_{B_j}(X,U,C,Y)/e(W)$, defined as zero at $R=0$, for complete
sets. In the latter case $|h_j|\leq e_*^{-1}$ and
$P_\vartheta^e h_j=P_\vartheta^{\rm c}(B_j)$.
Reject if any empirical average differs from its true expectation by
more than $\epsilon/2$. Hoeffding's inequality gives
\[
 E_0\varphi_n\leq2k e^{-cn},\qquad
 \sup_{\max_j|P_\vartheta^e h_j-P_0^e h_j|>\epsilon}
 E_\vartheta(1-\varphi_n)\leq2e^{-cn}.
\]
Apply \eqref{eq:posterior-testing-bound} with $b<c$ and the full parameter
space, using Lemma~\ref{lem:denominator}. No sieve is required, and the
bound permits support-changing models.
\end{proof}

\begin{lemma}[Consistency of the measurement distribution]
\label{lem:measurement-law-tests}
For the two measurement families in part~3 of Theorem~\ref{thm:surface-recovery},
the class \(\{P_\psi^{X,U,C}:\psi\in\Psi\}\) has a finite Hellinger cover at
every positive radius. Under the conditions of that part,
\eqref{eq:measurement-law-consistency} follows.
\end{lemma}
\begin{proof}
For the probit model let \(E\sim N_q(0,\Omega)\) be independent of \(Z=(X,U)\).
Given \(Z\), the probability \(q_\psi(c\mid Z)\) is the expectation of
\[
 I_{\psi,c}(U,E)=\prod_{j=1}^q
 1\{\tau_{j,c_j-1}<a_j^\top U+E_j\leq\tau_{j,c_j}\}.
\]
For each vector of levels these indicators are intersections of at most
\(2q\) affine halfspaces in fixed dimension. Their Vapnik--Chervonenkis
dimension \(v\) is finite. Haussler's packing bound implies that for any
probability law \(M\) and \(0<\delta<1\), a family of these indicators
with pairwise \(L^1(M)\) distances exceeding \(\delta\) has at most
\(C_v\delta^{-v}\) members \citep[Theorem~1]{haussler1995sphere}. To extend this finite-sample
bound, take any finite separated family under \(M\). By the law of large
numbers, there is a sample on which all pairwise distances exceed
\(\delta/2\). A maximal separated
family therefore gives a finite cover. Apply this to
\(M=G\otimes N_q(0,\Omega)\). Conditional expectation contracts
\(L^1\), and there are finitely many level vectors. Since
\[
 H^2(P_\psi^{X,U,C},P_{\psi'}^{X,U,C})
 \leq \tfrac12\sum_c\int|q_\psi(c\mid z)-q_{\psi'}(c\mid z)|\,G(dz),
\]
the product cover gives a finite Hellinger cover. Choosing one
representative per nonempty cell gives model centers. For deterministic
thresholds the same argument uses rectangles in the space of known scores.

Write \(P=P_\psi^{X,U,C}\), \(P_0=P_{\psi_0}^{X,U,C}\), and fix
\(0<\epsilon<1\). Choose a finite cover of radius \(r<\epsilon/2\) with
\(\sqrt2 r<\epsilon^2/8\). If \(H(P,P_0)>\epsilon\), its center \(P_j\)
satisfies \(H(P_j,P_0)>\epsilon/2\). The event \(A_j=\{p_j>p_0\}\),
using densities relative to a common dominating measure, satisfies
\[
 P_j(A_j)-P_0(A_j)=\tfrac12\int|p_j-p_0|\ge H^2(P_j,P_0).
\]
Cauchy--Schwarz gives \(|P(A_j)-P_j(A_j)|\le\sqrt2 H(P,P_j)\), so
\(P(A_j)-P_0(A_j)>\epsilon^2/8\). The first limit in
\eqref{eq:measurement-law-consistency} now follows by applying part~2
to this finite set of complete-data events. These events depend only on
\((X,U,C)\), so their probability bounds are uniform over response
parameters. Lemma~\ref{lem:conditional-hellinger} gives the second limit.
\end{proof}

\subsubsection{Bounds for the conditional distributions and response surface}
\label{app:target-consistency}

\begin{lemma}[Conditioning and Hellinger distance]
\label{lem:conditional-hellinger}
For joint laws \(P,Q\) of \((A,B)\), with arbitrary versions of their
conditional laws on null sets of the respective conditioning marginals,
\[
 \left[\int H^2\{P(\cdot\mid b),Q(\cdot\mid b)\}\,P^B(db)\right]^{1/2}
 \le 2H(P,Q).
\]
\end{lemma}
\begin{proof}
Let \(Q'=P^B(db)Q(da\mid b)\). The left side equals \(H(P,Q')\)
because their \(B\)-marginals agree. Also \(H(Q,Q')=H(Q^B,P^B)\)
because their conditional laws agree. The triangle inequality and
contraction under marginalization give the claim.
\end{proof}

\begin{proof}[Proof of Theorem~\ref{thm:surface-recovery}]
Marginalizing the observed data to \((W,Y)\) and using
Lemma~\ref{lem:conditional-hellinger} gives \(d_Y\le2D_e\).
The calibrated component of the squared observed-data distance contributes
\(\tfrac12\int e(w)(\sqrt{p_\vartheta^{\rm c}}-\sqrt{p_0^{\rm c}})^2\).
Under coverage this is at least \(e_* H^2(P_\vartheta^{\rm c},P_0^{\rm c})\).
Marginalizing the complete data to \((W,U)\) and conditioning on \(W\)
then gives the bound for \(d_U\).

To isolate surface error from noise error, write \(J_{f,s}\) for the
law \(G(dz)N\{f(z),s^2\}(dy)\), and \(J_0=J_{f_0,\sigma_0}\).
The Gaussian affinity gives
\[
 1-H^2(J_{f,\sigma},J_0)=
 \left(\frac{2\sigma\sigma_0}{\sigma^2+\sigma_0^2}\right)^{1/2}
 \int \exp\!\left\{-\frac{(f-f_0)^2}{4(\sigma^2+\sigma_0^2)}\right\}dG.
\]
Since the integral is at most one,
\(H(J_{f,\sigma_0},J_{f,\sigma})\le H(J_{f,\sigma},J_0)\).
Thus \(d_H(f,f_0)=H(J_{f,\sigma_0},J_0)\le2H(J_{f,\sigma},J_0)\).
The latter joint laws are complete-data marginals, giving
\eqref{eq:calibration-transfer}. Lemmas~\ref{lem:finite-resolution-tests}
and~\ref{lem:measurement-law-tests} establish parts~2 and~3.
Lemma~\ref{lem:schwartz-consistency} and the transfer bounds give part~4.
Lemma~\ref{lem:doob-recovery} gives part~5.
\end{proof}

\subsubsection{Fixed-truth surface recovery with learned noise}

At a specified truth, the calibrated residuals can test every noise scale
a fixed distance above \(\sigma_0\). For smaller scales the proof requires
the additional posterior condition
\begin{equation}
\label{eq:noise-lower-consistency}
 \Pi_n\{\sigma<\sigma_0-\delta\}\to0
 \quad\text{for every }0<\delta<\sigma_0
\end{equation}
in true sampling probability. Its verification for the fitted hierarchy
at the specified simulation surfaces remains open.

\begin{lemma}[The lower-noise condition for fixed-truth recovery]
\label{lem:noise-barrier}
Suppose Assumption~\ref{ass:theory-support}, the iid observed experiment,
and \(e\ge e_*>0\) hold. For every \(\delta>0\),
\(\Pi_n\{\sigma>\sigma_0+\delta\}\to0\).
If \eqref{eq:noise-lower-consistency} also holds, then
\(\Pi_n\{d_H(f,f_0)>\epsilon\}\to0\) for every \(\epsilon>0\).
For either measurement family in part~3 of Theorem~\ref{thm:surface-recovery},
these conditions also yield
\(\Pi_n\{H(P_\vartheta^{\rm c},P_0^{\rm c})>\epsilon\}\to0\).
All limits are in true sampling probability. The complete-data conclusion
implies the training imputation limit in Remark~\ref{sec:individual-recovery}
when \(P_0(R=0)>0\).
\end{lemma}
\begin{proof}
Set \(b=1/(6\sigma_0^2)\), \(v(s)=(1+2bs^2)^{-1/2}\), and
\(v_0=v(\sigma_0)=\sqrt{3}/2\).
Take \(H_b=0\) at \(R=0\), and otherwise take
\(H_b=e(W)^{-1}\exp[-b\{Y-f_0(X,U)\}^2]\).
Gaussian integration gives
\[
 P_\vartheta^e H_b
 =v(\sigma)\int\exp[-b v(\sigma)^2\{f(z)-f_0(z)\}^2]\,G(dz).
\]
Its expectation at the truth is \(v_0\). For \(\sigma\ge\sigma_0+\delta\)
the expectation is at most \(v(\sigma_0+\delta)<v_0\).
Since \(0\le H_b\le e_*^{-1}\), thresholding the empirical mean halfway
across this gap gives exponentially small errors by Hoeffding's inequality.
Lemma~\ref{lem:denominator} and \eqref{eq:posterior-testing-bound} give
the claimed upper-noise limit. Together with
\eqref{eq:noise-lower-consistency}, this yields posterior consistency for
\(\sigma\).

At \(\sigma_0\) the expectation for a candidate surface is
\(v_0\{1-d_H^2(f,f_0)\}\). Writing \(x=bv^2t^2\), the derivative of
\(v\exp(-bv^2t^2)\) in \(v\) is \((1-2x)e^{-x}\), whose absolute
value is at most one for \(x\ge0\). Thus \(d_H(f,f_0)>\epsilon\) and
\(|v(\sigma)-v_0|<v_0\epsilon^2/2\) imply
\(P_\vartheta^e H_b\le v_0(1-\epsilon^2/2)\).
A test with cutoff halfway across this gap controls the posterior mass
of these alternatives. Noise consistency controls the remaining draws
with \(|v(\sigma)-v_0|\ge v_0\epsilon^2/2\).

Finally, change the measurement law, response location and noise scale one
at a time in the complete-data kernel. The triangle inequality gives
\[
 H(P_\vartheta^{\rm c},P_0^{\rm c})\le
 H(P_\psi^{X,U,C},P_{\psi_0}^{X,U,C})+d_H(f,f_0)
       +H\{N(0,\sigma^2),N(0,\sigma_0^2)\}.
\]
The first term is controlled by part~3 of Theorem~\ref{thm:surface-recovery},
the second by the calibrated test, and the last by continuity in \(\sigma\).
Appendix~\ref{app:individual-limit} gives the imputation conclusion.
\end{proof}

\subsubsection{Hellinger consistency on sieves}
\label{app:schwartz-tests}

For the joint hierarchy, a cover of the observed-data laws gives a test
that is uniform over the surfaces, noise scales, and measurement parameters
in the cover. The next condition controls the number of tests and the prior
mass outside their range.

\begin{assumption}[Prior tails and Hellinger covering numbers]
\label{ass:theory-tests}
For each \(0<\epsilon<1\), there are measurable parameter sets
\(\Theta_{n,\epsilon}\) and a constant \(a_\epsilon>0\) such that, for
all sufficiently large \(n\),
\[
 \Pi(\Theta_{n,\epsilon}^c)\leq e^{-a_\epsilon n},\qquad
 \log N\!\left(\epsilon^2/8,
       \{P_\vartheta^e:\vartheta\in\Theta_{n,\epsilon}\},H\right)=o(n).
\]
Here \(N(\rho,\mathcal P,H)\) is the number of Hellinger balls of radius
\(\rho\), with centers in \(\mathcal P\), needed to cover \(\mathcal P\).
\end{assumption}

\begin{lemma}[Tests from Hellinger covers]
\label{lem:theory-tests}
Under Assumption~\ref{ass:theory-tests}, for every \(0<\epsilon<1\)
there are tests \(\varphi_n\) and \(c_\epsilon>0\) such that
\[
 E_0\varphi_n\to0,\qquad
 \sup_{\vartheta\in\Theta_{n,\epsilon}:\,D_e(\vartheta)>\epsilon}
 E_\vartheta(1-\varphi_n)\leq e^{-c_\epsilon n}.
\]
\end{lemma}
\begin{proof}
Write \(P_0=P_{\vartheta_0}^e\). Retain the centers \(P_j\) whose
balls meet \(\{D_e>\epsilon\}\). Then \(H(P_j,P_0)>7\epsilon/8\).
For densities relative to a common dominating measure, the event
\(A_j=\{p_j>p_0\}\) satisfies
\[
 P_j(A_j)-P_0(A_j)=1-\int\min(p_j,p_0)
 \geq1-\int\sqrt{p_jp_0}=H^2(P_j,P_0).
\]
For any event \(A\), Cauchy--Schwarz applied to
\(|p-q|=|\sqrt p-\sqrt q|(\sqrt p+\sqrt q)\) gives
\(|P(A)-Q(A)|\leq\tfrac12\int|p-q|\leq\sqrt2 H(P,Q)\).
Thus every law in a retained ball has probability of \(A_j\) exceeding
\(P_0(A_j)+\epsilon^2/2\), since \((7/8)^2-\sqrt2/8>1/2\).
Reject if any empirical frequency exceeds its null probability by
\(\epsilon^2/4\). For independent observations in \([0,1]\),
Hoeffding's inequality bounds either one-sided deviation of their average
from its expectation by \(t>0\) with probability at most
\(\exp(-2nt^2)\). At \(t=\epsilon^2/4\), the error bound for each event
is \(\exp(-n\epsilon^4/8)\). A union bound over the \(e^{o(n)}\) centers
controls the overall null error. Each alternative has at least one event
whose test achieves the same exponential bound for its type II error.
\end{proof}

\begin{lemma}[Posterior consistency for the observed-data law]
\label{lem:schwartz-consistency}
Under Assumptions~\ref{ass:theory-support} and~\ref{ass:theory-tests},
\(\Pi_n\{D_e(\vartheta)>\epsilon\}\to0\) in \(P_0\)-probability
for every \(\epsilon>0\).
\end{lemma}
\begin{proof}
Apply \eqref{eq:posterior-testing-bound} with the tests in
Lemma~\ref{lem:theory-tests} and \(0<b<\min(a_\epsilon,c_\epsilon)\).
Lemma~\ref{lem:denominator} controls the probability of a small denominator.
The integrated type II error and prior-tail terms are bounded by
\(e^{-(c_\epsilon-b)n}\) and \(e^{-(a_\epsilon-b)n}\).
\end{proof}

A regularized prior gives one example of the sieve condition. On a compact
input domain, a uniformly bounded H\"older ball of positive order is totally
bounded in the uniform norm. Restrict the noise scales to
\([s_-,s_+]\subset(0,\infty)\) and the measurement parameters to a compact
subset of their admissible space. The Gaussian response laws and probit
measurement laws then vary continuously in Hellinger distance. For deterministic
thresholds the same continuity holds if the score has no atoms at the
allowed cutpoints. These claims follow by integrating the Gaussian affinity
and the finite-level measurement affinities over \(G\). Restrict the GP to a H\"older ball of positive
probability and the nuisance priors to the specified sets. The resulting
class has finite covering numbers at every fixed radius. Its complement
has zero mass under the restricted prior. Consistency also requires local support at the truth.

\begin{lemma}[Lognormal inverse lengths obstruct exponential Hellinger sieves]
\label{lem:lognormal-sieve-obstruction}
Suppose \(e\geq e_*>0\), the fixed input law \(G\) has an observed
covariate \(X_1\) with bounded Lebesgue density, and the GP kernel is
squared exponential. Give \(\theta_{x,1}\) its fitted lognormal prior
independently of \((V,r)\), with the remaining priors as in
Section~\ref{sec:prior-specification}. There are \(\eta,c>0\) such
that, for every \(a>0\), any measurable sieves \(\Theta_n\)
satisfying \(\Pi(\Theta_n^c)\leq e^{-an}\) obey
\[
 \log N\!\left(\eta,\{P_\vartheta^e:\vartheta\in\Theta_n\},H\right)
 \geq c n^2
\]
for all sufficiently large \(n\).
\end{lemma}
\begin{proof}
Write \(t=\theta_{x,1}\), \(A=Vr\), and \(s=\sqrt{V(1-r)}\).
The event \(V\in[1,2]\), \(r\in[1/3,2/3]\) has fixed positive
probability and confines \(A,s\) to compact intervals in \((0,\infty)\).
Given the hyperparameters, the centered GP \(F\) in \(L^2(G)\) has
covariance operator \(C_t\). If \(M\) bounds the density of \(X_1\),
the Schur bound gives
\[
 \|C_t\|_{\rm op}\leq\sup_z\int|K(z,z')|G(dz')
 \leq A M\sqrt{\pi/t},
\]
since \(|K(z,z')|\leq A\exp\{-t(x_1-x'_1)^2\}\).
For a fixed model center \((f',\psi',s')\), consider
\[
 T(F)=\int H\!\left[N\{F(z),s^2\},N\{f'(z),(s')^2\}\right]G(dz).
\]
By the triangle inequality and the equal-variance Gaussian affinity,
\(T\) is \(1/(\sqrt8\,s)\)-Lipschitz in \(L^2(G)\).
Let \(\widetilde F\) be a conditionally independent copy of \(F\).
The triangle inequality also gives
\[
 E T(F)\geq\tfrac12\int
 E H\!\left[N\{F(z),s^2\},N\{\widetilde F(z),s^2\}\right]G(dz)
 \geq\delta
\]
conditionally on the hyperparameters, for some \(\delta>0\) uniform in
the center and the restricted scales. Indeed the difference of the two
locations at each \(z\) has distribution \(N(0,2A)\), and its expected
Gaussian Hellinger distance is positive and continuous in \((A,s)\).
For \(Y\sim N_k(0,I_k)\) and an \(L\)-Lipschitz function \(g\) in the
Euclidean norm, the Gaussian concentration inequality gives
\(\Pr\{|g(Y)-Eg(Y)|>u\}\leq 2\exp\{-u^2/(2L^2)\}\)
for \(L>0\) and every \(u>0\) \citep[Proposition~4]{zeitouni2017gaussian}.
Write a finite covariance projection of \(F\) as a linear transformation
of \(Y\). Its operator norm is at most \(\|C_t\|_{\rm op}^{1/2}\), so
the squared Lipschitz constant for the composition with \(T\) is at most
\(\|C_t\|_{\rm op}/(8s^2)\). Since \(\operatorname{tr}(C_t)=A\), the
projections converge to \(F\) in mean square in \(L^2(G)\) and their
expected values of \(T\) converge to \(ET(F)\). The inequality therefore
holds in the limit. Using \(ET(F)\geq\delta\) and the bound on
\(\|C_t\|_{\rm op}\) gives
\[
 \Pr\{T(F)\leq\delta/2\mid\text{hyperparameters}\}
 \leq2\exp(-c_1\sqrt t).
\]

For any two model parameters the calibrated branch contributes at least
\(e_*\) times their squared complete-data Hellinger distance, by the
argument for \eqref{eq:calibration-transfer}. Marginalizing the complete
laws to \((Z,Y)\) leaves their common \(Z\)-marginal \(G\). Their squared
marginal distance is thus the integral of the squared conditional
Gaussian distance, which is at least \(T(F)^2\) by Jensen's inequality.
Consequently,
\[
 H(P_{F,\psi,s}^e,P_{f',\psi',s'}^e)\geq\sqrt{e_*}\,T(F).
\]
Set \(\eta=\sqrt{e_*}\,\delta/4\). On the restricted scales with
\(n^4\leq t\leq2n^4\), each Hellinger ball of radius \(\eta\)
therefore has conditional probability at most \(2e^{-c_1n^2}\).
This hyperparameter event has prior mass
\(m_n\geq\exp\{-C(\log n)^2\}\) by the normal density of \(\log t\)
and its independence of \((V,r)\). Pulling any sieve back to the
hyperparameter representation, its intersection with this event has mass
at least \(m_n-e^{-an}\geq m_n/2\) for large \(n\).
A cover by \(N_n\) balls captures at most \(2N_nm_ne^{-c_1n^2}\) of
the event, which proves the bound.
\end{proof}

Choosing \(\epsilon\) with \(\epsilon^2/8\leq\eta\) rules out
Assumption~\ref{ass:theory-tests} for the fitted lognormal prior in this
design regime.

\subsubsection{Prior-almost-everywhere learning}
\label{app:recovery-without-sieves}

\begin{lemma}[Prior-almost-everywhere recovery under the fitted hierarchy]
\label{lem:doob-recovery}
Part 5 of Theorem~\ref{thm:surface-recovery} holds for the fitted priors.
For every truth in its set \(\Theta_\Pi\), the prospective and training
limits in Appendix~\ref{app:individual-limit} hold, with \(P_0(R=0)>0\)
for the training assertion.
\end{lemma}
\begin{proof}
Apply Doob's theorem to the observed-data law, which is identifiable
even if several parameter values induce it. Let $\nu$ have a positive
Lebesgue density on $\mathbb R$, and let $\kappa$ be uniform on the
finite level vectors. The calibrated and uncalibrated branches have a
common dominating measure
\[
 \mu=\tfrac12(G\otimes\kappa\otimes\nu)
      \mathbin{\oplus}\tfrac12(G_X\otimes\kappa\otimes\nu).
\]
Write $a_\vartheta=(dP_\vartheta^e/d\mu)^{1/2}$. On the GP's
continuous-path space with the topology of uniform convergence on
compacts, evaluation and integration over missing inputs give jointly
measurable densities. Hence $\vartheta\mapsto a_\vartheta$ is measurable
into the closed subset $\{a\ge0:\|a\|_2=1\}$ of the separable space
$L^2(\mu)$. On this set the law $a^2\mu$ determines $a$ uniquely,
and $a\mapsto\int_B a^2\,d\mu$ is continuous for every measurable $B$.
The observed space is standard Borel, and the likelihood depends on
$\vartheta$ only through $a_\vartheta$. Doob's theorem for the induced
prior therefore gives posterior concentration at the true square-root
density in $L^2(\mu)$ almost surely for prior-almost every truth
\citep[Theorem~2.4]{miller2018doob}.

Since $D_e(\vartheta)=\|a_\vartheta-a_{\vartheta_0}\|_2/\sqrt2$,
\eqref{eq:calibration-transfer} gives concentration in complete-data
Hellinger distance and in $d_H$ at the reference scale $\sigma_0$.
Also, $E\|F\|_4^4=3E[(Vr)^2]\le3E[V^2]<\infty$ under
$V\sim\operatorname{IG}(3,2)$. On the intersection of the full-prior-mass
sets for Hellinger consistency and bounded posterior fourth moments,
the argument of Corollary~\ref{cor:surface-l2} gives
\eqref{eq:prior-ae-recovery}. The bounds in
Appendix~\ref{app:individual-limit} then give the imputation limits.
\end{proof}

A specified surface can belong to the prior support and still lie outside
$\Theta_\Pi$. Applying the iid result to the numerical studies would
require accounting for their Latin-hypercube designs, calibration quotas,
and estimated standardization.

\subsection{Conditional distributions of individual inputs}
\label{app:individual-limit}

Fix an individual \(i\). Let \(\Pi_{-i}\)
be the posterior from the other individuals' likelihood contributions.
At \(X_i=x\), the complete-data predictive measure is
\[
 M_{-i}(du,c,dy\mid x)
 =g(du\mid x)\int q_\psi(c\mid x,u)
       \phi_\sigma\{y-f(x,u)\}\Pi_{-i}(d\vartheta)\,dy .
\]
Write \(\nu_{-i}(du\mid w_i)\) for its conditional input law given the
recorded grades and \(\ell_{-i}(y_i\mid u,w_i)\) for its response density.
For \(R_i=0\), conditioning on the grades and response gives
\begin{equation}
\label{eq:loo-input-update}
 \Pi(du_i\mid\mathcal D_n)=
 \frac{\ell_{-i}(y_i\mid u_i,w_i)\nu_{-i}(du_i\mid w_i)}
 {\int \ell_{-i}(y_i\mid v,w_i)\nu_{-i}(dv\mid w_i)}.
\end{equation}
This identity holds wherever the conditioning distributions are defined.
The probability of the calibration mask cancels because the selection
rule depends only on observed covariates and grades and is parameter-free.

By Theorem~\ref{thm:function-consistency}, convexity and boundedness of
\(H^2\), the expected squared Hellinger distance between the joint
predictive law \(G_X(dx)M_{-i}(du,c,dy\mid x)\) and \(P_0^{\rm c}\)
tends to zero. Since the omitted
individual is independent of those observations,
Lemma~\ref{lem:conditional-hellinger} gives the same convergence for the
conditional input distributions averaged over \((W_i,Y_i)\). On \(R_i=0\),
the predictive conditional is the imputation posterior by
\eqref{eq:loo-input-update}, and the true conditional is given by
\eqref{eq:record-input-update} at the true parameters. Restricting the
average to individuals with missing inputs weights it by
\(\{1-e(W_i)\}/P_0(R=0)\), which is bounded when \(P_0(R=0)>0\).
This proves the limit in Remark~\ref{sec:individual-recovery}.

When the measurement parameters are estimated, the same argument applies
to a training individual if the posterior concentrates around the true
complete-data distribution in Hellinger distance. For a new individual
with no observed response, \eqref{eq:new-latent-target} averages
\(Q_\psi(\cdot\mid W)\) over the posterior. By convexity, its
population-average squared Hellinger error is at most the posterior mean
of \(d_U^2(\psi,\psi_0)\), which tends to zero in sampling probability
under part~3 of Theorem~\ref{thm:surface-recovery}.

\section{Posterior computation and numerical accuracy}
\label{app:inference-details}

\subsection{Prior specification}
\label{app:preprocessing}
\label{app:prior-specifications}

We standardize observed covariates and responses using the training data. The
sampler assumes $\bu_i\sim N_d(0,I_d)$ independently of $\bx_i$. All coordinates
of $\bu_i$ are observed for calibration units and missing for the others.

For the covariance in \eqref{eq:kernel-inference-main}, define
\[
 d_\xi^2(z,z')=
 \sum_{k=1}^p\theta_{x,k}(x_k-x'_k)^2+
 \sum_{\ell=1}^d\theta_{u,\ell}^{(J)}(u_\ell-u'_\ell)^2.
\]
The fitted squared-exponential correlation is $R_\xi(z,z')=\exp\{-d_\xi^2(z,z')\}$,
with inverse squared-distance coefficients $\theta$.

Each coordinate of the reference product dictionary uses five
coefficients,
\[
 g_k=\exp\{\log(0.5)+1.5\Phi^{-1}((k-1/2)/5)\},
 \qquad k=1,\ldots,5,
\]
with equal weights. Pilot runs informed the reference dictionary and its range
and resolution alternatives, all fixed before fitting.

For an item with $m_j$ levels, let
\[
 \bpi_j\sim\operatorname{Dirichlet}(\balpha_j),\qquad
 \balpha_j=\kappa_j\boldsymbol q_j,\qquad
 b_{jk}=\Phi^{-1}\left(\sum_{r=1}^k\pi_{jr}\right).
\]
Study~I uses $\tau_k=b_k$. In Study~II,
\[
 \tau_{jk}=s_jb_{jk},\qquad s_j=\sqrt{1+\|\ba_j\|^2},
\]
where $s_j^2$ is the score variance at zero intercept and $\bOmega=I_q$.
The reference prior uses $q_{jr}=1/m_j$ and $\kappa_j=2m_j$, giving
Dirichlet$(2,\ldots,2)$. Sensitivity checks use $\kappa_j=m_j,5m_j$.
External prevalence can specify $\boldsymbol q_j$. Estimating it from training
frequencies gives an empirical-Bayes prior. Free loadings have $N(0,2.5^2)$
priors, positive diagonals have half-normal priors, and structural zeros are fixed.

\subsection{Gaussian coordinates and joint blocks}
\label{app:elliptical-slice-updates}

Prior quantile transforms supply the Gaussian reference for elliptical slice sampling
\citep{murray2010elliptical}. Independent $e_k\sim N(0,1)$ generate
Dirichlet spacings by
\[
 v_k=F^{-1}_{\operatorname{Beta}(\alpha_k,\sum_{h>k}\alpha_h)}
       \{\Phi(e_k)\},\qquad
 \pi_k=v_k\prod_{h<k}(1-v_h),\qquad
 \pi_m=\prod_{h<m}(1-v_h).
\]
A free loading is $2.5e_{jk}$. A positive diagonal is
$2.5F_+^{-1}\{\Phi(e_{jj})\}$ with the standard half-normal cumulative distribution function $F_+$.
For the reference kernel priors,
\begin{equation}
\label{eq:kernel-gaussian-coordinates-app}
 r=F^{-1}_{\operatorname{Beta}(13,3)}\{\Phi(e_r)\},\qquad
 \log\theta_{x,k}=\log(0.5)+1.5e_{x,k}.
\end{equation}
These transforms absorb the priors and their Jacobians. The conditional
for a block $\boldsymbol v$ with its complement fixed is
\begin{equation}
\label{eq:ess-full-conditional-app}
 \pi(\boldsymbol v\mid\mathrm{rest})\propto
 \phi_k(\boldsymbol v)H(\boldsymbol v).
\end{equation}
Draw an independent Gaussian direction $\boldsymbol\nu$ and
$a\sim\operatorname{Unif}(0,1)$. The slice sampler proposes
\begin{equation}
\label{eq:ess-update-main}
 \boldsymbol v'=\boldsymbol v\cos\omega+\boldsymbol\nu\sin\omega,
 \qquad \log H(\boldsymbol v')\geq\log H(\boldsymbol v)+\log a.
\end{equation}
Reconstruct the parameters at each proposed angle to evaluate $H$, shrinking
a full-revolution bracket around the current angle until the inequality holds.
The block schedule is independent of the current state.

For the continuous kernel parameters in \eqref{eq:kernel-gaussian-coordinates-app}, the residual
is the collapsed likelihood $L_J$. A sweep with $E$ continuous likelihood evaluations and a
dictionary of $M$ states costs $O\{(E+M)n^3\}$ time. With coordinatewise Gibbs updates,
$M$ is replaced by the sum of the coordinate grid sizes. We draw $V$ and GP values only
after the collapsed updates \citep{vandyk2008partially}.

\paragraph{Deterministic thresholds (Study I).}
\label{app:conditional-latent-target}
\label{app:deterministic-threshold-sampler}
For $i\in\mathcal M$, set $a_i=\Phi(\tau_{c_i-1})$ and $d_i=\pi_{c_i}$.
The compatible-input transform is
\begin{equation}
\label{eq:study1-u-transform-app}
 u_i=T_{\bpi}(z_i)=\Phi^{-1}\{a_i+d_i\Phi(z_i)\}.
\end{equation}
Since $\phi(u_i)\,du_i=d_i\phi(z_i)\,dz_i$, at fixed cutpoints
\begin{equation}
\label{eq:study1-z-target-app}
 \pi(\bz_{\mathcal M}\mid\text{rest})
 \propto L_J\{\bU(\bz_{\mathcal M})\}
             \prod_{i\in\mathcal M}\phi(z_i).
\end{equation}
Thus the elliptical slice update for a $z$ block uses residual $L_J$, and mapping back preserves
\eqref{eq:input-conditional-main}.

At fixed continuous inputs, update adjacent spacings by truncated-Beta
Gibbs. For $k=1,\ldots,m-1$, write
$t_k=\pi_k+\pi_{k+1}$, $b_k=\sum_{h<k}\pi_h$, and
\[
 \ell_k=\max\{\Phi(\tau_{k-1}),\max_{i:c_i\leq k}\Phi(u_i)\},\qquad
 h_k=\min\{\Phi(\tau_{k+1}),\min_{i:c_i>k}\Phi(u_i)\}.
\]
Empty inner maxima/minima are 0/1. Draw
\begin{equation}
\label{eq:threshold-gibbs-main}
 v_k\sim\operatorname{Beta}(\alpha_k,\alpha_{k+1})
 \big|_{((\ell_k-b_k)/t_k,\,(h_k-b_k)/t_k)},\qquad
 (\pi_k,\pi_{k+1})\leftarrow t_k(v_k,1-v_k).
\end{equation}
All inputs, including calibration values, enter the truncation bounds.
Keep the other spacings fixed and reconstruct the Gaussian coordinates and
$\bz_{\mathcal M}=T_{\bpi}^{-1}(\bU_{\mathcal M})$ after each update.

The joint move changes $\bpi$ at fixed $\bz_{\mathcal M}$, transporting
all missing inputs. The factors $d_i$ vary with $\bpi$, so the residual is
\begin{equation}
\label{eq:study1-transport-target-app}
 L_J\{\bU(\bpi,\bz_{\mathcal M})\}
 \prod_{i\in\mathcal M}\pi_{c_i}
 \prod_{i\in\mathcal O}
 1\{\tau_{c_i-1}<u_i^{\rm obs}\leq\tau_{c_i}\}.
\end{equation}
This residual also applies if the Gaussian coordinates of $\bpi$ and the
missing inputs move jointly. It corresponds to \eqref{eq:joint-conditional-main}
in Section~\ref{sec:direct-joint-mcmc} with $\mathcal B=\mathcal M$ and $j=1$.
The last product enforces compatibility with the calibration values.
With constant response likelihood and no calibration,
integrating over $z$ adds the level counts to the Dirichlet parameters $\balpha$.

\paragraph{Ordinal-probit measurements (Study II).}
\label{app:ordinal-probit-sampler}
\label{app:interwoven-sampler}
\label{app:optional-mixing-blocks}
For each proposed angle, reconstruct the loadings, level probabilities, and cutpoints.
In \eqref{eq:input-conditional-main}--\eqref{eq:joint-conditional-main}, the
Gaussian reference absorbs the input and item priors, leaving the displayed likelihood
factors as the slice residual. An item update includes its likelihood for every calibration unit.

\paragraph{HMC for continuous blocks.}
The probit HMC block holds measurement parameters and the dictionary
state fixed. It jointly updates missing inputs, prior-standardized log
inverse lengths for the observed covariates, and the logit signal fraction. GP values
and $V$ are collapsed, and gradients include the logit Jacobian
$\log r+\log(1-r)$ \citep{neal2011hmc}.

During warmup, dual averaging tunes the base step \citep{hoffman2014nuts},
and we update the diagonal metric one-quarter and halfway through. Both
settings then remain fixed. Each trajectory jitters the step by a factor in
$[0.9,1.1]$ and draws its leapfrog count uniformly from the configured integers.
ADNI uses initial step 0.05, target acceptance 0.8, 8--24 leapfrog steps, and
5,000 warmup iterations. The frozen base steps range from 0.0921 to 0.2908
over 40 chains.

\subsection{Surface inference, prediction, and imputation}
\label{app:surface-recovery-formulas}
\label{app:prediction-formulas}

Augment each retained state with $V$ from \eqref{eq:sigma2-gibbs-app}.
Write $h=(\bU,\bpsi,r,\xi,V)$,
$Z=\{(\bx_i,\bu_i)\}_{i=1}^n$, and
$H_h=K_h(Z,Z)+\sigma_{\epsilon,h}^2I_n$, with $K_h=VrR_\xi$ and
$\sigma_{\epsilon,h}^2=V(1-r)$. At a finite grid $Z_*$,
\begin{equation}
\label{eq:surface-grid-conditional-app}
\begin{aligned}
 f(Z_*)\mid h,\mathcal D&\sim N(\boldsymbol\mu_h,\boldsymbol\Sigma_h),\\
 \boldsymbol\mu_h&=K_h(Z_*,Z)H_h^{-1}\by,\\
 \boldsymbol\Sigma_h&=K_h(Z_*,Z_*)-
 K_h(Z_*,Z)H_h^{-1}K_h(Z,Z_*).
\end{aligned}
\end{equation}
Averaging over $h$ gives the surface posterior. To estimate $m$ at $G$
locations, augment $Z_*$ with $M_{\rm int}$ draws from
$Q_{\bpsi}(\cdot\mid\bx_g,\bc_g)$ per location. Row $g$ of the
$G\times GM_{\rm int}$ matrix $W$ assigns weight $1/M_{\rm int}$ to each node
at $g$ and zero elsewhere. The node averages $\widehat{\boldsymbol m}=Wf(Z_*)$
satisfy
\begin{equation}
\label{eq:integrated-surface-conditional-app}
 \widehat{\boldsymbol m}\mid h,\mathcal D,Z_*
 \sim N(W\boldsymbol\mu_h,W\boldsymbol\Sigma_hW^\T).
\end{equation}
The covariance retains dependence across locations. Averaging over $h$ includes
parameter uncertainty in the mean \eqref{eq:observable-mean-target}.

With fresh iid nodes at every state and finite second moments,
\[
 \operatorname{Var}(\widehat m\mid\mathcal D)
 =\operatorname{Var}(m\mid\mathcal D)
  +M_{\rm int}^{-1}E\bigl[\operatorname{Var}_U\{f(\bx,U)\}\mid\mathcal D\bigr].
\]
The second term gives the integration variance for fresh nodes. Numerical
checks using fresh and fixed nodes appear in Appendix~\ref{app:mixing-integration-checks}.

\paragraph{Sampling continuous inputs given the observed levels.}
In Study~I, draw $u$ from $N(0,1)$ truncated to the interval for the recorded level. For Gaussian inputs and
probit scores, put $D_\psi=\bA\bA^\T+\bOmega$ and
$\mathcal R(\bc)=\prod_j(\tau_{j,c_j-1},\tau_{j,c_j}]$. Draw
\begin{equation}
\label{eq:prospective-score-input-app}
\begin{aligned}
 \bs\mid\bc,h&\sim N_q(\balpha,D_\psi)
                     \text{ truncated to }\mathcal R(\bc),\\
 \bu\mid\bs,h&\sim N_d\!\left\{
 \bA^\T D_\psi^{-1}(\bs-\balpha),
 I_d-\bA^\T D_\psi^{-1}\bA\right\}.
\end{aligned}
\end{equation}
Study~II uses $\balpha=0$, $\bOmega=I_q$, and minimax-tilting exact
rejection sampling for the truncated Gaussian
\citep{botev2017normal,botevbelzile2024truncatednormal}.

\paragraph{Prediction and posterior weights.}
Write $z=(\bx^*,\bu)$ for the input in the integrand. With the scalar
mean $\mu_h(z)$ and variance $v_h(z)$ from \eqref{eq:surface-grid-conditional-app},
the predictive density averaged over $L$ augmented states is
\begin{equation}
\label{eq:mixed-input-predictive-mixture-app}
 \widehat p_{\rm mix}(y^*\mid\bx^*,\bc^*,\mathcal D)
 =\frac1L\sum_{\ell=1}^L\int
 N\!\left\{y^*\mid\mu_{h_\ell}(z),
 v_{h_\ell}(z)+\sigma_{\epsilon,h_\ell}^2\right\}
 Q_{\bpsi_\ell}(d\bu\mid\bx^*,\bc^*).
\end{equation}
For a measured test input, we replace each $Q_{\bpsi_\ell}$ by
$\delta_{\bu^*}$ and keep the weight $1/L$ for every state.
We compute predictive intervals and CRPS from the mixture. When only the
levels are observed, full conditioning as in \eqref{eq:prediction-posterior-reweighting}
would use normalized weights proportional to $p_{\bpsi_\ell}(\bc^*\mid\bx^*)$
in both the prospective input and predictive response mixtures.
A missing training input has empirical posterior
$L^{-1}\sum_\ell\delta_{\bu_i^{(\ell)}}$. Auxiliary probit scores can be drawn
after sampling, independently given the retained state, from
$N(\ba_j^\T\bu_i,1)$ truncated to $(\tau_{j,c_{ij}-1},\tau_{j,c_{ij}}]$.

\subsection{Numerical accuracy of posterior summaries}
\label{app:mixing-visual-assessment}
\label{app:representative-ess-hmc}
\label{app:mixing-integration-checks}

Table~\ref{tab:numerical-reliability} covers all completed simulation fits.
Measured $U$ counts calibrated records, each with both inputs measured
in Study~II. Each row gives extrema over finite diagnostics across fits
and monitored quantities. Constant dictionary indicators can yield
nonfinite values.

We obtain pointwise or scalar 95\% intervals from the quantiles of the
mixture of conditional Gaussian distributions over retained states. An
endpoint's MCSE is the chain-adjusted MCSE of the mixture probability there
divided by the mixture density. Node comparisons hold posterior states
fixed, and joint contrasts retain cross-location covariance.
Table~\ref{tab:appendix-precision-simulation} reports changes as percentages
of the reference interval width. We pool changes across both endpoints
and use the larger endpoint MCSE at each location.

\begin{table}[H]
\centering\small
\caption{MCMC diagnostics across simulation fits.}
\label{tab:numerical-reliability}
\label{tab:study1-completed-diagnostic-counts}
\label{tab:study2_diagnostics}
\setlength{\tabcolsep}{4pt}
\begin{tabular}{llrrrrr}
\toprule
Setting & Measured $U$ & Summaries & All checks & Max. $\widehat R$ & Min. bulk ESS & Min. tail ESS\\
\midrule
\multicolumn{7}{l}{\textit{Study I: diagnostics for posterior summaries, 50 fits per row}}\\
$\eta=0$ & 0 & --- & --- & 1.021 & 286.9 & 184.5\\
$\eta=0$ & 20 & --- & --- & 1.012 & 542.0 & 1103.0\\
$\eta=0$ & 50 & --- & --- & 1.002 & 1802.0 & 3770.6\\
$\eta=1$ & 0 & --- & --- & 1.024 & 173.7 & 177.2\\
$\eta=1$ & 20 & --- & --- & 1.038 & 101.3 & 108.1\\
$\eta=1$ & 50 & --- & --- & 1.012 & 436.9 & 484.3\\
\addlinespace
\multicolumn{7}{l}{\textit{Study II: fits meeting the diagnostic criteria, 50 fits per row}}\\
Gaussian $q=2$ & 50 & 48/50 & 2/50 & 1.014 & 248 & ---\\
Gaussian $q=4$ & 0 & 3/50 & 0/50 & 1.574 & 7 & ---\\
Gaussian $q=4$ & 20 & 7/50 & 0/50 & 1.118 & 24 & ---\\
Gaussian $q=4$ & 50 & 44/50 & 1/50 & 1.079 & 43 & ---\\
Gaussian $q=4$ & 80 & 49/50 & 6/50 & 1.207 & 14 & ---\\
Logistic $q=4$ & 50 & 49/50 & 0/50 & 1.012 & 438 & ---\\
\bottomrule
\end{tabular}
\par\smallskip\begin{minipage}{0.98\linewidth}\footnotesize
Study~I stops when all monitored summaries have finite bulk and tail
effective sample sizes (ESS) above 100. In Study~II, each check requires
$\widehat R\leq1.01$ and bulk and tail ESS of at least 400.
The \emph{Summaries} column counts fits that pass for every monitored
summary at five test locations. The \emph{All checks} column also requires
score correlations and standardized cutpoints to pass. For calibrated fits,
we further check free GP and noise parameters, loadings, unstandardized
cutpoints, and each missing training input coordinate. Measured inputs are fixed.
Dashes indicate unreported values. Study~II minimum ESS values are rounded.
\end{minipage}
\end{table}

\begin{table}[!htbp]
\centering\small
\caption{Numerical precision of interval endpoints for $m$ and $f$.}
\label{tab:appendix-precision-simulation}
\setlength{\tabcolsep}{4pt}
\begin{tabular}{@{}p{.17\linewidth}p{.28\linewidth}p{.49\linewidth}@{}}
\toprule
Quantity & Fits, posterior draws and integration nodes & Changes in interval endpoints\\
\midrule
Study~I $m,f$
& 275 of 300 fits, 64 draws per chain, $m$ at 100 locations. With 0/20/50
exact inputs, the checks cover 50 fits per setting at $\eta=0$
and 50/48/27 at $\eta=1$. The 75 fits with exact inputs at $\eta=1$ include $f$ on a $31\times51$ grid.
& Gaussian-kernel integration under the truncated normal distribution supplies the
reference without input Monte Carlo. Endpoint MCSE for $f$ reaches
31.3\%.\\
\addlinespace
Study~I input nodes
& 512 nodes redrawn at each posterior draw, shared across $X$ within each level.
A separate check uses a fixed map with 512 nodes.
& With redrawn nodes, the 95th percentile of endpoint changes ranges
from 0.72 to 4.39\% across six settings. The maximum is 13.0\%, compared with
28.3\% under the fixed map. The original calculation redrew nodes
at each posterior draw and each location.\\
\addlinespace
Study~II $m$
& All 200 fits, 50 each with 0/20/50/80 measured pairs. The 100 test
locations use 64 draws per chain and nested sets of 128/256/512 nodes with a fixed map.
& Increasing from 256 to 512 nodes gives 95th percentiles of endpoint
changes of 0.89, 1.21, 1.52, and 1.70\%. At 512 nodes the 95th
percentiles of endpoint MCSE are 9.57, 3.87, 3.33, and 2.97\%,
respectively (maximum 23.3\%).\\
\addlinespace
Study~II $f$
& All fits with 20 or 50 measured pairs. We evaluate $f$ at the
100 test inputs, which differ from the fixed-$X$ display grid.
& The 95th percentiles of endpoint MCSE are 3.80/2.62\%, with maxima of
7.26/7.14\%. The largest ranges of endpoint estimates across chains are
55.3/30.7\%.\\
\addlinespace
Study~II selected $m$
& Replications 31 and 42 with 50 measured pairs. We compare 64 and 256 draws
per chain and separately redraw the nodes at 64 draws per chain.
& Increasing the posterior draws gives 95th percentiles of endpoint changes
of 4.65/4.19\%. At 256 draws per chain, the 95th percentiles of endpoint
MCSE are 1.77/1.73\%.
Redrawing nodes gives 95th percentiles of changes of 2.01/1.61\%
relative to the fixed map.\\
\bottomrule
\end{tabular}
\end{table}

\Needspace{10\baselineskip}
\paragraph{Aggregate RMSE contrasts.}
For Study~I at $\eta=0$, we compared 50 paired datasets using the
Gaussian reference. Measuring 50 inputs instead of none raises RMSE for
$m$ by $0.01542$ (replication MCSE $0.00232$). Conditional on the visited
states, the conservative numerical MCSE is $0.00036$. Fresh 512-node integration shifts the contrast
by $-0.000033$. In 50 Study~II pairs, increasing calibration from 50 to 80
changes RMSE for $m$ by $-0.01173$ (replication MCSE $0.00131$). Doubling
the fixed-map nodes shifts this contrast by $0.0000155$. Increasing calibration
from 20 to 50 changes RMSE for $f$ at the test inputs by $-0.02002$
(replication MCSE $0.00264$, conservative numerical MCSE $0.00045$,
Table~\ref{tab:study2-recovery-extended}).

\paragraph{Individual-input intervals.}
We examined 150 Study~II fits with 20, 50, or 80 measured pairs.
We pooled four chains per fit, each with 15,000 consecutive retained states.
In total, we recomputed 15,000 individual-input intervals and their
associated point estimates. These reproduced the aggregate
coverage, width, and imputation RMSE.
Individual endpoints were less stable. Across the six combinations
of calibration size and input coordinate, the median endpoint MCSE ranges from 1.7 to 2.0\% of width. The maximum is 32.7\%.
Endpoint ranges across chains and chronological halves reach 131.9\% and
95.8\% of width. Replications 17 and 47 at calibration size 50 met the
posterior-summary criteria despite this endpoint variation.

Using entire chains separately or pooling chronological halves changes aggregate
coverage by at most 0.625 percentage points and width by 0.0123. Increasing
calibration from 50 to 80 changes $U_1$ imputation RMSE by $-0.00476$ with
pooled draws. Selecting the same chain or half across fits gives changes from
$-0.00752$ to $0.00123$.

\paragraph{Exploration beyond aggregate scores.}
In Study~I, bulk and tail ESS exceeded 100 for every quantity monitored
at five locations. We checked response means, predictive second moments,
and conditional variances. For calibrated fits we also checked summaries
of $f$ and $U$. Extending two
heterogeneous fits changed RMSE for $m$ and individual responses by less than
0.0001 (replication MCSE 0.0055--0.0069). The largest MCSEs were 8.1\% and
7.3\% of posterior SD, and independent short-chain checks differed by 0.387 and
0.546 pooled posterior SD.

In Study~II, 200 of 300 fits met the criteria for every monitored posterior
summary. Nine also passed all parameter and missing-input checks
applicable to their calibration setting (Table~\ref{tab:numerical-reliability}).
Among uncalibrated fits with four measurements, 22 had a summary with
$\widehat R>1.05$ and 24 had one with bulk ESS below 100. In replication 42
with 20 calibrated observations, the mean and second moment at a missing-input
location had ESS 34--37. The surface mean had final-half $\widehat R=1.1395$
and MCSE/SD 0.221. Test moments mixed better. Precision under HMC and hybrid
sampling and the posterior weights of separated regions remain unresolved.
All 250 original response-free measurement fits missed at least one criterion,
with uncalibrated $\widehat R$ reaching 2.950.

\paragraph{Matched feedback comparison.}
In the comparison of the joint (FULL) and cut (CUT) posteriors,
measurement chains met the criteria in all 42 completed CUT fits. Dictionary
diagnostics were nonfinite in all 1,344 conditional GP fits. A finite
diagnostic also missed its threshold in
3 of 896 fits at calibration size 20 and none of 448 at size 50. The
mixture weights remain uncertain.

At calibration sizes 20 and 50, respectively, 50/50 and 49/50 FULL fits
missed a criterion for at least one monitored model or input coordinate.
Maximum $\widehat R$ was 1.3117 and 1.1848, and minimum bulk ESS was 10.0
and 17.8. Splitting evaluation states varies both state selection and input
integration. We compared estimates of $m$ at test locations by their root mean
squared difference. At the two calibration sizes, the median differences
were 0.0259 and 0.0237 for CUT (28 and 14 fits). For FULL they were
0.0078 and 0.0059 (50 fits at each size).

Table~\ref{tab:cut-numerical-refinement} compares allocations of measurement
states, GP states, and input nodes using 512 saved conditional GP components
per dataset. Complete sets of 32 measurement states were available for 26 of
28 paired datasets at calibration size 20 and all 14 at size 50. All 42 pairs
contribute to Table~\ref{tab:followup-feedback}.

\begin{table}[!htbp]
\centering\small
\caption{Sensitivity of CUT intervals for $m$ to numerical settings.}
\label{tab:cut-numerical-refinement}
\begin{tabular}{lrr}
\toprule
Numerical comparison & 20 measured pairs & 50 measured pairs\\
\midrule
Measurement posterior draws $32\to16$ & 13.26 (20.32) & 12.80 (34.57)\\
Conditional GP draws per measurement draw $16\to8$ & 2.17 (3.89) & 2.22 (3.92)\\
Input integration nodes $128\to256$ & 2.59 (4.04) & 3.89 (6.35)\\
Input integration nodes $256\to512$ & 1.92 (4.42) & 2.56 (3.73)\\
\bottomrule
\end{tabular}
\par\smallskip\begin{minipage}{0.98\linewidth}\footnotesize
For each dataset, we take the largest endpoint shift across both endpoints
and 100 test locations, as a percentage of reference interval width. Entries
give the median (maximum) across 26 and 14 datasets, respectively.
The reference uses 32 measurement states, 16 conditional GP states per
measurement state, and 512 input nodes. State reductions use the larger shift
from two balanced subsets, each retaining all four corresponding chains.
Node comparisons use nested subsets of the same 512-node pool.
\end{minipage}
\end{table}

Changing the measurement states produced the largest endpoint shifts.
We held the FULL estimates fixed and varied the allocation of CUT draws.
FULL gave lower aggregate RMSE for $m$ under every allocation.
For all 42 pairs, we applied the reverse triangle inequality to the
saved estimates from two equal halves of the evaluation states. The sensitivity ranges for the RMSE
difference (FULL minus CUT) were $[-0.07295,-0.03451]$ at calibration
size 20 and $[-0.05177,-0.02171]$ at size 50.

In each of the 40 datasets with complete state sets, we selected the closest
pair in standardized $X$ among observations with identical levels. Their
fitted input distributions coincide, so the same nodes can integrate both
means. We doubled the number of integration nodes from 128 to 256.
With separate pools, the median contrast endpoint shifts were 11.1\% and
13.2\% of interval width at calibration sizes 20 and 50. Sharing nodes
reduced these shifts to 0.18\% and 0.19\%. Each comparison uses its own 512-node width and preserves joint GP
covariance. With shared nodes, doubling from 256 to 512 shifted endpoints
by less than 0.49\% in every dataset.

\paragraph{Application precision.}
In ADNI, we used 128 spaced states per chain to compute intervals
for $m$ at 420 locations in all 15 fits. The ten calibrated fits also
gave intervals for $f$ at 1,210 locations.
Doubling nested node pools from 256 to 512 shifted endpoints by a median of
0.31\% of interval width (maximum 1.75\%). Increasing states per chain from
64 to 128 shifted endpoints by up to 6.18\%. For $m$ and $f$, respectively,
chainwise ranges reached 32.8\% and 34.7\% of width, and endpoint MCSEs
reached 7.33\% and 7.64\%.

We also evaluated 60 age contrasts in $m$ at fixed levels and 20 contrasts
in $f$ along the input axes near the grid center. Accounting for
cross-location covariance, node doubling shifted contrast endpoints by at most
0.85\% of width. Endpoint MCSE reached 2.91\% for $m$ and 2.31\% for $f$.
Together, changes in distribution-function evaluation, posterior states, and
node allocation shifted endpoints by up to 19.2\% of the new width relative
to the plotted GP-realization bands.

At the selected ocean posterior states, node doubling changed the checked
oxygen-level means by at most 0.2385 concentration units. In OAI, increasing
from 256 to 512 nodes shifted selected reference means by at most 0.0044~mm
(Appendix~\ref{app:oai-display}). Other OAI function locations and
individual-input interval endpoints were outside the precision check.

\section{Simulation design and supporting results}
\label{app:numerical-details}

Both studies use a maximin Latin hypercube for training $X$ and independent
uniform draws for test $X$ (Section~\ref{sec:simulation-protocol}).
The domains are $[-2,2]$ in Study~I and $[-1,1]^2$ in Study~II.
We standardize $X$ and $Y$ on the training data and retain $U$ on its
generating $N_d(0,I_d)$ scale. We score $f$ and imputed $U$ only when
the calibration set contains $d+1$ affinely independent input vectors.

For paired differences, the replication MCSE is their sample standard deviation divided by
the square root of the number of pairs. All intervals are nominally 95\%.
Response intervals include observation noise, and intervals for $f$ and $m$ are pointwise.

UC--GP selects the highest finite training likelihood across converged starts with unrestricted
factor correlations. LVGP uses multiple starts, two latent coordinates per factor, and estimated
noise. EzGP tunes its nugget by training-only cross-validation. These GPs condition on fitted
covariance parameters and include independent test noise only in the test-response variance,
even at coincident inputs. The plug-in GP imputes each missing training input by its conditional
mean given the measurements. The standalone complete-case GP regresses $Y$ on $(X,U)$
using calibrated records and integrates over missing test inputs given the levels.
The --CC versions of UC--GP, LVGP, and EzGP also include $C$ in the response model.
The plug-in and standalone complete-case GPs may use different measurement priors from EIV--GP.
Table~\ref{tab:appendix-simulation-protocol} gives the sampling and integration budgets.

\begin{table}[!htbp]
\centering\small
\caption{Sampling and prediction settings for Studies~I and II.}
\label{tab:appendix-simulation-protocol}
\begin{tabular}{@{}p{.26\linewidth}p{.70\linewidth}@{}}
\toprule
Procedure & Sampling and evaluation settings\\
\midrule
Primary EIV--GP & Four collapsed elliptical slice sampling chains with 5,000 warmup and initially 15,000 retained sweeps. Two Study~I fits required 35,000 or 55,000 retained sweeps for bulk and tail ESS to exceed 100 for every monitored posterior summary.\\[3pt]
Study~I evaluation & 250 posterior states and 512 input draws for means, with 500 draws for responses.\\[3pt]
Study~II evaluation & 200 posterior states and 256 prospective input draws for means, with 500 draws for responses. The original reference calculations used 250,000 simulated pairs $(\bU,\bC)$.\\[3pt]
Plug-in and complete-case GP measurement fits & 4,000 iterations including 1,000 warmup. Both fit the measurement model using only ordinal and exact input measurements.\\[3pt]
Study~I --CC measurement model & Standard-normal inputs and ordered uniform thresholds on $[-8,8]$. Four chains of 12,000 iterations including 4,000 warmup. Evaluation used 16 measurement-model states with 128 input draws per state for means and 64 for responses.\\
\bottomrule
\end{tabular}
\end{table}

\subsection{Study I design and recovery evidence}
\label{app:study1-details}

Independent $N(0,1)$ inputs have level $C=r$ when
$\Phi^{-1}\{(r-1)/6\}<U\leq\Phi^{-1}(r/6)$. We evaluate $\bar h(x,c)$
in~\eqref{eq:study1-heterogeneity-dgm-main} by one-dimensional Gaussian integration
within the level. In each replication,
both regimes use the same training and test inputs, response innovations, and calibration sets.
The 0, 20, or 50 measured training inputs form nested prefixes of a random ordering independent
of $(C,Y,U)$, with no minimum count per level. EIV--GP estimates the ordered thresholds
under a standard normal input distribution.

\paragraph{Evaluation.}
\label{app:study1-observed-mean-evaluation}
\label{app:study1-completed-diagnostics}
\label{app:ezgp-failure-audit}
Under heterogeneity we evaluate $f$ by mean squared error on a $31\times51$ grid over
$[-2,2]\times[-2.5,2.5]$. We score $m$ against the true level mean by RMSE,
and assess input RMSE and intervals on all withheld training inputs at each calibration size.
Table~\ref{tab:study1-completed-intervals} complements the losses in
Table~\ref{tab:study1-main-targets}. The interval score penalizes width
and noncoverage. The log score is the negative log predictive density
at the observed response.

\begin{table}[!htbp]
\centering\small
\caption{Study~I predictive intervals and scores. Bold marks the lowest interval and log scores.}
\label{tab:study1-completed-intervals}
\setlength{\tabcolsep}{5pt}
\renewcommand{\arraystretch}{1.12}
\begin{tabular}{lrrrr}
\toprule
Method (exact training inputs) & Coverage (\%) & Width & Interval score & Log score\\
\midrule
\multicolumn{5}{l}{\textit{$\eta=0$: no within-level variation}}\\
EIV--GP (0) & 98.1 (0.3) & 1.015 (0.006) & 1.055 (0.008) & -0.413 (0.010)\\
EIV--GP (20) & 98.9 (0.2) & 1.064 (0.009) & 1.089 (0.008) & -0.328 (0.011)\\
EIV--GP (50) & 99.7 (0.1) & 1.184 (0.013) & 1.189 (0.013) & -0.187 (0.011)\\
UC--GP & 92.5 (0.5) & 0.595 (0.053) & 0.802 (0.061) & -0.488 (0.053)\\
LVGP & 92.5 (0.5) & 0.407 (0.005) & \textbf{0.549} (0.011) & \textbf{-0.755} (0.014)\\
EzGP & 97.3 (0.7) & 0.555 (0.011) & 0.601 (0.007) & -0.687 (0.010)\\
\addlinespace[5pt]
\multicolumn{5}{l}{\textit{$\eta=1$: within-level heterogeneity}}\\
EIV--GP (0) & 95.5 (0.5) & 1.679 (0.014) & 2.010 (0.049) & 0.508 (0.013)\\
EIV--GP (20) & 94.7 (0.4) & 1.586 (0.012) & 1.875 (0.041) & 0.445 (0.013)\\
EIV--GP (50) & 94.5 (0.4) & 1.531 (0.012) & \textbf{1.764} (0.032) & \textbf{0.396} (0.011)\\
UC--GP & 91.1 (0.5) & 1.867 (0.022) & 2.939 (0.088) & 0.824 (0.019)\\
LVGP & 91.5 (0.5) & 1.867 (0.023) & 2.904 (0.083) & 0.809 (0.018)\\
EzGP & 85.7 (0.6) & 1.542 (0.021) & 3.623 (0.119) & 0.951 (0.028)\\
\bottomrule
\end{tabular}
\end{table}

At $\eta=0$, revealing 50 training inputs raises RMSE for $m$ from $0.136$ to
$0.151$ and predictive RMSE from $0.169$ to $0.183$. Under heterogeneity,
predictive RMSE falls by $0.0214$ (paired MCSE $0.0035$).
The direction of each change persists if we restrict attention to fits
that pass the posterior-summary checks. It also persists if we require
the additional parameter checks.

\begin{figure}[!htbp]
\centering
\includegraphics[width=\linewidth]{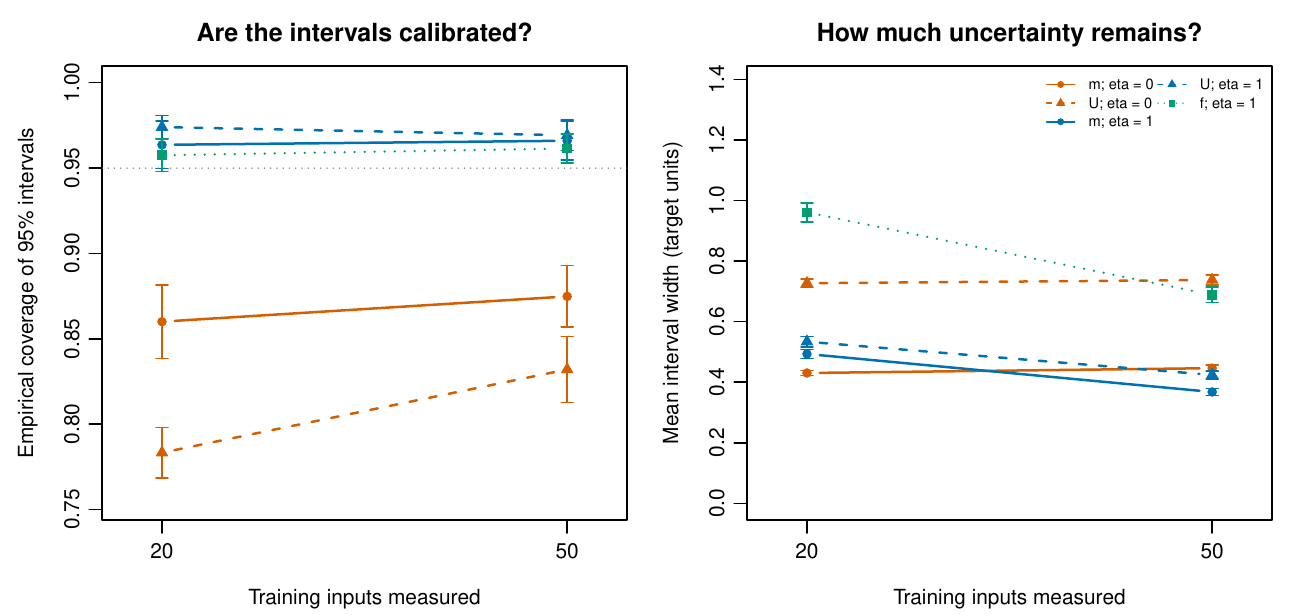}
\caption{Study~I coverage and width of 95\% intervals. Points average 50 datasets. Bars show twice the replication MCSE. The dotted line marks 95\% coverage.}
\label{fig:study1_uncertainty}
\end{figure}

\subsection{Study II design, calibration, and measurement errors}
\label{app:study2-details}

The inputs $\bU\sim N_2(\bzero,\bI_2)$ are independent of $X$.
For $q\in\{2,4\}$, $\bA_q$ contains the first $q$ rows of
\[
\bA_4=
\begin{pmatrix}
1.70&0\\
0.20&1.70\\
1.20&0.70\\
0.70&1.20
\end{pmatrix}.
\]
The Gaussian scores satisfy
\[
  \bS_i=\bA_q\bU_i+\lambda\boldsymbol\zeta_i,\qquad
  \boldsymbol\zeta_i\sim N_q(\bzero,\bI_q),\qquad \lambda=1.
\]
Marginal quartiles give four equiprobable levels per item. The scores share $\bU$ and are
conditionally independent given its value. The response surface is
\begin{equation}
\label{eq:study2-dgm-app}
\begin{split}
f_0(\bx,\bu)={}&0.65\tanh(1.10u_1)+0.50\tanh(0.90u_2)
 +0.30x_1-0.25x_2+0.10x_1x_2\\
&+0.30\tanh(0.60u_1u_2)+0.25x_1\tanh(u_1)
 -0.20x_2\tanh(u_2).
\end{split}
\end{equation}
Response noise is independent $N(0,0.12^2)$. In the four-measurement Gaussian design,
we reveal both inputs for 0, 20, 50, or 80 training observations by cycling through randomized
strata defined by $(C_1,C_2)$.

\paragraph{Fitting and targets.}
\label{app:study2-observed-mean-evaluation}
\label{app:study2-results-audit}
The fitted Gaussian score model estimates cutpoints and a lower-triangular leading loading
block with positive diagonal. Independent unit-variance errors fix scale and impose conditional
independence. Mixed-input benchmarks use one factor per measurement. The plug-in and
complete-case GPs estimate response covariance parameters by maximum likelihood.
We sample prospective inputs given the levels using~\eqref{eq:prospective-score-input-app}.
Since $X$ is independent of $(\bU,\bC)$ in the generating model,
\begin{equation}
\label{eq:study2-m0-truth}
 m_0(\bx,\bc)=E_0\{f_0(\bx,\bU)\mid\bC=\bc\}.
\end{equation}
We refine two-dimensional Gauss--Hermite quadrature until means and relative pattern
probabilities change by less than $10^{-5}$. Within each setting (two or four measurements
with Gaussian errors, or four with logistic errors), the same 5,000 test inputs $(\bx,\bc)$ give
reference means across calibration sizes. The core comparison scores $m$ for EIV--GP alone.

\begin{table}[!htbp]
\centering\small
\caption{Study~II estimation, imputation, and prediction by calibration size.}
\label{tab:study2_calibration}
\label{tab:study2-recovery-extended}
\setlength{\tabcolsep}{4pt}
\begin{tabular}{llrrrr}
\toprule
Measured input pairs & Quantity & RMSE & Coverage (\%) & Width & $Y^*$ CRPS\\
\midrule
0 & $m$ & 0.134 (0.004) & 95.3 (0.5) & 0.531 (0.010) & 0.169 (0.002)\\
20 & $m$ & 0.108 (0.003) & 96.0 (0.5) & 0.424 (0.005) & 0.162 (0.002)\\
80 & $m$ & \textbf{0.080} (0.002) & 95.7 (0.7) & 0.316 (0.003) & \textbf{0.157} (0.002)\\
\addlinespace
20 & $f$ & 0.134 (0.004) & 97.8 (0.4) & 0.538 (0.007) & ---\\
20 & $U_1$ & 0.462 (0.006) & 94.6 (0.4) & 1.692 (0.016) & ---\\
20 & $U_2$ & 0.523 (0.006) & 94.3 (0.4) & 1.950 (0.021) & ---\\
80 & $U_1$ & 0.448 (0.012) & 94.7 (0.8) & 1.643 (0.020) & ---\\
80 & $U_2$ & 0.511 (0.012) & 94.6 (0.7) & 1.931 (0.020) & ---\\
\bottomrule
\end{tabular}
\par\smallskip\begin{minipage}{0.98\linewidth}\footnotesize
Means (replication MCSEs) over 50 datasets. The 95\% intervals are
pointwise for $f$ and $m$ and individual for $U_1$ and $U_2$.
Scores for $U$ use the inputs still masked at each calibration size.
We evaluated $f$ at independent test inputs only for 20 and 50 measured pairs.
\end{minipage}
\end{table}

\paragraph{Calibration results.}
Table~\ref{tab:study2_calibration} extends the four-item Gaussian results
in Tables~\ref{tab:simulation-aggregate-recovery} and~\ref{tab:study2_comparison}
to 0, 20, and 80 measured pairs.
Increasing calibration from 50 to 80 pairs reduces RMSE for $m$ by
$0.0115$ across all 50 datasets (paired MCSE $0.0013$).
In 44 datasets both fits passed the MCMC checks for the monitored
posterior summaries. The reduction there is $0.0112$ ($0.0013$).
At 20, 50, and 80 measured pairs, 7, 44,
and 49 fits met these criteria, respectively. Only two datasets met them at both 0 and
50 measured pairs. The primary summaries include all fits.

\paragraph{Additional measurements.}
With Gaussian errors and 50 measured training pairs, we increase the number
of ordinal items from two to four. We hold $X,U$, the responses, the first
two score innovations, and the calibration mask fixed. Predictive RMSE falls from $0.340$ to $0.288$ (15.5\%), while the mean number
of test observations with unseen patterns rises from 0.22 to 49.1.

\paragraph{Pressure test with logistic measurement errors.}
With $q=4$ and 50 measured pairs, we replace the Gaussian measurement errors with independent
logistic errors of scale $\sqrt{3}/\pi$, preserving unit variance. We fix $X,U$, response
innovations, $f_0$, and $\lambda=1$ and recompute marginal quartiles under the Gaussian--logistic
convolution. The resulting conditional input distribution changes the reference mean
in~\eqref{eq:study2-m0-truth}. Table~\ref{tab:study2-comparison-extended} reports prediction for both
additional settings. We retain the Gaussian model in each case.

\begin{table}[!htbp]
\centering\small
\caption{Study~II prediction with two items or with logistic measurement errors.}
\label{tab:study2-comparison-extended}
\setlength{\tabcolsep}{4pt}
\begin{tabular}{llrrrr}
\toprule
Setting & Method & RMSE & CRPS & Coverage (\%) & Width\\
\midrule
Gaussian $q=2$ & EIV--GP & \textbf{0.340} (0.004) & \textbf{0.188} (0.002) & 95.2 (0.3) & 1.338 (0.012)\\
 & UC--GP & 0.382 (0.006) & 0.215 (0.003) & 90.5 (0.6) & 1.305 (0.017)\\
 & LVGP & 0.372 (0.005) & 0.209 (0.003) & 90.7 (0.6) & 1.286 (0.015)\\
 & EzGP & 0.416 (0.005) & 0.237 (0.003) & 84.7 (0.6) & 1.193 (0.015)\\
\addlinespace
Logistic $q=4$ & EIV--GP & \textbf{0.284} (0.003) & \textbf{0.156} (0.002) & 95.1 (0.3) & 1.119 (0.009)\\
 & UC--GP & 0.481 (0.013) & 0.270 (0.007) & 85.4 (0.8) & 1.359 (0.050)\\
 & LVGP & 0.358 (0.005) & 0.204 (0.003) & 81.6 (1.1) & 0.948 (0.017)\\
 & EzGP & 0.360 (0.005) & 0.202 (0.003) & 91.4 (0.6) & 1.245 (0.014)\\
\bottomrule
\end{tabular}
\par\smallskip\begin{minipage}{\linewidth}\footnotesize\raggedright
Only EIV--GP uses the 50 measured pairs. Each row averages 50 datasets.
Table~\ref{tab:study2_comparison} gives the four-item Gaussian results.
\end{minipage}
\end{table}

\subsection{Predictive comparisons and response feedback}
\label{app:numerical-revised-protocol}

\paragraph{Paired predictive contrasts.}
Table~\ref{tab:numerical-when} compares CRPS across 50 paired datasets, retaining finite
scores from optimizer-flagged fits. All methods use every training response and
predict from $(X,C)$. Only EIV--GP uses the exact training inputs.
We classify test patterns by whether they occurred in training and score only nonempty strata.

\begin{table}[!htbp]
\centering\small
\caption{Paired CRPS differences (EIV--GP minus comparator). Negative values favor EIV--GP.}
\label{tab:numerical-when}
\begin{tabular}{lrrr}
\toprule
\multicolumn{4}{l}{A. Study I: EIV--GP minus LVGP}\\
Regime & 0 exact inputs & 20 exact inputs & 50 exact inputs\\
\midrule
$\eta=0$ & 0.0267 (0.0010) & 0.0342 (0.0013) & 0.0422 (0.0013)\\
$\eta=1$ & -0.0255 (0.0019) & -0.0340 (0.0023) & -0.0403 (0.0026)\\
\midrule
\multicolumn{4}{l}{B. Study II: Four ordinal measurements with Gaussian errors, 50 measured input pairs}\\
Comparator & Seen & Unseen & Unseen minus seen\\
\midrule
UC--GP & -0.0843 (0.0083) & -0.1164 (0.0086) & -0.0321 (0.0082)\\
LVGP & -0.0347 (0.0039) & -0.0545 (0.0056) & -0.0197 (0.0049)\\
EzGP & -0.0371 (0.0022) & -0.0503 (0.0033) & -0.0132 (0.0035)\\
\bottomrule
\end{tabular}
\end{table}

\paragraph{Complete-case procedures.}
The complete-case comparisons use the same exact training inputs for each method across
50 datasets per setting (Tables~\ref{tab:followup-study1-cc} and~\ref{tab:followup-study2-cc}).
In each Study~I regime, one shared measurement fit failed the diagnostic criteria with 20
exact inputs. All passed with 50. At $\eta=0$, LVGP--CC with 20 inputs has the lowest
complete-case RMSE, yet its log score is 2913.6 (MCSE 2764.0) and its coverage is 68.3\%.

\begin{table}[!htbp]
\centering\small
\caption{Study~I prediction and interval coverage for complete-case methods.}
\label{tab:followup-study1-cc}
\setlength{\tabcolsep}{3pt}
\begin{tabular}{llrrrrrr}
\toprule
&&\multicolumn{4}{c}{20 exact training inputs}&\multicolumn{2}{c}{50 exact training inputs}\\
\cmidrule(lr){3-6}\cmidrule(lr){7-8}
Regime & Method & RMSE & CRPS & Cov. & Width & Cov. & Width\\
\midrule
$\eta=0$ & UC--GP--CC & 0.409 (0.020) & 0.223 (0.011) & 66.9 & 0.632 & 89.8 & 0.627\\
 & LVGP--CC & \textbf{0.249} (0.017) & \textbf{0.142} (0.010) & 68.3 & 0.459 & 88.1 & 0.410\\
 & EzGP--CC & 0.337 (0.009) & 0.175 (0.004) & 95.9 & 1.352 & 96.6 & 0.714\\
\addlinespace
$\eta=1$ & UC--GP--CC & 0.660 (0.018) & 0.370 (0.012) & 78.9 & 1.722 & 92.0 & 1.577\\
 & LVGP--CC & \textbf{0.607} (0.009) & 0.338 (0.006) & 84.2 & 1.746 & 92.5 & 1.583\\
 & EzGP--CC & 0.608 (0.009) & \textbf{0.336} (0.006) & 91.4 & 2.066 & 94.7 & 1.793\\
\bottomrule
\end{tabular}
\par\smallskip\begin{minipage}{0.98\linewidth}\footnotesize
Losses average 50 datasets (replication MCSEs in parentheses).
Coverage (\%) and width refer to 95\% response intervals. Bold marks
the lowest loss per regime. For 50 exact inputs, see
Table~\ref{tab:study1-main-targets} for RMSE and CRPS.
\end{minipage}
\end{table}

In Study~II all 100 shared measurement fits met the diagnostic criteria. Two of 300 complete-case
optimizations failed to converge, both for LVGP--CC with 20 measured pairs. Including both fits,
LVGP--CC has 34.9\% coverage and a mean negative log predictive density of 929.0 (MCSE 355.1) at that calibration size.
We used 512 posterior states to rescore EIV--GP for this comparison and 200 for the primary
comparison in Table~\ref{tab:study2_comparison}.

\begin{table}[!htbp]
\centering\small
\caption{Study~II prediction by EIV--GP and complete-case methods across 50 datasets.}
\label{tab:followup-study2-cc}
\begin{tabular}{llrrrr}
\toprule
Measured pairs & Method & $Y^*$ RMSE & CRPS & Cov. & Width\\
\midrule
20 & EIV--GP & \textbf{0.293} (0.004) & \textbf{0.161} (0.002) & 95.9 & 1.189\\
20 & UC--GP--CC & 0.749 (0.025) & 0.472 (0.018) & 53.1 & 0.958\\
20 & LVGP--CC & 0.548 (0.017) & 0.378 (0.015) & 34.9 & 0.539\\
20 & EzGP--CC & 0.436 (0.009) & 0.256 (0.005) & 99.1 & 2.476\\
\addlinespace
50 & EIV--GP & \textbf{0.288} (0.004) & \textbf{0.158} (0.002) & 95.8 & 1.152\\
50 & UC--GP--CC & 0.461 (0.020) & 0.264 (0.013) & 83.6 & 1.264\\
50 & LVGP--CC & 0.321 (0.005) & 0.180 (0.003) & 89.4 & 1.083\\
50 & EzGP--CC & 0.335 (0.005) & 0.211 (0.003) & 99.8 & 2.404\\
\bottomrule
\end{tabular}
\par\smallskip\begin{minipage}{0.98\linewidth}\footnotesize
Entries are means across datasets, with replication MCSEs in parentheses.
Coverage (\%) and width refer to nominal 95\% predictive intervals.
Bold marks the lowest RMSE and CRPS at each calibration size.
EIV--GP uses all 100 training responses. The complete-case methods use the
20 or 50 responses for which both input coordinates were measured.
\end{minipage}

\end{table}

\paragraph{How training responses inform missing inputs.}
In the four-measurement Gaussian setting of Study~II, training responses update the missing
inputs and shared measurement parameters under the joint posterior (FULL). The cut posterior
(CUT) draws both from the ordinal and exact measurements alone, then fits the response GP
to the completed inputs. With $\theta_{\rm resp}=(V,r,\xi)$ and $\sigma_\epsilon^2=V(1-r)$, CUT factorizes as
\[
 p(\bU_{\mathcal M},\bpsi\mid C,\bU_{\mathcal O})\,
 p(f,\theta_{\rm resp}\mid X,Y,\bU).
\]
Both fits integrate over missing inputs and use the same data, calibration sets, priors,
identification constraints, and kernel. We scored FULL on all 50 datasets at each
calibration size. CUT scores were available for replicates 1--28 with 20 measured
pairs and 1--14 with 50 measured pairs. We compare the methods only on these
matched datasets. The differences need not generalize to the remaining datasets.

FULL gave narrower intervals for all five quantities at both calibration sizes.
At 50 measured pairs, its 95\% intervals for $U_1$ covered 93.3\% of withheld values, compared with 94.9\% under CUT
(Table~\ref{tab:followup-feedback}).

\begin{table}[!htbp]
\centering\small
\caption{Study~II errors and interval coverage for matched joint (FULL) and cut (CUT) fits.}
\label{tab:followup-feedback}
\label{tab:followup-feedback-intervals}
\setlength{\tabcolsep}{4pt}
\begin{tabular}{llrrrr}
\toprule
Training observations measured & Quantity & RMSE & Paired difference & Coverage (\%) & Width\\
\midrule
20 & $Y^*$ & \textbf{0.298} / 0.323 & $-0.0253$ (0.0029) & 95.4 / 98.0 & 1.183 / 1.603\\
20 & $m$ & \textbf{0.108} / 0.162 & $-0.0537$ (0.0039) & 96.4 / 94.2 & 0.437 / 0.590\\
20 & $f$ & \textbf{0.135} / 0.195 & $-0.0599$ (0.0054) & 98.0 / 95.2 & 0.540 / 0.724\\
20 & $U_1$ & \textbf{0.458} / 0.536 & $-0.0773$ (0.0081) & 94.8 / 94.9 & 1.684 / 2.105\\
20 & $U_2$ & \textbf{0.512} / 0.550 & $-0.0376$ (0.0042) & 94.7 / 95.3 & 1.958 / 2.160\\
\addlinespace
50 & $Y^*$ & \textbf{0.295} / 0.310 & $-0.0147$ (0.0032) & 94.9 / 97.8 & 1.144 / 1.481\\
50 & $m$ & \textbf{0.095} / 0.132 & $-0.0367$ (0.0041) & 96.0 / 96.1 & 0.364 / 0.516\\
50 & $f$ & \textbf{0.119} / 0.151 & $-0.0322$ (0.0074) & 96.6 / 97.9 & 0.427 / 0.646\\
50 & $U_1$ & \textbf{0.468} / 0.540 & $-0.0715$ (0.0096) & 93.3 / 94.9 & 1.662 / 2.096\\
50 & $U_2$ & \textbf{0.496} / 0.553 & $-0.0566$ (0.0051) & 95.1 / 95.3 & 1.913 / 2.132\\
\bottomrule
\end{tabular}
\par\smallskip\begin{minipage}{0.98\linewidth}\footnotesize
Entries show FULL / CUT for 28 datasets with 20 measured pairs and 14 with
50 pairs. Bold marks the lower RMSE. Differences are FULL minus CUT
(replication MCSEs). Among the nominal 95\% intervals,
only those for responses include noise. We score $U$ on missing training inputs and $f$ on
independent test inputs. See Appendix~\ref{app:mixing-visual-assessment}
for within-fit numerical error.
\end{minipage}
\end{table}

CUT uses four measurement chains of 100,000 iterations including 20,000 warmup. For each
of up to 32 equally weighted measurement draws, we run four GP chains of 4,000 iterations
including 1,000 warmup. Keeping four states per GP chain gives 512 states for 32 draws,
matching FULL. Per GP state, both methods use 128 prospective input draws for $m$ and
16 for $Y^*$. The --CC methods use shared measurement states with 128 and 64 draws,
respectively. Only FULL and CUT provide intervals for $m$, which integrate the GP covariance.
Appendix~\ref{app:mixing-visual-assessment} examines sensitivity to the retained states and
integration nodes.

\paragraph{Unseen combinations.}
For each comparator, we calculate the difference in CRPS (FULL minus comparator) for unseen
patterns and subtract the corresponding difference for seen patterns. A positive interaction
means the CRPS difference is less favorable to FULL on unseen patterns. Among the 50 datasets
in Table~\ref{tab:followup-study2-cc}, the interactions for UC--GP--CC, LVGP--CC, and EzGP--CC
are $0.0104$ ($0.0205$), $-0.0174$ ($0.0126$), and $0.0236$ ($0.0040$) at 20 measured pairs,
and $-0.0172$ ($0.0079$), $-0.0063$ ($0.0028$), and $0.0061$ ($0.0024$) at 50.
The FULL--CUT interactions are $0.0069$ ($0.0029$) and $0.0040$ ($0.0023$), respectively.
Parentheses give paired replication MCSEs.

\section{Real data applications}
\label{app:real-data}
\begingroup
\def\RealDataAppendixGrouped{1}
\setlength{\intextsep}{6pt plus 2pt minus 2pt}
\captionsetup{skip=4pt}
At both calibration levels, we impute the same masked training inputs
using the observed responses. For prospective imputation we withhold
both $U$ and $Y$ in the test fold. In our fits, $U\perp X$ and
$p(C\mid U,X)=p(C\mid U)$. Thus, at each posterior draw, the ordinal
measurements alone determine the prospective input distribution.

In the retrospective plots, histograms show measured inputs. Dashed
curves show the distribution of individual posterior means. Solid curves
pool posterior draws across individuals. Both use the bandwidth estimated
from the measured inputs.

The predictive-score tables report five-fold means (SDs) for the continuous
ranked probability score (CRPS) and mean 95\% predictive interval width.
Bold marks the lowest mean CRPS per comparison. For the clinical cohorts,
we also compare predictions for combinations of levels seen and unseen
in training. In those tables, bold marks the lowest loss at zero calibration.

Each fit used four chains of 50,000 iterations, including 5,000 warmup iterations.
Appendix~\ref{app:oai-mcmc} gives the basis for retaining two chains in one OAI fit.
Diagnostics use all post-warmup draws from retained chains. Trace plots show
1,500 evenly spaced draws per chain. In both clinical studies, UC--GP
reported convergence. Optimizer status was unavailable for EzGP.

In the clinical cohorts, the probit scores have zero intercepts and independent standard
normal errors, and $Y\perp C\mid X,U,f$. We standardize $U$ using the calibration set
and $X,Y$ using the training fold. To check the ordinal model, we replicate held-out
item levels conditional on measured inputs. At each of 512 posterior states, divided
equally among retained chains, we generate four replicates. For observed and replicated
data we use the same loadings and cutpoints. The marginal discrepancy sums squared
differences between observed and expected item-level counts, scaled by their conditional
variances. For each pair of cumulative indicators from different items, we
standardize the sum of residual products. The cross-item discrepancy
is the largest absolute value across 174 pairs in OAI and 324 in ADNI.

\begin{table}[H]\centering\small
\caption{Posterior predictive checks of clinical ratings given imaging measurements.}
\label{tab:clinical-ordinal-checks}
\begin{tabular}{llrr}\toprule
Cohort & Training fraction with imaging & Cross-item & Marginal counts\\\midrule
OAI & 20\% & 0--0.00537 & 0.4512--0.9902\\
    & 50\% & 0--0.00195 & 0.7969--0.9639\\
ADNI & 20\% & 0--0.00342 & 0.0142--0.7280\\
     & 50\% & 0--0.00391 & 0.5781--0.9746\\
\bottomrule\end{tabular}
\par\smallskip\begin{minipage}{\linewidth}\footnotesize
Entries give the range of posterior predictive tail areas over five folds. Each tail
area is the proportion of 2,048 replicates with discrepancy at least as large as observed.
\end{minipage}\end{table}

In both cohorts the observed cross-item discrepancy exceeded the 99th percentile of
replicates in every fold. The ADNI marginal counts also showed lack of fit in fold~3
at 20\% calibration (29 of 2,048 replicates reached the observed discrepancy). In ADNI, cognitive variation beyond that associated with FDG uptake and
hippocampal volume may contribute \citep{farias2008measurement}. Slow mixing limits
the precision of the ADNI fold~4 check at 20\% calibration
(Appendix~\ref{app:adni-mcmc}).

\subsection{Ocean silicate prediction with ordinal oxygen levels}
\label{app:ocean-si}

\subsubsection{Design and calibration}
From the GLODAPv2.2023 Pacific product \citep{lauvset2024annual}, we retain one observation
per cruise--station profile within $10$--$50^\circ\mathrm{N}$, $140$--$240^\circ\mathrm{E}$,
300--1500 dbar, and $0<U<180\,\mu\mathrm{mol}\,\mathrm{kg}^{-1}$. We require finite temperature
and salinity and quality flag 2 for silicate, oxygen, and nitrate. Cutpoints of 50, 100, and
150 define oxygen levels 0--3, with ties assigned to the higher level. Within levels, we
stratify selection by oxygen quartile and log-pressure half. Folds balance oxygen and
pressure, with 100 training and 25 test profiles per level. Of the 151 cruises, 109 contributed profiles to more than one fold.

Within each level, a seeded exchange search balances salinity and log-pressure quantile bins
in nested training calibration sets of 20 and 50 profiles. We randomized the test profiles separately within each level.
At 20\% training calibration, we revealed five concentrations per level.
At 50\%, quotas alternated between 12 and 13 across levels and folds
for a total of 50 per fold. All methods used the same test masks.
Fitting uses training-fold transformations. We use the cohort silicate SD
$s_Y=40.1125$ only to scale the reported predictive scores.

\phantomsection\label{app:ocean-display}
To select the reference salinity and pressure in Figure~\ref{fig:ocean-main-inference}B--C,
we search 33.90--34.50 by 0.05 and 400--1000 dbar by 50. Distances use salinity and
log pressure scaled by their training SDs. The reference (34.15, 600 dbar) minimizes the
largest distance across levels to the fifth-nearest training profile with measured oxygen,
with ties broken by the sum of distances. In fold 1 at 50\% calibration these five profiles
per level set the oxygen range in B and furnish the observations in B--C. Panel C jitters
the observations within each level. Their salinities
span 34.077--34.237 and pressures 500.3--706.4 dbar. The posterior median response-noise
SD is 5.72 $\mu\mathrm{mol}\,\mathrm{kg}^{-1}$ (95\% credible interval 5.18--6.34).

\subsubsection{Imputation and prediction}
\label{app:ocean-recovery}
\paragraph{Imputing oxygen concentrations.}
Retrospective scores use 50 masked training profiles per level per fold (464 distinct profiles).
Bias changes sign between levels 0 and 1, and coverage is lowest at level 1
(Table~\ref{tab:ocean-imputation}A). Of 1,000 nominal 95\% intervals, 480 extend outside
the cohort oxygen range at 20\% calibration and 495 at 50\%. Prospective intervals cover
about 96\% at both calibration levels in the four paired folds. They are wider than the
retrospective intervals, which were evaluated on different profiles (panel B).

\begin{table}[H]
\centering\small
\caption{Retrospective and prospective oxygen imputation by calibration level.}
\label{tab:ocean-imputation}
\label{tab:ocean-imputation-aggregate}
\label{tab:ocean-si-imputation-class}
\label{tab:ocean-si-imputation}
\setlength{\tabcolsep}{4pt}
\begin{tabular}{llrrrr}
\toprule
Ordinal oxygen level & Training fraction & Bias & RMSE & Coverage (\%) & Width\\
\midrule
\multicolumn{6}{l}{\textit{A. Retrospective imputation}}\\
All & 20\% & 0.16 (0.98) & 13.82 (0.90) & 89.5 (2.4) & 50.13 (2.11)\\
All & 50\% & 0.32 (0.62) & 12.81 (0.63) & 91.3 (1.8) & 48.20 (2.42)\\
\addlinespace[3pt]
0 & 20\% & -13.11 (2.13) & 18.41 (3.04) & 91.6 (2.6) & 62.51 (5.03)\\
0 & 50\% & -11.55 (1.90) & 16.36 (2.94) & 93.6 (2.2) & 60.82 (2.96)\\
\addlinespace[3pt]
1 & 20\% & 8.53 (1.45) & 14.50 (0.87) & 78.8 (6.9) & 36.83 (1.99)\\
1 & 50\% & 7.21 (0.96) & 13.61 (0.85) & 82.4 (5.2) & 36.16 (1.59)\\
\addlinespace[3pt]
2 & 20\% & -1.46 (1.67) & 8.87 (0.93) & 88.0 (3.2) & 29.86 (1.10)\\
2 & 50\% & -0.78 (1.11) & 8.68 (0.78) & 90.8 (3.6) & 30.34 (2.31)\\
\addlinespace[3pt]
3 & 20\% & 6.67 (2.20) & 11.30 (1.56) & 99.6 (0.9) & 71.32 (3.04)\\
3 & 50\% & 6.41 (1.68) & 10.95 (1.34) & 98.4 (1.7) & 65.49 (4.03)\\
\midrule
\multicolumn{6}{l}{\textit{B. Prospective imputation}}\\
All & 20\% & -0.02 (0.55) & 14.67 (0.24) & 96.3 (1.7) & 65.50 (0.61)\\
All & 50\% & 0.44 (0.24) & 14.97 (0.15) & 96.0 (1.4) & 66.25 (0.19)\\
\bottomrule
\end{tabular}
\par\smallskip\begin{minipage}{\linewidth}\footnotesize
Panel A averages five folds. Panel B uses four paired folds (2--5).
We could not verify the fold~1 archive for prospective evaluation at
20\% training calibration. For each test profile, we averaged the
level-specific oxygen distributions over 180,000 retained states.
We then took the mean and quantiles of this mixture. Bias is posterior mean minus measured oxygen. Bias, RMSE, and width are in $\mu\mathrm{mol}\,\mathrm{kg}^{-1}$. Coverage and width refer to equal-tailed 95\% posterior intervals for oxygen.
\end{minipage}
\end{table}

In fold~1, we pooled posterior draws across all four levels for the 200
masked profiles. The resulting distribution extends beyond the measured
oxygen range, as the unbounded input model allows
(Figure~\ref{fig:ocean-input-density}).

\begin{figure}[H]
\centering
\includegraphics[width=\linewidth]{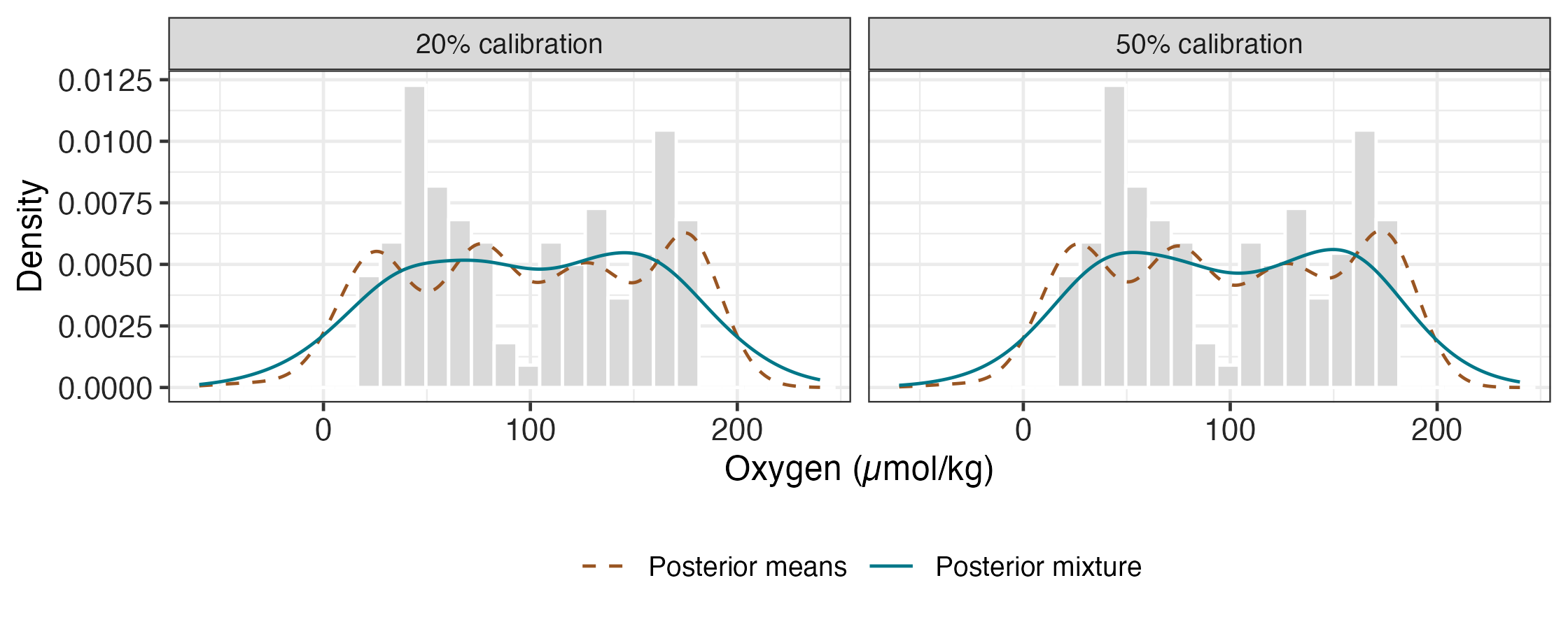}
\caption{Measured and imputed oxygen in fold~1 at 20\% and 50\% calibration. The axis spans $-60$ to $240\,\mu\mathrm{mol}\,\mathrm{kg}^{-1}$.}
\label{fig:ocean-input-density}
\end{figure}

\paragraph{Additional predictive scores.}
\label{app:ocean-resolution}
Revealing test oxygen reduced mean CRPS and narrowed predictive intervals
at both calibration levels
(Table~\ref{tab:ocean-si-resolution}B).

\begin{table}[H]\centering\small
\caption{CRPS and predictive interval width for silicate.}\label{tab:ocean-si-resolution}
\setlength{\tabcolsep}{4pt}
\begin{tabular*}{\linewidth}{@{\extracolsep{\fill}}lcccc@{}}
\toprule
\multicolumn{5}{@{}l}{\textit{A. No training oxygen measurements, full test fold (100 profiles)}}\\
Method & \multicolumn{2}{c}{CRPS/$s_Y$} & \multicolumn{2}{c}{Width/$s_Y$}\\
\cmidrule(lr){2-3}\cmidrule(lr){4-5}
EIV--GP & \multicolumn{2}{c}{\textbf{0.117} (0.012)} & \multicolumn{2}{c}{0.843 (0.028)}\\
UC--GP & \multicolumn{2}{c}{0.158 (0.027)} & \multicolumn{2}{c}{1.182 (0.152)}\\
LVGP & \multicolumn{2}{c}{0.118 (0.008)} & \multicolumn{2}{c}{0.847 (0.023)}\\
EzGP & \multicolumn{2}{c}{0.125 (0.012)} & \multicolumn{2}{c}{0.814 (0.009)}\\
\midrule
\multicolumn{5}{@{}l}{\textit{B. Fixed EIV--GP fits, full test fold (100 profiles)}}\\
 & \multicolumn{2}{c}{20\% of training profiles} & \multicolumn{2}{c}{50\% of training profiles}\\
\cmidrule(lr){2-3}\cmidrule(lr){4-5}
 & CRPS/$s_Y$ & Width/$s_Y$ & CRPS/$s_Y$ & Width/$s_Y$\\
All $U$ masked & 0.117 (0.011) & 0.922 (0.048) & 0.121 (0.012) & 1.073 (0.064)\\
Some $U$ observed & \textbf{0.109} (0.008) & 0.855 (0.040) & \textbf{0.103} (0.009) & 0.827 (0.019)\\
\midrule
\multicolumn{5}{@{}l}{\textit{C. Method comparison on test profiles with measured oxygen}}\\
 & \multicolumn{2}{c}{20\% of training profiles (20 test)} & \multicolumn{2}{c}{50\% of training profiles (50 test)}\\
\cmidrule(lr){2-3}\cmidrule(lr){4-5}
 & CRPS/$s_Y$ & Width/$s_Y$ & CRPS/$s_Y$ & Width/$s_Y$\\
EIV--GP & \textbf{0.085} (0.010) & 0.603 (0.045) & \textbf{0.091} (0.011) & 0.585 (0.073)\\
UC--GP--CC & 0.179 (0.055) & 1.305 (0.255) & 0.137 (0.037) & 0.917 (0.274)\\
LVGP--CC & 0.114 (0.008) & 0.738 (0.127) & 0.102 (0.012) & 0.667 (0.083)\\
EzGP--CC & 0.118 (0.035) & 0.718 (0.192) & 0.099 (0.019) & 0.596 (0.156)\\
\bottomrule\end{tabular*}
\par\smallskip\begin{minipage}{\linewidth}\footnotesize
For the comparisons in Table~\ref{tab:ocean-main-comparison}, the common
scale is the cohort silicate SD ($s_Y=40.1125$).
\end{minipage}\end{table}

\subsubsection{MCMC diagnostics}
\label{app:ocean-numerical}\label{app:ocean-mcmc}
\begin{table}[H]\centering\small
\caption{Ocean parameter diagnostics by fraction of training profiles with measured oxygen.}
\label{tab:ocean-mcmc}
\label{tab:application-convergence}
\begin{tabular}{lrrr}\toprule
Training fraction & Max. $\widehat R$ & Min. bulk ESS & Min. tail ESS\\\midrule
0\% & 1.077 & 36.1 & 338.1\\
20\% & 1.876 & 5.7 & 32.8\\
50\% & 1.016 & 184.6 & 642.8\\
\bottomrule\end{tabular}
\par\smallskip
{\footnotesize Extrema are over monitored parameters and dictionary occupancy indicators. Undefined diagnostics, which can occur for constant indicators, are excluded.}
\end{table}

In fold 4 at 20\% calibration, chains 2 and 4 stay at lengthscale index $J_1=5$ for 13,461
and 29,248 iterations (occupancy $\widehat R=1.876$, Table~\ref{tab:ocean-mcmc}).
Oxygen imputations and the conditional variance of $m(x,c)$ shift with the index
(Figure~\ref{fig:ocean-fold1-parameter-traces}, top). In fold 5 at 50\% calibration,
the index switches more often and imputed oxygen and conditional means show greater
overlap across chains (bottom). In uncalibrated fold 2 the selected conditional mean
has $\widehat R=1.076$.

\begin{figure}[H]\centering
\includegraphics[width=\linewidth]{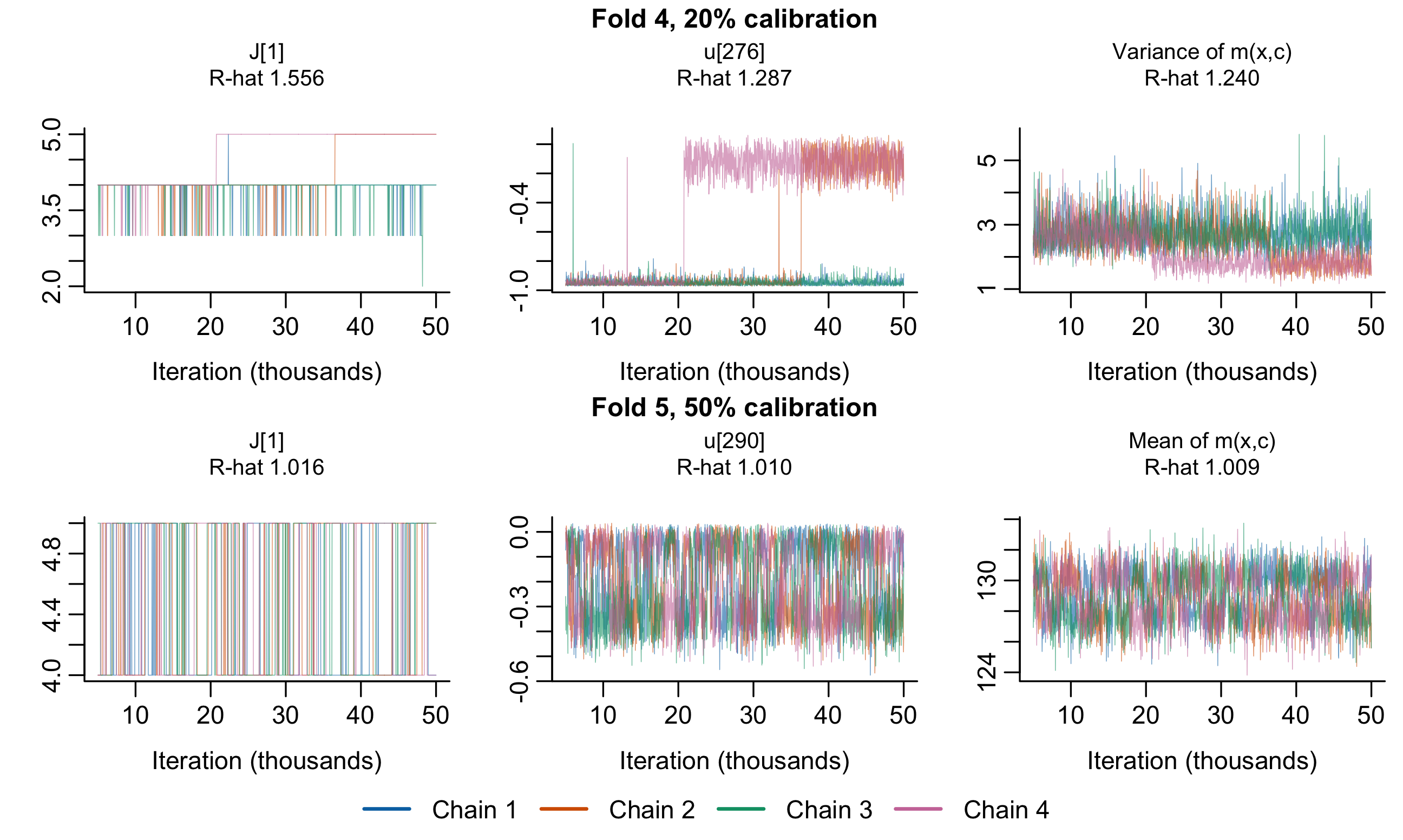}
\caption{Ocean traces for the lengthscale index, imputed oxygen, and conditional variance (top) or mean (bottom) of $m(x,c)$.}
\label{fig:ocean-fold1-parameter-traces}
\end{figure}

For fold~4 at 20\% calibration, we recalculated predictions one chain at
a time. On profiles with measured test oxygen, the five-fold mean RMSE
ranged from 6.32 to 6.66, compared with 6.45 for pooled draws.
Coverage for masked training oxygen in fold 4 ranges from 86.0\% to 87.5\% across chains,
and the largest endpoint shift reaches 92\% of the pooled interval width.

\subsection{Predicting joint-space width from radiographic item levels in OAI}
\label{app:oai-jsw}

\subsubsection{Design and calibration}
We use one knee per woman (right knee preferred) for 329 women with complete baseline
MRI09B measurements. MRI cartilage thickness (\texttt{V00WMTFMTH}) sums the medial tibial
(\texttt{MT.ThCtAB}) and central medial femoral (\texttt{cMF.ThCtAB}, 75\% femoral region)
thicknesses from the dual-echo steady-state acquisition. Radiographic joint-space width
(\texttt{V00JSW225}) is measured at normalized location 0.225. Both are in millimeters.
Joint-space width and item levels come from radiographic assessment projects 16 and 15,
respectively \citep{oaiImageAssessments2016}. The covariates are age (\texttt{V00AGE},
years), BMI (\texttt{P01BMI}, $\mathrm{kg/m^2}$), and height (\texttt{P01HEIGHT}, mm).
The items in Table~\ref{tab:oai-items} exclude joint-space narrowing and the
Kellgren--Lawrence assessment.

\begin{table}[H]
\centering\small
\caption{OAI radiographic grades and model codes.}
\label{tab:oai-items}
\setlength{\tabcolsep}{4pt}
\begin{tabular}{llll}
\toprule
Coordinate & OAI field & Radiographic feature & Recorded levels\\
\midrule
$C_1$ & \texttt{V00XROSFM} & Medial femoral osteophytes & 0, 1, 2, 3\\
$C_2$ & \texttt{V00XROSTM} & Medial tibial osteophytes & 0, 1, 2, 3\\
$C_3$ & \texttt{V00XRSCFM} & Medial femoral sclerosis & 0, 1, 2\\
$C_4$ & \texttt{V00XRSCTM} & Medial tibial sclerosis & 0, 1, 2\\
$C_5$ & \texttt{V00XROSFL} & Lateral femoral osteophytes & 0, 1, 2, 3\\
$C_6$ & \texttt{V00XROSTL} & Lateral tibial osteophytes & 0, 1, 2, 3\\
$C_7$ & \texttt{V00XRSCFL} & Lateral femoral sclerosis & 0, 1, 2/3\\
$C_8$ & \texttt{V00XRSCTL} & Lateral tibial sclerosis & 0, 1, 2\\
\bottomrule
\end{tabular}
\par\smallskip\begin{minipage}{\linewidth}\footnotesize
Recorded levels map in order to $1,\ldots,m_j$. For $C_7$, levels 2 and 3 share code 3. One participant had recorded level 3.
\end{minipage}
\end{table}

Folds balance $(X,C)$. We selected nested subsets separately for training
and testing, using proportional $(C_1,C_2)$ quotas and a fixed random order
within strata. The two training sets calibrate 20\% and 50\% of the knees.
In fold~5, a within-stratum adjustment ensured every item level appeared
in the smaller set. It preserved both the quotas and the larger set.

We selected test knees using grades alone (seed 516455372).
All methods used the same nested subsets of 13 and 33 knees per fold
(Table~\ref{tab:oai-prediction}).
An earlier exploratory analysis used observed prediction errors to choose among 5,000
allocations. It maximized the smaller of EIV--GP's two RMSE advantages over the best
complete-case comparator. On those selected knees, the retained draws give EIV--GP
mean RMSEs of 0.599 and 0.675 mm at 20\% and 50\% calibration, respectively.
On the working scale $U\sim N(0,1)$. We constrain the leading loading to be positive at
zero calibration and estimate all eight loadings freely when MRI anchors the input scale.

\paragraph{Response surfaces.}
\label{app:oai-display}
In Figure~\ref{fig:oai-main-inference}B, age, BMI, and height take their fold~5
training medians (62 years, $30.3\,\mathrm{kg/m^2}$, and 1625.75 mm).
The curve spans the 10th--90th percentiles of thickness in the 50\% calibration set. Circles
mark the 12 measured knees in that range nearest the reference covariates in standardized
Euclidean distance. Panel C varies age over its training 10th--90th percentiles and $C_1$
over levels 0--3. We fix BMI and height at their medians. The remaining
items take their levels from the most common profile $(2,2,1,1,1,1,1,1)$
(model codes). Nine participants
match those items and the age range. The posterior median response-noise SD is 0.73 mm
(95\% credible interval 0.66--0.81). We use 250 posterior states per chain for prediction
and 64 for the surfaces, with 256 integration nodes for $m(x,c)$.

Figure~\ref{fig:oai-all-surfaces} repeats the panel B slice at each fold's medians and
calibration percentiles. In fold 5 at 20\% calibration, we used the two retained chains
(Appendix~\ref{app:oai-mcmc}). As thickness increased from 2.53 to 4.02 mm,
estimated mean joint-space width rose from 3.38 to 6.24 mm.

\begin{figure}[H]
\centering
\includegraphics[width=.92\linewidth]{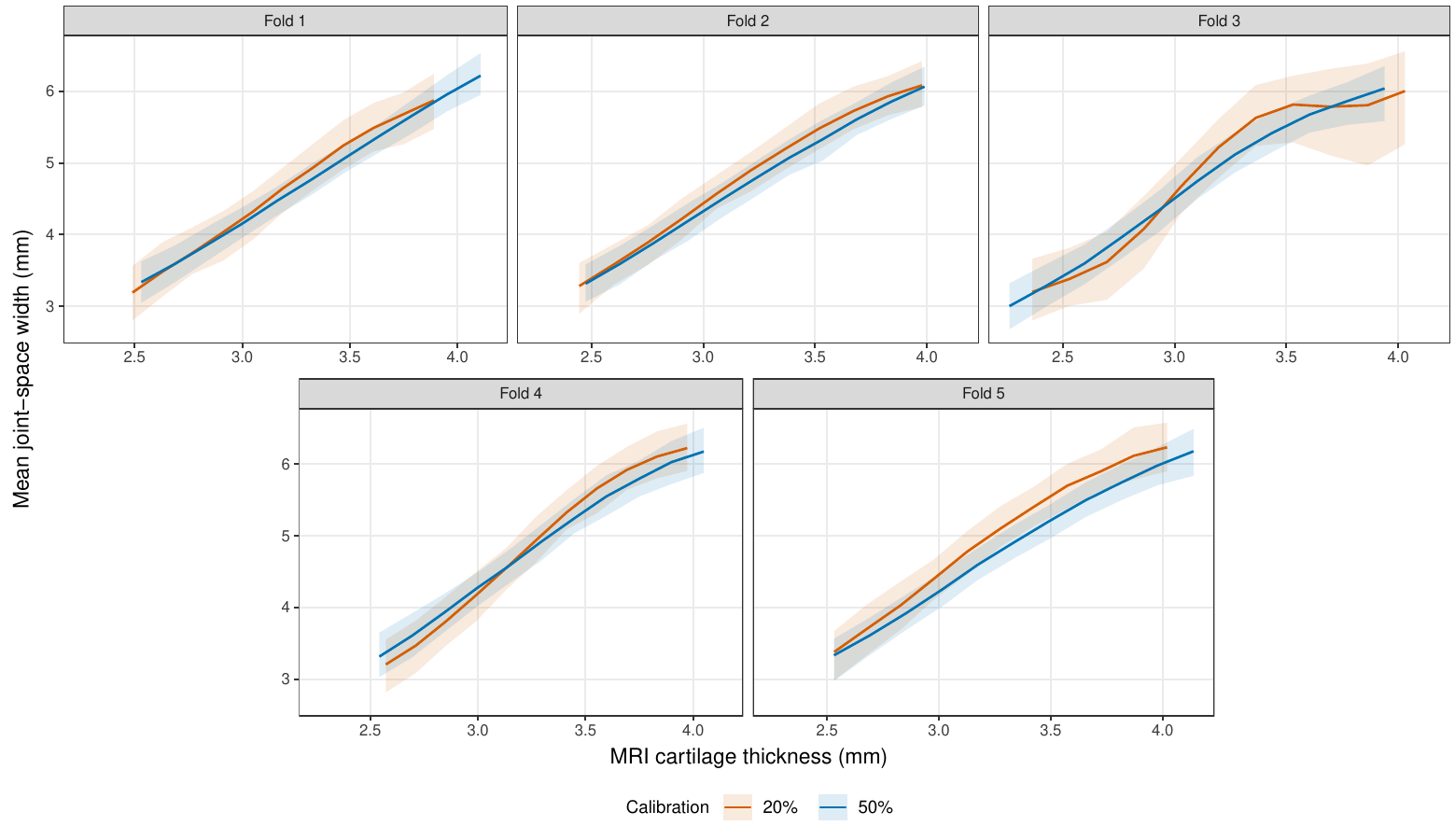}
\caption{Mean joint-space width by cartilage thickness at 20\% and 50\% calibration. Shading gives pointwise 95\% credible bands.}
\label{fig:oai-all-surfaces}
\end{figure}

\subsubsection{Imputation and prediction}
\paragraph{Imputing cartilage thickness.}
\label{app:oai-recovery}
On the same 131--132 masked training knees per fold (305 distinct participants),
imputation RMSE fell as training calibration increased. Prospective RMSE was similar
at both calibration levels across the 329 test knees, each scored once
(Table~\ref{tab:oai-input-recovery}).

\begin{table}[H]\centering\small
\caption{Cartilage thickness imputation by MRI calibration level.}\label{tab:oai-input-recovery}
\setlength{\tabcolsep}{4pt}\begin{tabular}{lrrr}\toprule
Training fraction & RMSE & Coverage (\%) & Width\\
\midrule
\multicolumn{4}{l}{\textit{A. Retrospective imputation}}\\
20\% & 0.522 (0.030) & 66.3 (6.3) & 1.038 (0.054)\\
50\% & 0.494 (0.036) & 76.1 (5.0) & 1.191 (0.017)\\
\midrule
\multicolumn{4}{l}{\textit{B. Prospective imputation}}\\
20\% & 0.575 (0.010) & 65.6 (4.7) & 1.142 (0.066)\\
50\% & 0.581 (0.019) & 76.0 (4.4) & 1.392 (0.045)\\
\bottomrule\end{tabular}
\par\smallskip\begin{minipage}{\linewidth}\footnotesize
Five-fold means (SDs). RMSE and width are in millimeters. Coverage and width summarize equal-tailed 95\% posterior intervals for cartilage thickness.
\end{minipage}\end{table}

Figure~\ref{fig:oai-main-inference}A shows individual imputations for 132 masked knees
in fold 5 at 50\% calibration. Figure~\ref{fig:oai-functions} compares both calibration
levels on the same 131 masked knees in fold 4.

\begin{figure}[H]
\centering
\includegraphics[width=\linewidth]{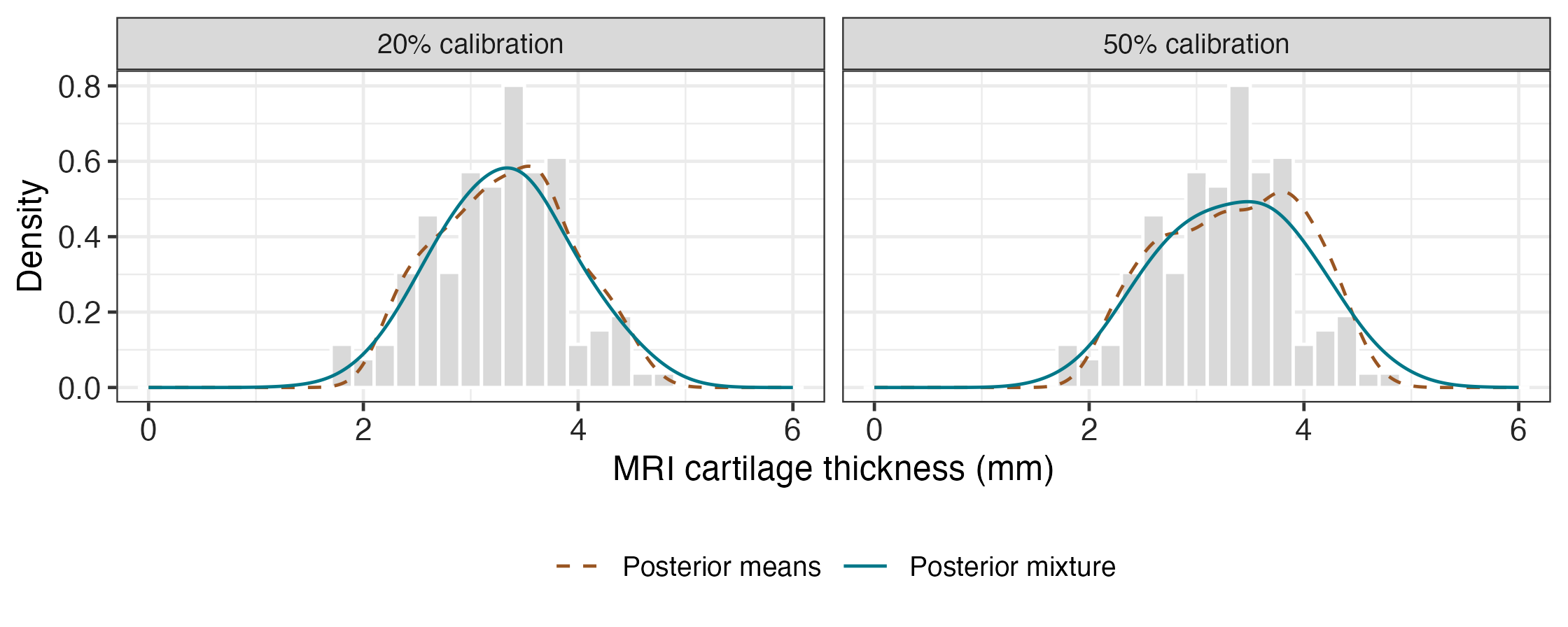}
\caption{Measured and imputed cartilage thickness in OAI fold~4 at 20\% and 50\% calibration.}
\label{fig:oai-functions}
\end{figure}

\paragraph{Joint-space width for new grade combinations.}
\label{app:oai-ordinal-combinations}
Each training fold contained every individual item level. Yet 204 of 329
participants had an eight-item combination absent from their training fold.
Without MRI, EIV--GP had the lowest pooled RMSE and MAE for both groups
(Table~\ref{tab:oai-ordinal-combinations}).

\begin{table}[H]\centering\small
\caption{Joint-space width prediction for seen and unseen grade combinations.}
\label{tab:oai-ordinal-combinations}
\begin{tabular}{lrrrr}\toprule
&\multicolumn{2}{c}{Seen ($n=125$)}&\multicolumn{2}{c}{Unseen ($n=204$)}\\
\cmidrule(lr){2-3}\cmidrule(lr){4-5}
Method & RMSE & MAE & RMSE & MAE\\\midrule
EIV--GP (0\%) & \textbf{0.836} & \textbf{0.659} & \textbf{0.979} & \textbf{0.771}\\
UC--GP & 1.075 & 0.850 & 1.294 & 1.017\\
LVGP & 0.885 & 0.716 & 1.123 & 0.914\\
EzGP & 1.169 & 0.924 & 1.645 & 1.245\\
\midrule
\multicolumn{5}{l}{\textit{EIV--GP by fraction of training knees with MRI}}\\
EIV--GP (20\%) & 0.836 & 0.659 & 0.993 & 0.787\\
EIV--GP (50\%) & 0.846 & 0.664 & 1.012 & 0.805\\
\bottomrule\end{tabular}
\par\smallskip\begin{minipage}{\linewidth}\footnotesize
Scores in millimeters pool one held-out prediction per participant.
All rows withhold test MRI.
\end{minipage}
\end{table}

\paragraph{Additional predictive scores.}
\label{app:oai-resolution}
Table~\ref{tab:oai-full-test} reports CRPS and interval width for the comparisons in
Table~\ref{tab:oai-prediction}. We also kept each fit fixed and revealed MRI for all
329 test knees. At 20\% training calibration, mean RMSE was 0.848 mm for EIV--GP and
0.881 mm for EzGP--CC, the best complete-case method. At 50\%, the corresponding values
were 0.803 and 0.819 mm.

\begin{table}[H]\centering\small
\caption{CRPS and predictive interval width for OAI knees.}\label{tab:oai-full-test}
\setlength{\tabcolsep}{4pt}
\begin{tabular*}{\linewidth}{@{\extracolsep{\fill}}lcccc@{}}
\toprule
\multicolumn{5}{@{}l}{\textit{A. No training MRI measurements, full test fold (65/66 participants)}}\\
Method & \multicolumn{2}{c}{CRPS/$s_Y$} & \multicolumn{2}{c}{Width/$s_Y$}\\
\cmidrule(lr){2-3}\cmidrule(lr){4-5}
EIV--GP & \multicolumn{2}{c}{\textbf{0.393} (0.048)} & \multicolumn{2}{c}{2.782 (0.068)}\\
UC--GP & \multicolumn{2}{c}{0.516 (0.069)} & \multicolumn{2}{c}{3.026 (0.352)}\\
LVGP & \multicolumn{2}{c}{0.453 (0.079)} & \multicolumn{2}{c}{2.486 (0.113)}\\
EzGP & \multicolumn{2}{c}{0.749 (0.177)} & \multicolumn{2}{c}{7.048 (3.022)}\\
\midrule
\multicolumn{5}{@{}l}{\textit{B. Fixed EIV--GP fits, full test fold (65/66 participants)}}\\
 & \multicolumn{2}{c}{20\% of training knees} & \multicolumn{2}{c}{50\% of training knees}\\
\cmidrule(lr){2-3}\cmidrule(lr){4-5}
 & CRPS/$s_Y$ & Width/$s_Y$ & CRPS/$s_Y$ & Width/$s_Y$\\
All $U$ masked & \textbf{0.397} (0.044) & 2.787 (0.063) & 0.405 (0.039) & 2.825 (0.051)\\
Some $U$ observed & 0.404 (0.058) & 2.711 (0.056) & \textbf{0.370} (0.048) & 2.586 (0.058)\\
\midrule
\multicolumn{5}{@{}l}{\textit{C. Method comparison on test knees with measured cartilage thickness}}\\
 & \multicolumn{2}{c}{20\% of training knees (13 test)} & \multicolumn{2}{c}{50\% of training knees (33 test)}\\
\cmidrule(lr){2-3}\cmidrule(lr){4-5}
 & CRPS/$s_Y$ & Width/$s_Y$ & CRPS/$s_Y$ & Width/$s_Y$\\
EIV--GP & \textbf{0.372} (0.090) & 2.400 (0.076) & \textbf{0.327} (0.051) & 2.336 (0.070)\\
UC--GP--CC & 0.721 (0.165) & 1.848 (0.638) & 0.659 (0.126) & 2.506 (0.237)\\
LVGP--CC & 0.611 (0.096) & 1.039 (0.861) & 0.353 (0.067) & 1.654 (0.177)\\
EzGP--CC & 0.377 (0.060) & 2.986 (0.418) & 0.351 (0.043) & 2.780 (0.278)\\
\bottomrule\end{tabular*}
\par\smallskip\begin{minipage}{\linewidth}\footnotesize
Panels follow Table~\ref{tab:oai-prediction}. The scale $s_Y$ is the
training-fold SD of joint-space width.
\end{minipage}\end{table}

\subsubsection{MCMC diagnostics}
\label{app:oai-computation}\label{app:oai-mcmc}
\begin{table}[H]\centering\small
\caption{OAI parameter diagnostics by fraction of training knees with MRI.}
\label{tab:oai-diagnostics}
\begin{tabular}{lrrr}\toprule
Training fraction & Max. $\widehat R$ & Min. bulk ESS & Min. tail ESS\\\midrule
0\% & 1.736 & 6.0 & 24.0\\
20\% & 1.002 & 428.3 & 906.6\\
50\% & 1.004 & 1031.7 & 286.4\\
\bottomrule\end{tabular}
\par\smallskip
{\footnotesize Extrema are over monitored core parameters for the retained chains. They use chains 2 and 3 for fold 5 at 20\% calibration and four chains for every other fit. Undefined entries are excluded.}
\end{table}

In uncalibrated fold 4, chains 1 and 3 have positive $A_{4,1}$ and $U_{24,1}$,
while chains 2 and 4 have negative values (Figure~\ref{fig:oai-mcmc-mixing}, top).
Most loadings change sign between groups and the constrained loading $A_{1,1}$ approaches
zero in the second group. Folds 2 and 5 show similar weakly anchored orientations.
In fold 4 the chains agree more closely on the selected $m(x,c)$ ($\widehat R=1.025$)
and on predictive RMSE using levels and covariates (1.080--1.085~mm).

At 20\% calibration in fold 5, chains split by the signs of several loadings and
unmeasured standardized thicknesses. At the same measured thickness, chains 1 and 4
estimated $f(x,u)$ at 4.90~mm, and chains 2 and 3 at 3.36~mm.

\begin{figure}[H]\centering
\includegraphics[width=.91\linewidth]{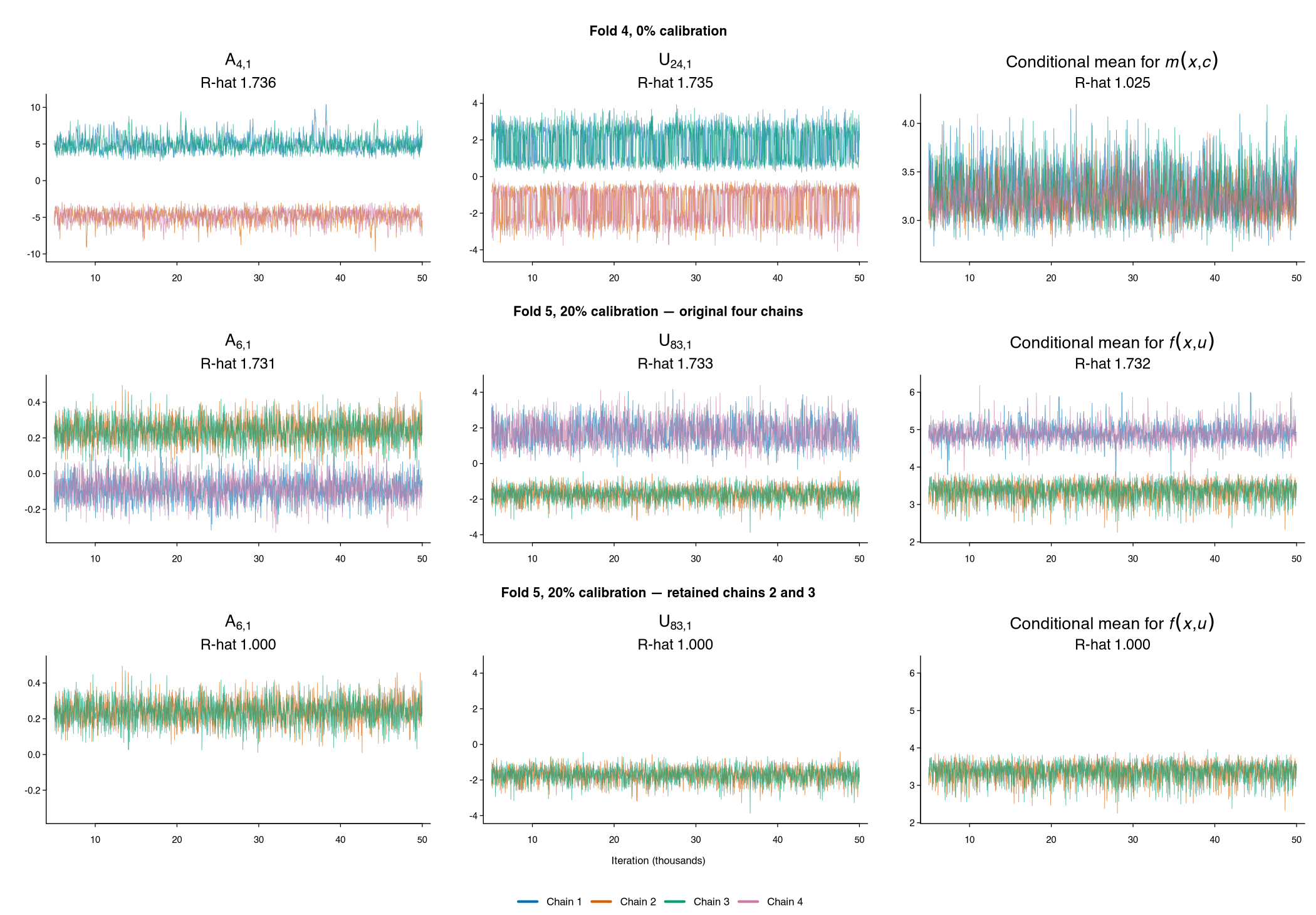}
\caption{OAI traces for uncalibrated fold~4 (top) and fold~5 at 20\% calibration. The middle row shows all four chains and the bottom row shows the retained pair.}
\label{fig:oai-mcmc-mixing}
\end{figure}

We investigated this split after reviewing the fold scores. The orientation check used
only the training posterior $\pi$, integrating out the ordinal scores and GP variance.
We checked 250 prediction states per chain.
At each state, we reversed the signs of the eight loadings and 211
unmeasured standardized thicknesses. We held the 53 measured thicknesses
and all other parameters fixed. For this volume-preserving involution $T$,
$\Delta(\theta)=\log\{\pi(T\theta)/\pi(\theta)\}$ satisfies $E_\pi\{\exp(\Delta)\}=1$,
so $\Pr_\pi(\Delta\ge85)\le e^{-85}$. Every checked state from chains 1 and 4 fell
in this region ($\Delta=85.9$ to $183.1$). In chains 2 and 3, $\Delta$ ranged from
$-573.0$ to $-334.1$. We retained chains 2 and 3 for all reported estimates from this fit.

Over 45,000 retained iterations per chain, all 245 monitored core parameters and
35 functions had $\widehat R<1.003$ and bulk and tail ESS above 2,900.

We restarted all four chains from their final states, proposing $T$ every ten iterations
with Metropolis acceptance probability $\min\{1,\exp(\Delta)\}$. Chains 1 and 4 switched
orientation on the first proposal. Chains 2 and 3 kept their original orientation.
The dictionary index in chain 1 settled more slowly. After discarding 3,500 iterations
from each chain, the next 8,000 gave $\widehat R<1.008$ and bulk and tail ESS above 950
for all 245 parameters and 35 functions. The 35 function means differed from those of
the retained pair by less than 0.032 of their respective posterior SDs under that pair.
At the first reference location, the two estimates were 3.363 and 3.360 mm.

On the 13 fold 5 test knees with MRI, the RMSEs from chains 2 and 3 were 0.974 and
0.975 mm. Pooling all four original chains gave 1.306 mm in fold 5 and 0.928 mm across
folds. The four-chain rerun gave 0.976 mm in fold 5. Its five-fold mean and that of
the retained pair both rounded to 0.862 mm (Table~\ref{tab:oai-prediction}C).

We also checked the 132 masked training knees in this fold, using all
post-warmup draws. Nominal 95\% intervals covered 118 measured thicknesses
with all four original chains but only 79 with the retained pair.

The dictionary index had undefined tail ESS in all uncalibrated folds and in fold 3 at
20\% calibration. At 50\%, a masked input in fold 3 had tail ESS 286.4 while the selected
surface mean had $\widehat R$ near 1. At 0\%, 20\%, and 50\%, respectively, 0, 4, and 4
of five fits met all core diagnostic criteria. All 15 fits contribute
(Table~\ref{tab:oai-diagnostics}).
LVGP reports optimizer flags in one uncalibrated fold and two complete-case fits using half the training knees.

\subsection{Predicting ADNI memory scores from levels of difficulty reported by study partners}
\label{app:adni-memory}

\subsubsection{Design and calibration}
We matched one record per woman within 90 days, requiring complete ECog, ADNI-Mem, age,
education, normalized FDG, and FreeSurfer 5.1 scans passing hippocampal and overall quality
control. Mean age was 71.6 years (SD 7.4, range 55.1--90.4) and mean education 15.7 years
(SD 2.6, range 6--20). The diagnosis closest to the memory assessment within 90 days
classified 81 participants as cognitively normal, 120 with mild cognitive impairment,
and 32 with dementia. The FDG ratio divides mean composite-region uptake by mean uptake
in the highest-uptake half of voxels in the pons and cerebellar vermis reference region
(\texttt{MetaROI/Top50PonsVermis}). Table~\ref{tab:adni-items} gives the ECog items.

\begin{table}[H]
\centering\small
\caption{Study-partner ECog items in model order.}
\label{tab:adni-items}
\begin{tabular}{lll}\toprule
Coordinate & ADNI field & Item meaning\\\midrule
$C_1$ & MEMORY3 & Recalling conversations a few days later\\
$C_2$ & MEMORY8 & Remembering appointments, meetings or engagements\\
$C_3$ & DIVATT3 & Concentrating without distraction from the environment\\
$C_4$ & MEMORY2 & Remembering recent events\\
$C_5$ & MEMORY1 & Remembering shopping items without a list\\
$C_6$ & MEMORY4 & Remembering where objects were placed\\
$C_7$ & MEMORY5 & Repeating stories or questions\\
$C_8$ & MEMORY6 & Remembering the current date or day\\
$C_9$ & MEMORY7 & Remembering already having told someone something\\
\bottomrule\end{tabular}
\par\smallskip\begin{minipage}{\linewidth}\footnotesize
Levels 1--4 denote better or no change, questionable or occasionally worse, consistently a little worse, and consistently much worse, respectively. Code 9 is treated as missing before cohort selection.
\end{minipage}
\end{table}

We formed folds using $(X,C)$. Within each $C_1$ stratum, we used a
fixed random order and proportional quotas to draw nested training and
test subsets. We revealed both imaging measurements together. The test
subset contained nine participants per fold at 20\% training calibration.
At 50\%, it contained 23 or 24 participants, including the original nine.
At zero calibration, $U\sim N_2(0,I_2)$ on the working scale and the leading loading
block is lower triangular with positive diagonal. With imaging calibration both axes are
anchored and all $9\times2$ loadings are free.

\phantomsection\label{app:adni-functions}
For the fold~4 fit with 50\% calibration, Figure~\ref{fig:adni-main-inference}B
fixes age at 71.19 years and education at 16 years. Both imaging inputs
range from their 10th to 90th calibration percentiles. Panel C varies age and $C_1$ at 18 years of education and $C_2=\cdots=C_9=1$.
The five participants marked in panel~C match all fixed covariates and ratings. The posterior
median response-noise SD is 0.63 ADNI-Mem units (95\% credible interval 0.55--0.72).
Both surfaces use 64 states per chain, with 256 integration nodes for $m(x,c)$.

\subsubsection{Imputation and prediction}
\paragraph{Imputing FDG uptake and hippocampal volume.}
\label{app:adni-recovery}
We score the same 93 masked training participants per fold at both calibration levels
(218 distinct participants) and each of the 233 test participants once. Increasing
calibration reduces adjusted hippocampal volume RMSE for both retrospective and
prospective imputation, while FDG uptake RMSE increases. At 50\% calibration, mean
prospective coverage is 61.8\% for FDG uptake and 95.3\% for hippocampal volume
(Table~\ref{tab:adni-input-recovery}).

\begin{table}[H]\centering\small
\caption{Imputation of FDG uptake and adjusted hippocampal volume in ADNI.}
\label{tab:adni-input-recovery}
\setlength{\tabcolsep}{4pt}
\begin{tabular}{llrrr}\toprule
Input & Training fraction & RMSE/$s_U$ & Coverage (\%) & Width/$s_U$\\\midrule
\multicolumn{5}{l}{\textit{A. Retrospective imputation}}\\
FDG-PET SUVR & 20\% & \textbf{1.0459} (0.0855) & 68.8 (20.8) & 2.234 (0.859)\\
FDG-PET SUVR & 50\% & 1.1251 (0.0906) & 61.3 (6.2) & 2.081 (0.210)\\
Adjusted hippocampal volume & 20\% & 1.0061 (0.1222) & 80.9 (26.9) & 3.163 (1.115)\\
Adjusted hippocampal volume & 50\% & \textbf{0.8771} (0.0243) & 95.7 (2.7) & 3.527 (0.203)\\
\midrule
\multicolumn{5}{l}{\textit{B. Prospective imputation}}\\
FDG-PET SUVR & 20\% & \textbf{1.0125} (0.0338) & 70.0 (13.2) & 2.261 (0.861)\\
FDG-PET SUVR & 50\% & 1.1353 (0.0679) & 61.8 (6.4) & 2.117 (0.210)\\
Adjusted hippocampal volume & 20\% & 0.9976 (0.1627) & 84.6 (19.2) & 3.226 (1.140)\\
Adjusted hippocampal volume & 50\% & \textbf{0.9158} (0.1092) & 95.3 (2.3) & 3.611 (0.225)\\
\bottomrule\end{tabular}
\par\smallskip\begin{minipage}{\linewidth}\footnotesize
Five-fold means (SDs). RMSE and width are scaled by the SD $s_U$ of each imaging measurement in the full training fold. Coverage and width refer to its 95\% posterior intervals. Bold marks the lower RMSE within each input and task.
\end{minipage}
\end{table}

Fold 4 has the median squared RMSE in training SD units, averaged over both inputs and
calibration levels. For its 93 masked participants at 50\% calibration
(Figure~\ref{fig:adni-main-inference}A), the SD across posterior mean hippocampal
volumes is 0.37 training SDs. Measured volumes have SD 0.95, and pooling 128 draws per
participant gives SD 1.04 (Figure~\ref{fig:adni-input-density}).

\begin{figure}[H]\centering
\includegraphics[width=\linewidth]{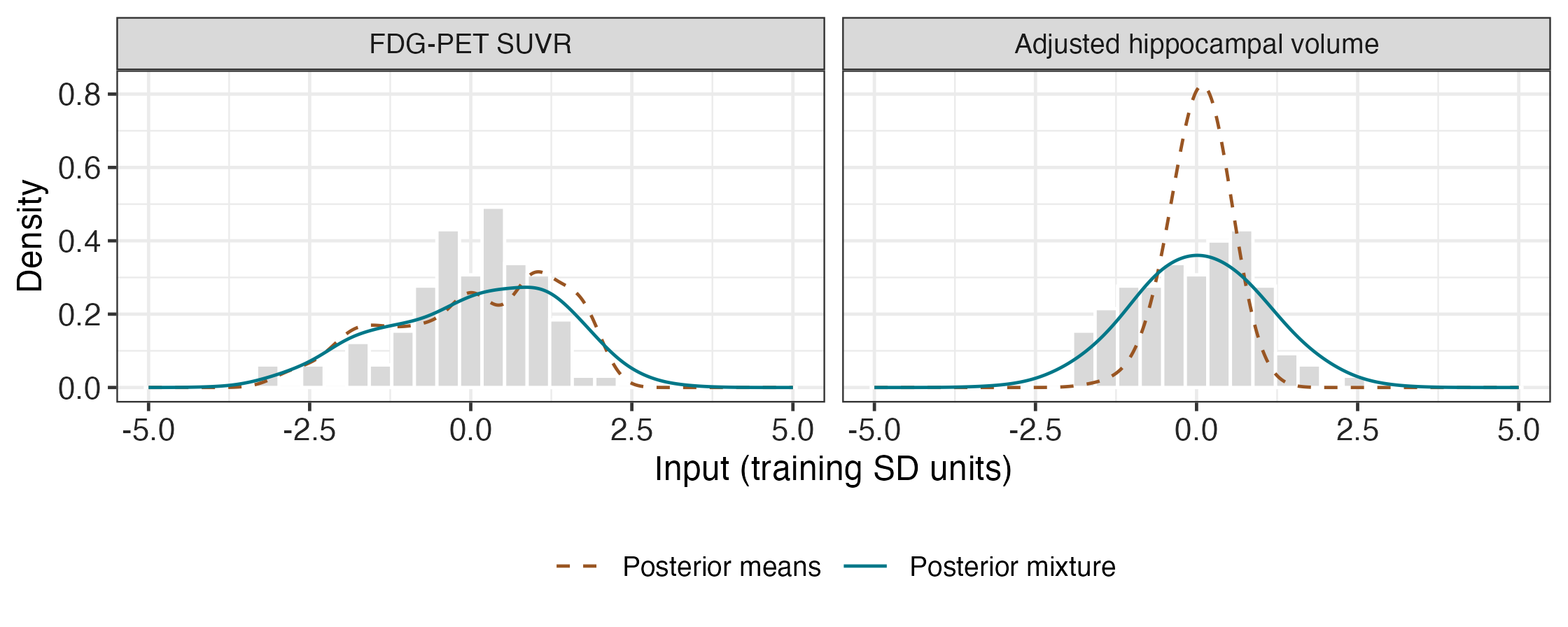}
\caption{Measured and imputed FDG uptake and adjusted hippocampal volume in ADNI fold~4 (50\% calibration).}
\label{fig:adni-input-density}
\end{figure}

\paragraph{Memory prediction for unseen rating combinations.}
\label{app:adni-support}
The training folds contained 136--138 distinct nine-item combinations
and every level of each item. Of the 233 women, 79 had a combination seen
in training and 154 had an unseen combination. Without imaging, EIV--GP
gave the lowest pooled RMSE and MAE in both groups
(Table~\ref{tab:adni-unseen}).

\begin{table}[H]\centering\small
\caption{Memory prediction for seen and unseen rating combinations.}
\label{tab:adni-unseen}
\begin{tabular}{lrrrr}\toprule
&\multicolumn{2}{c}{Seen ($n=79$)}&\multicolumn{2}{c}{Unseen ($n=154$)}\\
\cmidrule(lr){2-3}\cmidrule(lr){4-5}
Method & RMSE & MAE & RMSE & MAE\\\midrule
EIV--GP (0\%) & \textbf{0.760} & \textbf{0.572} & \textbf{0.829} & \textbf{0.626}\\
UC--GP & 0.894 & 0.677 & 1.149 & 0.845\\
LVGP & 0.777 & 0.610 & 0.886 & 0.680\\
EzGP & 1.189 & 0.863 & 1.712 & 1.269\\
\midrule
\multicolumn{5}{l}{\textit{EIV--GP by fraction of training participants with imaging}}\\
EIV--GP (20\%) & 0.738 & 0.570 & 0.823 & 0.628\\
EIV--GP (50\%) & 0.731 & 0.567 & 0.829 & 0.646\\
\bottomrule\end{tabular}
\par\smallskip\begin{minipage}{\linewidth}\footnotesize
Each woman contributes one test prediction to her subgroup.
Predictions use age, education, and ratings alone at test time.
\end{minipage}
\end{table}

\paragraph{Additional predictive scores.}
\label{app:adni-resolution}
At 20\% training calibration, revealing test imaging lowered full-fold
RMSE in three of five folds. At 50\%, it did so in two folds.
Mean predictive intervals narrowed slightly at both levels
(Table~\ref{tab:adni-resolution}B).

\begin{table}[H]\centering\small
\caption{CRPS and predictive interval width for ADNI-Mem.}\label{tab:adni-resolution}
\setlength{\tabcolsep}{4pt}
\begin{tabular*}{\linewidth}{@{\extracolsep{\fill}}lcccc@{}}
\toprule
\multicolumn{5}{@{}l}{\textit{A. No training imaging measurements, full test fold (46/47 participants)}}\\
Method & \multicolumn{2}{c}{CRPS/$s_Y$} & \multicolumn{2}{c}{Width/$s_Y$}\\
\cmidrule(lr){2-3}\cmidrule(lr){4-5}
EIV--GP & \multicolumn{2}{c}{\textbf{0.418} (0.043)} & \multicolumn{2}{c}{2.943 (0.080)}\\
UC--GP & \multicolumn{2}{c}{0.557 (0.158)} & \multicolumn{2}{c}{2.555 (0.163)}\\
LVGP & \multicolumn{2}{c}{0.446 (0.043)} & \multicolumn{2}{c}{2.354 (0.033)}\\
EzGP & \multicolumn{2}{c}{0.971 (0.371)} & \multicolumn{2}{c}{9.478 (7.338)}\\
\midrule
\multicolumn{5}{@{}l}{\textit{B. Fixed EIV--GP fits, full test fold (46/47 participants)}}\\
 & \multicolumn{2}{c}{20\% of training participants} & \multicolumn{2}{c}{50\% of training participants}\\
\cmidrule(lr){2-3}\cmidrule(lr){4-5}
 & CRPS/$s_Y$ & Width/$s_Y$ & CRPS/$s_Y$ & Width/$s_Y$\\
All $U$ masked & \textbf{0.417} (0.039) & 2.962 (0.133) & \textbf{0.420} (0.037) & 3.013 (0.097)\\
Some $U$ observed & 0.425 (0.027) & 2.918 (0.150) & 0.425 (0.047) & 2.864 (0.112)\\
\midrule
\multicolumn{5}{@{}l}{\textit{C. Method comparison on test participants with both imaging measurements}}\\
 & \multicolumn{2}{c}{20\% of training participants (9 test)} & \multicolumn{2}{c}{50\% of training participants (23/24 test)}\\
\cmidrule(lr){2-3}\cmidrule(lr){4-5}
 & CRPS/$s_Y$ & Width/$s_Y$ & CRPS/$s_Y$ & Width/$s_Y$\\
EIV--GP & \textbf{0.484} (0.025) & 2.739 (0.231) & \textbf{0.379} (0.067) & 2.712 (0.138)\\
UC--GP--CC & 0.927 (0.217) & 2.067 (0.587) & 0.559 (0.107) & 2.978 (0.777)\\
LVGP--CC & 0.669 (0.084) & 1.960 (0.730) & 0.515 (0.087) & 1.920 (0.204)\\
EzGP--CC & 0.565 (0.181) & 3.760 (1.013) & 0.393 (0.068) & 3.460 (0.464)\\
\bottomrule\end{tabular*}
\par\smallskip\begin{minipage}{\linewidth}\footnotesize
Test subsets follow Table~\ref{tab:adni-prediction}. Both scores use the
ADNI-Mem SD $s_Y$ from the full training fold.
\end{minipage}\end{table}

\subsubsection{MCMC diagnostics}
\label{app:adni-memory-computation}\label{app:adni-mcmc}
\begin{table}[H]\centering\small
\caption{ADNI parameter diagnostics by fraction of training participants with imaging.}
\label{tab:adni-mcmc}
\label{tab:adni-convergence}
\begin{tabular}{lrrr}\toprule
Training fraction & Max. $\widehat R$ & Min. bulk ESS & Min. tail ESS\\\midrule
0\% & 1.555 & 7.0 & 14.8\\
20\% & 1.049 & 57.1 & 37.1\\
50\% & 1.012 & 348.5 & 602.3\\
\bottomrule\end{tabular}
\par\smallskip
{\footnotesize The table includes only finite diagnostics for the monitored core parameters.}
\end{table}

Without training imaging, chain 2 in fold 4 separates in $A_{5,2}$ and $U_{38,2}$
(Figure~\ref{fig:adni-mcmc}, top), consistent with weak information about the second
coordinate. At the displayed location, $\widehat R$ is 1.005 for the conditional mean
of $m(x,c)$ and 1.025 for its variance. In fold 2, long stays at one lengthscale
coincide with shifts in selected means and variances of $m(x,c)$. The source of the
three post-warmup HMC divergences in fold 5 remains unresolved.
At 20\% calibration in fold 4, excursions in second-coordinate loadings coincide with
shifts in a prospective input second moment. The selected surface mean has $\widehat R=1.007$
(Figure~\ref{fig:adni-mcmc}, bottom). A dictionary index in fold 5 has undefined tail ESS.
At 50\% calibration, a latent coordinate in fold 5 has the largest $\widehat R$ (1.012,
Table~\ref{tab:adni-mcmc}).

\begin{figure}[H]\centering
\includegraphics[width=\linewidth]{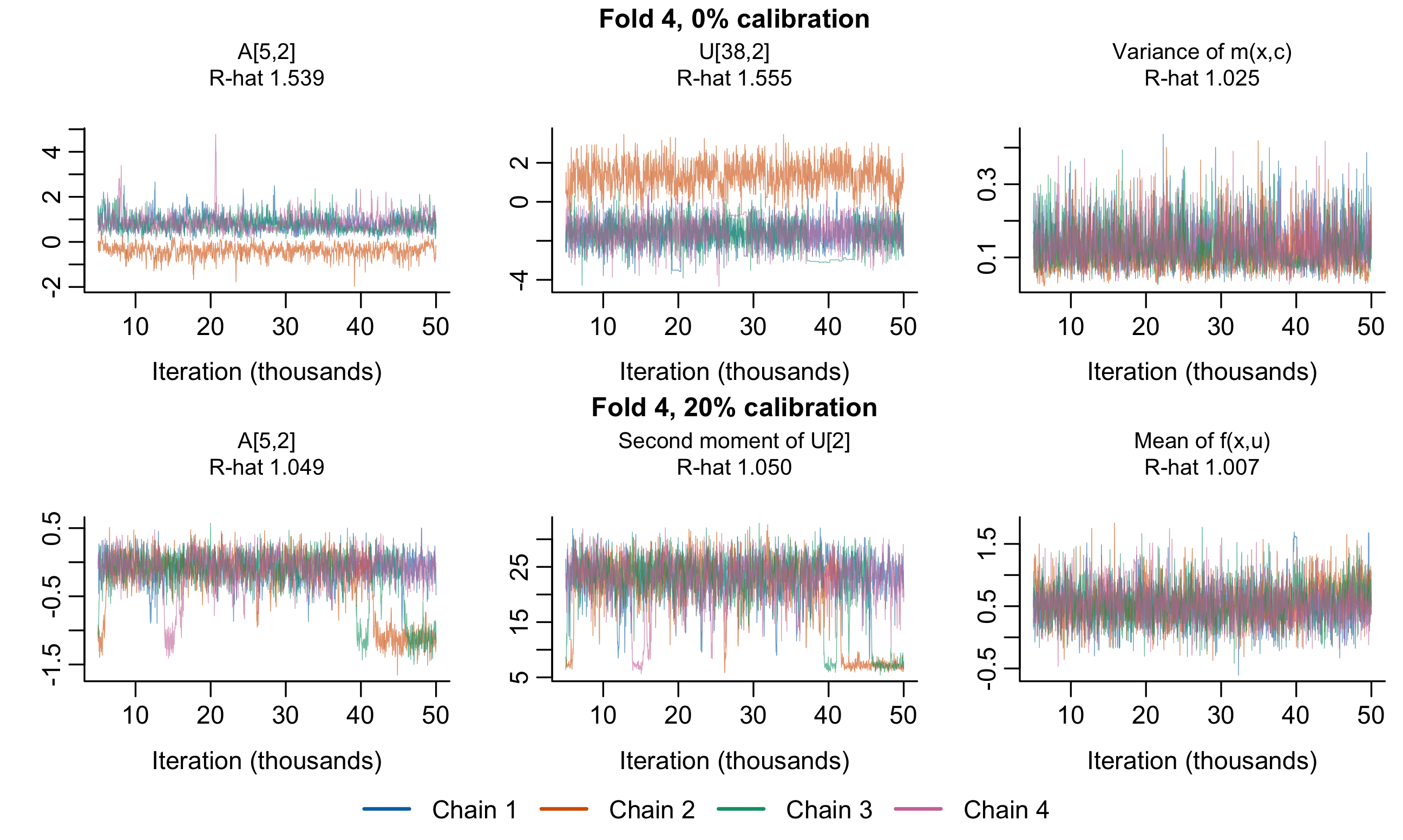}
\caption{ADNI fold~4 traces at 0\% and 20\% calibration. The right column shows the conditional variance of $m$ (top) and mean of $f$ (bottom).}
\label{fig:adni-mcmc}
\end{figure}

At 20\% calibration in fold 4, nominal 95\% intervals for masked FDG
uptake had 74.2\% coverage with pooled draws. Across chains, coverage
ranged from 53.8\% to 89.2\%, but full-fold memory RMSE varied only
from 0.821 to 0.835. At zero calibration, the chainwise RMSE range
was below 0.023 in every fold.
LVGP reports optimizer flags in four uncalibrated folds and two folds at each CC calibration level.

\Needspace{9\baselineskip}
\subsection{Data access and reproducibility}
\label{app:real-data-access}
Ocean data come from GLODAPv2.2023 \citep{lauvset2024annual}. The National Institute of Mental Health Data Archive provides access to
OAI collection 2343 under its repository terms \citep{oaiDataCollection}.
Access to ADNI records requires the
\href{https://adni.loni.usc.edu/quick-start-guide-asset/getting_started.html}{ADNI application and data use agreement}
\citep{adniDataPortal}. The \href{https://github.com/sj156/eivGP}{eivGP repository} provides analysis code, prepared ocean inputs, and clinical data preparation scripts. Historical fit objects and result exports are stored separately.

\endgroup

\end{document}